# Foundation Model Challenge for Ultrasound Image Analysis

Jieyun Bai[1], Wenli Zeng[1], Yitong Tang[1], Ruiling Yan[1], Jinyi Long[1], Saiqin Long[1], Bin Zhang[1], Shuixing Zhang[1], Bo Deng[1], Siqi Yang[1], Rongshun Yang[1*], Jianning Chi[2], Zelan Li[2], Jie Gan[3,4], Weidong Cai[3], Qi Dou[4], Wei Hu[5*], Wengfeng Zhang[5], Tao Jia[5], Qibing Qin[6], Fangyijie Wang[7*], Kathleen M. Curran[7], Guénolé Silvestre[7], Tao Tan[8], Yixuan Zhang[9], Qing Xu[9,10], Yue Li[9,10], Xiangjian He[9], Zhen Chen[11], Chen Ma[12], Yunshu Li[12], Junhu Fu[12], Shuyu Liang[12], Yuanyuan Wang[12], Yi Guo[12], Hongshun Ling[13], Jinjing Wu[13], Shao Tong[13], Li Zhang[13], Zi Yang[14], Zengxing Li[14], Qingchen Liu[15], Kun Wang[16], Yu Fu[14], Hui Wan[17], Libin Lan[17], Hao Yang[18], Yue Qi[19], Zheng Li[20], Guoquan Ning[21], Jiuhong Jiang[18], Fang Bai[18], Zhichao Miao[21], Anshuman Swain[22], Gautham Krishna Priya[22], Aniketh Vijesh[22], Junjie Hu[23], Zhikai Yang[24], Rodrigo Moreno[24], Guangyuan Li[24], Felix Nieto Del Amor[24], Ufaq Khan[25], Mohammad Yaqub[25], Lekkala Sai Teja[26], Ayuba Shakiru[27], Yutong Xie[25], Muhammad Haris Khan[25], Muhammad Bilal[27], Wenpei Liu[28], Leshui Dong[28], Zhihan Zhang[28], Xiuyun Liu[28], Runnan He[28], Dong Ming[28], Zhenpeng Chen[29], Xingfang Zhang[29], Xinyu Yu[29], Yubo Tan[30], Yong-Jie Li[30], Xiao Zhang[30], Shiye Wang[30], Xuwen Qiu[31], Xi Chen[31], Xin Fang[31], Xuezhi Zhang[31], Dong Liang[32], Yiyao Zhu[31], Lyuyang Tong[31], Bo Du[31], Gregor Koehler[33], Rapheal Stock[33], Klaus Maier-Hein[33], Vien Ngoc Dang[34], Tanya Akumu[34], Ran Shi[35], Jianjun Yu[36], Haixia Huang[37], Stacy Atieno[38], Yuxin Huang[39], Jin Jin[39], Zheng Zheng[40], Li Wang[40], Yue Yu[41], Islem Reki[42], Dang Van Anh Kiet[43], Xin Yang[44], Hongyuan Zhang[45], Junjun He[46], Jing Ye[47], Karim Lekadir[34, 48], Yaqi Wang[49], Lihua Li[49], Guang Yang[42], Jichao Zhao[50], Shuo Li[51*], and Shimao Zhu[44*]

[1] Jinan University, Guangzhou, China

[2] Faculty of Robot Science and Engineering, Northeastern University, Shenyang, China

[3] School of Computer Science, University of Sydney, Sydney, Australia

[4] Department of Computer Science and Engineering, The Chinese University of Hong Kong, Hong Kong, China

[5] Chongqing Normal University, Chongqing, China

[6] School of Computer Engineering, Weifang University, Weifang, China

[7] School of Medicine, University College Dublin, Dublin, Ireland

[8] Faculty of Applied Sciences, Macao Polytechnic University, Macao, China

[9] University of Nottingham Ningbo, Ningbo, China

[10] University of Nottingham, Nottingham, United Kingdom

[11] The Hong Kong Polytechnic University, Hong Kong, China

[12] College of Biomedical Engineering, Fudan University, Shanghai, China

[13] South-Central Minzu University, Wuhan, China

[14] First Hospital of Lanzhou University, Lanzhou University, Lanzhou, China

[15] Gansu University of Chinese Medicine, Lanzhou, China

[16] Lanzhou Jiaotong University, Lanzhou, China

[17] Chongqing University of Technology, Chongqing, China

[18] ShanghaiTech University, Shanghai, China

[19] Beijing University of Technology, Beijing, China

[20] Dalian University of Technology, Dalian, China

[21] Guangzhou National Laboratory, Guangzhou, China

[22] Amrita Vishwa Vidyapeetham, Tamil Nadu, India

[23] Uppsala University, Uppsala, Sweden

[24] KTH Royal Institute of Technology, Stockholm, Sweden

[25] Mohamed bin Zayed University of Artificial Intelligence, Abu Dhabi, United Arab Emirates

[26] National Institute of Technology Silchar, Silchar, India

[27] Birmingham City University, Birmingham, United Kingdom

[28] Medical College of Tianjin University, Tianjin University, Tianjin, China

[29] Shandong University of Traditional Chinese Medicine, Jinan, China

[30] University of Electronic Science and Technology of China, Chengdu, China

[31] School of Computer Science, Wuhan University, Wuhan, China

[32] School of Computer Science, Hubei University of Technology, Wuhan, China

[33] Division of Medical Image Computing, German Cancer Research Center (DKFZ), Heidelberg, Germany

[34] University of Barcelona, Barcelona, Spain

[35] Zhenjiang Maternal and Child Health Hospital, Zhenjiang, China

[36] The Third People's Hospital of Zhenjiang City, Zhenjiang, China

[37] The Fifth People's Hospital of Zhenjiang City, Zhenjiang, China

[38] Cho Ray Hospital, Ho Chi Minh City, Vietnam

[39] Obstetrics and Gynecology Center, Zhujiang Hospital, Southern Medical University, Guangzhou, China

[40] Guangzhou Women and Children's Medical Center, Guangzhou Medical University, Guangzhou, China

[41] The First Affiliated Hospital of Naval Military Medical University, Shanghai, China

[42] Imperial College London, London, United Kingdom

[43] Aga Khan University Hospital, Nairobi, Kenya

[44] Shenzhen University, Shenzhen, China

[45] Centre for Artificial Intelligence and Robotics, Hong Kong Institute of Science & Innovation, Chinese Academy of Sciences, Hong Kong, China

[46] Shanghai Artificial Intelligence Laboratory, Shanghai, China

[47] Department of Data Science and AI, Faculty of Information Technology, Monash University, Melbourne, Australia

[48] Artificial Intelligence in Medicine Lab (BCN-AIM), Barcelona, Spain

[49] Hangzhou Dianzi University, Hangzhou, China

[50] Auckland Bioengineering Institute, University of Auckland, Auckland, New Zealand

[51] School of Biomedical Engineering, Case Western Reserve University, Cleveland, OH, USA

*Corresponding authors.

# Abstract

Ultrasound imaging is indispensable across a broad range of clinical applications. However, existing automated analysis methods are typically developed for individual organs or tasks, limiting their generalizability across operators, imaging devices, acquisition protocols, anatomical targets, and patient populations. Progress toward generalist ultrasound artificial intelligence (AI) has also been constrained by the lack of large-scale benchmarks that evaluate unified models across heterogeneous tasks and clinically relevant domain shifts. To address this gap, the Foundation Model Challenge for Ultrasound Image Analysis (FM-ULTRASOUND) was organized in conjunction with the IEEE International Symposium on Biomedical Imaging (ISBI). The benchmark includes 68,988 internal ultrasound images acquired using approximately 24 scanner models from more than 10 manufacturers and covering over 30 anatomical structures and pathological targets, together with an independent external test set of 117 images. It defines 27 subtasks across four task categories: segmentation ($n = 12$), classification ($n = 9$), detection ($n = 3$), and landmark-based regression ($n = 3$). All 27 subtasks were evaluated; however, the official leaderboard was determined using 12 subtasks with fully private test data to minimize potential data leakage. The challenge attracted 167 participants and received 596 submissions, with 24 teams from 12 countries completing the final testing phase. This paper provides a structured methodological and performance analysis of 12 finalist teams. Submitted methods explored unified and category-wise multi-task learning, pretrained visual foundation models, CNN–Transformer hybrid architectures, parameter-efficient adaptation, task-aware feature routing, multi-scale feature fusion, heatmap-based landmark localization, and task-specific specialization. Performance was assessed using an equally weighted composite of normalized segmentation, classification, detection, and regression scores. The winning method achieved an overall score of 0.9421, substantially exceeding the official baseline score of 0.5187. The highest normalized scores across the four task categories were 0.9819 for segmentation, 0.9718 for classification, 1.0000 for detection, and 0.9949 for regression. Notably, the second-ranked method (overall score: 0.9282) employed a three-stage agentic framework in which a biomedical vision–language model orchestrated task-specific specialist models as callable tools for multi-step inference and structured reporting, suggesting the potential of agent-based orchestration for flexible and workflow-oriented multi-task ultrasound analysis. Generalization was further assessed on the independent external dataset, which included segmentation and landmark-based regression tasks. Although several methods retained strong segmentation performance under domain shift, landmark regression showed substantially greater performance variability. Overall, the challenge demonstrates the value of pretrained visual representations and task-aware adaptation for generalist ultrasound AI, while identifying negative transfer, computational efficiency, anatomically complex segmentation, biometric regression, and cross-domain robustness as key remaining challenges. FM-ULTRASOUND establishes a comprehensive and standardized benchmark for developing reproducible, robust, and clinically transferable generalist models for ultrasound image analysis.

# Highlights

- Establish a large-scale benchmark for multi-task ultrasound image analysis.
- Utilize 69,105 multi-center images across four tasks, 27 subtasks, and 30+ targets.
- Showcase foundation models and agentic systems for generalist ultrasound AI.
- Release all algorithms and the whole dataset for ongoing research and exploration.

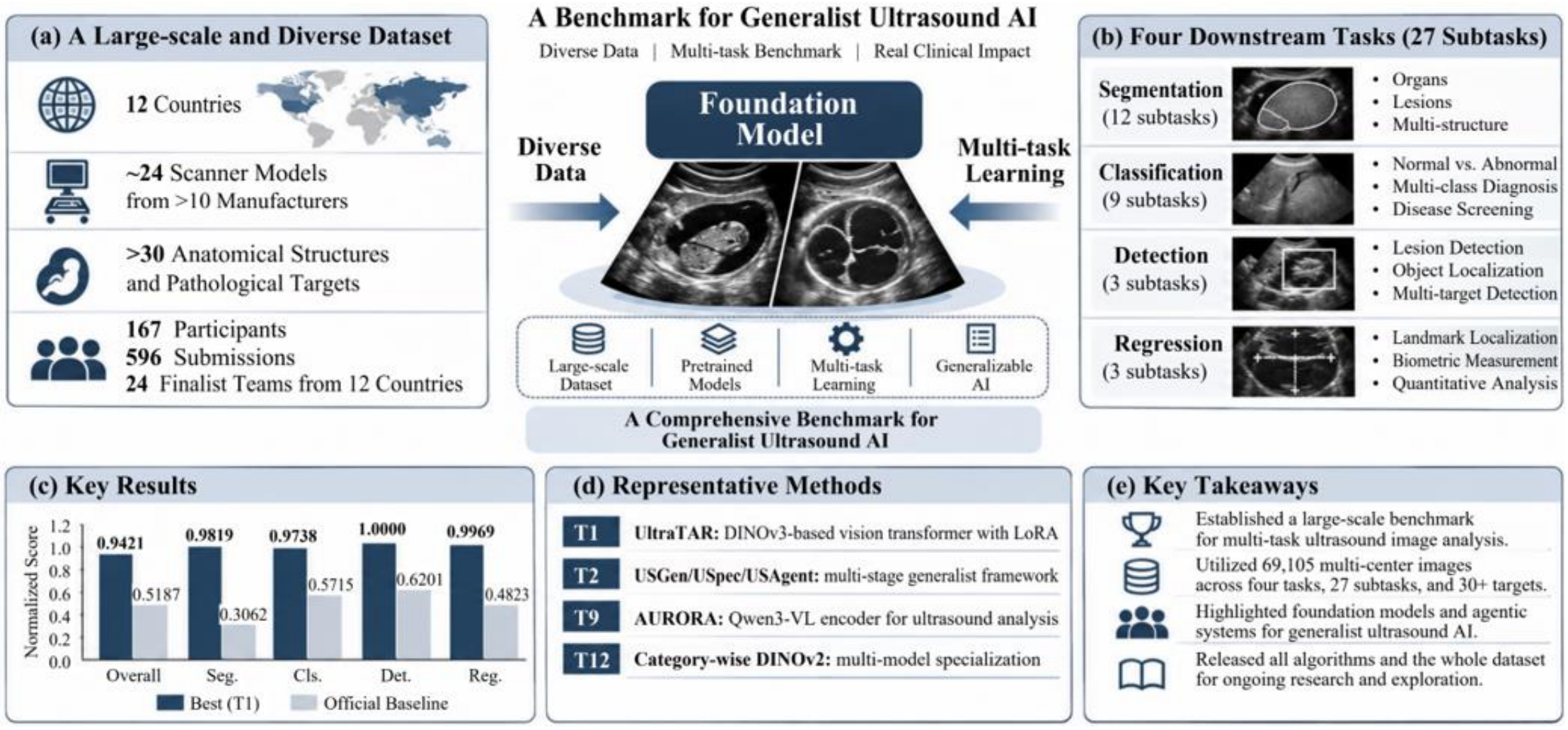

# 1. Introduction

## *1.1 Clinical background*

Ultrasound is an indispensable imaging modality in modern healthcare because it provides real-time visualization without ionizing radiation and is comparatively affordable, portable, and widely accessible. It is routinely used in obstetrics and gynecology (Maani et al., 2026), cardiology (Laumer et al., 2025), thyroid assessment (Zhang et al., 2026a), vascular examination (Seddiki et al., 2025), and image-guided interventions (Zhang et al., 2026c). Depending on the clinical scenario, ultrasound images may be analyzed to delineate anatomical structures (Li et al., 2026), characterize disease (Zhang et al., 2025c), localize lesions (Tao et al., 2025), or quantify clinically relevant biometric parameters (Fiorentino et al., 2023). These capabilities make ultrasound particularly valuable not only in tertiary hospitals but also in community healthcare, point-of-care settings, and resource-constrained regions where access to computed tomography or magnetic resonance imaging may be limited.

Despite these advantages, ultrasound is among the most operator-dependent medical imaging modalities (Guo et al., 2026; Jiang et al., 2023). Image appearance is influenced by the operator’s scanning trajectory, probe orientation, applied pressure, acoustic window, acquisition protocol, and manual adjustment of parameters such as gain, depth, focus, and dynamic range (Zhao et al., 2023). Substantial variation is also introduced by scanner manufacturer, probe type, transducer frequency, reconstruction pipeline, clinical site, patient characteristics, and target anatomy (Balinisteanu et al., 2025). Moreover, ultrasound images frequently exhibit speckle noise, low soft-tissue contrast, acoustic shadowing, reverberation, signal dropout, and incomplete visualization of anatomical boundaries (Speranza et al., 2025). Consequently, image quality and diagnostic interpretation can vary considerably across operators and clinical environments, creating barriers to reproducible measurement and consistent clinical decision-making.

Artificial intelligence has demonstrated considerable potential for reducing this variability. Deep learning methods have been developed for anatomical and lesion segmentation, disease and standard-plane classification, object detection, landmark localization, and automatic biometric measurement (Fiorentino et al., 2023; Guo et al., 2026; Jiang et al., 2023). These methods can reduce repetitive manual operations, improve measurement consistency, and provide decision support to clinicians with different levels of ultrasound experience (Huang et al., 2025; Komatsu et al., 2025; Mishra et al., 2025; Yasrab et al., 2023). Nevertheless, the majority of existing systems are designed for a particular organ, disease, acquisition protocol, or prediction task. Task-specific development fragments ultrasound artificial intelligence into isolated pipelines, each requiring its own training dataset, annotation protocol, model optimization, validation procedure, and deployment infrastructure. This fragmentation is poorly aligned with real clinical workflows. A single ultrasound examination may require several complementary forms of analysis: recognition of a standard imaging plane, localization of an anatomical structure or lesion, delineation of its boundary, characterization of pathological status, and measurement of biometric parameters (Hu et al., 2026; Lu et al., 2022a). Deploying independent models for each of these operations increases computational and maintenance costs, complicates clinical integration, and prevents knowledge learned from one organ or task from benefiting another (Lekadir et al., 2025). More importantly, a model that performs well on a narrowly defined dataset may not maintain its performance when transferred to another scanner, hospital, operator, patient population, or clinical target. Dataset shift has therefore become a major obstacle to the translation of medical imaging algorithms from retrospective experiments to routine clinical practice (Horvat et al., 2024).

Foundation models provide a potential route toward overcoming these limitations (Huang et al., 2024; Ma et al., 2024; Mazurowski et al., 2023). Through large-scale pretraining, typically using self-supervised or weakly supervised objectives, foundation models aim to learn transferable representations that can be adapted to multiple downstream applications with reduced dependence on task-specific annotations (Jiang et al., 2025; Jiao et al., 2024; Jin and Grzybowski, 2026; Kang et al., 2025; Maani et al., 2026). This concept is consistent with the broader vision of generalist medical artificial intelligence, in which a reusable model can support multiple clinical tasks and adapt to new applications with limited additional supervision. Medical foundation models such as MedSAM have already demonstrated the value of large-scale pretraining for universal medical image segmentation (Ma et al., 2024). In ultrasound imaging, USFM was pretrained on more than two million multi-organ, multi-center, and multi-device images and demonstrated label-efficient adaptation across organs and downstream tasks (Jiao et al., 2024). More recently, UltraFedFM extended this paradigm through federated self-supervised pretraining across 16 institutions in nine countries (Jiang et al., 2025).

However, existing ultrasound foundation models have predominantly been evaluated through separate downstream experiments, commonly focusing on classification or segmentation (Chen et al., 2025; Christensen et al., 2024; Jiang et al., 2026; Jiang et al., 2025; Jiao et al., 2024; Jin and Grzybowski, 2026; Kang et al., 2025; Kim et al., 2025; Le et al., 2026; Liu et al., 2025; Ma et al., 2026a; Maani et al., 2026; Meyer et al., 2026; Ouyang et al., 2020; She et al., 2026; Vukadinovic et al., 2026; Zhang et al., 2025b; Zheng et al., 2025; Zhou et al., 2026; Zhou et al., 2025). It remains unclear whether a single ultrasound analysis system can simultaneously support heterogeneous output spaces, such as image-level labels, pixel-wise masks, bounding boxes, and anatomical landmarks, while maintaining performance across different organs, diseases, devices, institutions, and patient populations. Establishing a rigorous benchmark for this broader capability is essential for determining whether foundation models are genuinely progressing toward generalist ultrasound intelligence rather than merely providing transferable backbones for collections of isolated tasks.

## *1.2 Challenge*

Developing a generalist ultrasound model presents challenges that extend beyond increasing the quantity of training data or the size of the network.

- The first challenge is the substantial domain heterogeneity inherent to ultrasound imaging. Unlike imaging modalities with comparatively standardized acquisition geometries, ultrasound images are produced through continuous interaction among the operator, transducer, imaging system, and patient. Variations in probe orientation, acoustic settings, body habitus, anatomical visibility, scanner hardware, and manufacturer-specific processing can produce markedly different image distributions for the same clinical target. Models may consequently learn shortcuts associated with a particular device, annotation style, or clinical site instead of representations that reflect the underlying anatomy and pathology. Robust evaluation therefore assess not only in-domain accuracy but also performance under previously unseen clinical and geographical conditions.
- The second challenge arises from task heterogeneity. Segmentation, classification, detection, and landmark-based regression require fundamentally different prediction structures. Segmentation depends on spatially precise dense representations and accurate boundary recovery; classification requires discriminative global representations; detection requires simultaneous target recognition and localization; and landmark regression requires geometrically consistent localization of anatomically meaningful points. These tasks also differ in annotation density, class balance, object scale, image resolution, loss formulation, optimization dynamics, and clinical tolerance for error. Simple parameter sharing may benefit related tasks but can also produce feature competition and negative transfer when task gradients or data distributions are poorly aligned. A successful generalist model must therefore identify which representations should be shared, which should remain task-specific, and how information should be routed among prediction heads.

- A third challenge concerns the adaptation of pretrained representations. Foundation models trained on natural images provide rich semantic features but encounter a considerable domain gap when applied to ultrasound, where clinically relevant information is often encoded in low-contrast textures, subtle boundaries, speckle patterns, and small anatomical structures. Conversely, ultrasound-specific foundation models may provide stronger modality priors but can still exhibit biases toward the organs, devices, and task categories represented during pretraining. Full fine-tuning may improve task adaptation but entails high computational cost and may cause overfitting or catastrophic forgetting. Parameter-efficient strategies, including low-rank adaptation, adapters, prompts, and task-aware feature routing, offer attractive alternatives, although their effectiveness across heterogeneous ultrasound tasks has not been systematically compared within a common evaluation framework.

## *1.3 Motivation*

To address the absence of a comprehensive benchmark for generalist ultrasound artificial intelligence, the Foundation Model Challenge for Ultrasound Image Analysis (FM-ULTRASOUND) was organized in conjunction with the 2026 IEEE International Symposium on Biomedical Imaging (ISBI). Unlike conventional benchmarks that focus on a single organ, disease, or prediction task (Bai et al., 2026a; Bai et al., 2026b; Bai et al., 2025; Bai et al., 2026c; De Luca et al., 2018; Lerendegui et al., 2024; Rueda et al., 2014; Sappia et al., 2025; Xiao et al., 2020), FM-ULTRASOUND was designed to determine whether a single submitted system could support a broad spectrum of ultrasound applications under a standardized and reproducible evaluation protocol. Specifically, the benchmark encompasses four complementary task categories (i.e., segmentation, classification, detection, and landmark-based regression) which collectively represent the principal computational operations required in contemporary ultrasound image analysis.

The FM-ULTRASOUND benchmark comprises 69,105 ultrasound images, including 117 independent external testing images. These data were acquired using approximately 24 scanner models from more than 10 manufacturers and cover over 30 anatomical structures and pathological targets across maternal-fetal, cardiac, abdominal, vascular, pulmonary, breast, thyroid, ovarian, uterine, and other clinically relevant applications. Participants were required to address 27 subtasks, comprising 12 segmentation, nine classification, three detection, and three landmark-based regression subtasks. This breadth of tasks, anatomical regions, pathological conditions, and acquisition devices was intended to prevent benchmark performance from being dominated by a single organ, disease, or high-volume dataset and to enable a more realistic assessment of transferable ultrasound representations.

Although all 27 subtasks were evaluated, the official leaderboard was determined using 12 subtasks with fully private test data, comprising six segmentation, two classification, one detection, and three regression subtasks. This evaluation design minimized the potential for data leakage from previously released public datasets and enabled an unbiased comparison of the submitted methods. To ensure that the overall ranking reflected balanced multi-task capability rather than specialization in a single task category, the normalized segmentation, classification, detection, and regression scores were equally weighted. Generalization was further assessed using an independent external cohort of 117 images involving one segmentation and one regression subtask. Because these images were collected in an unseen clinical environment, this external evaluation provided a dedicated assessment of model robustness across clinical sites, ultrasound devices, and patient populations.

Through FM-ULTRASOUND, this study establishes a large-scale and standardized benchmark for generalist ultrasound image analysis, enables a controlled comparison of foundation-model adaptation and heterogeneous multi-task learning strategies, and distinguishes in-domain performance from robustness under external domain shift. By systematically examining task-specific and overall performance, cross-task balance, computational considerations, generalization behavior, methodological failure modes, and the emerging potential of agentic orchestration, we aim to advance the development of ultrasound AI systems that are not only accurate on individual datasets but also robust, scalable, and transferable across the heterogeneous conditions encountered in clinical practice.

The remainder of this paper is organized as follows. Section 2 reviews related ultrasound datasets, multi-task learning approaches, and medical imaging foundation models. Section 3 describes the FM-ULTRASOUND challenge design, dataset composition, task definitions, evaluation metrics, and ranking protocol. Section 4 summarizes the participating methods. Section 5 presents the internal and external evaluation results. Section 6 discusses methodological trends, generalization performance, limitations, and future research directions. Finally, Section 7 concludes the paper.

# 2. Related Work

## *2.1 Related Challenges and Datasets*

In recent years, a growing number of challenges and public datasets have been established to facilitate the development and standardized evaluation of ultrasound image analysis methods (**Table 1**). By providing common datasets, evaluation protocols, and quantitative metrics, these initiatives have enabled more reproducible comparison of competing approaches and have contributed substantially to the development of artificial intelligence for ultrasound imaging (Bai et al., 2026a; Bai et al., 2026b; Bai et al., 2025; Bai et al., 2026c; Lin et al., 2025; Rueda et al., 2014; Sappia et al., 2025). However, the majority of existing benchmarks have been designed around relatively narrow anatomical or clinical settings, and consequently evaluate only a limited portion of the broader capabilities required for general-purpose ultrasound image understanding.

Most existing ultrasound benchmarks focus on a single organ, anatomical structure, lesion type, or closely related clinical objective. This trend is particularly evident in maternal–fetal ultrasound (Alshagathrh et al., 2025; Alzubaidi et al., 2023; Bai et al., 2025; Burgos-Artizzu et al., 2020; Dorosti et al., 2025; Duong et al., 2026; Li et al., 2025; Sendra-Balcells et al., 2023; Vallez et al., 2025; Wu et al., 2025; Yang et al., 2025). The Ultrasound (US) challenge (Rueda et al., 2014), Head Circumference 18 (HC18) (van den Heuvel et al., 2018), Fetal Abdominal Structures Segmentation Dataset (FASSD), and Abdominal Circumference Operator-agnostic UltraSound measurement (ACOUSLIC-AI) (Sappia et al., 2025), for example, primarily target fetal head, femur, or abdominal structures and their associated measurements, whereas Pubic Symphysis-Fetal Head Segmentation (PSFHS) and Intrapartum Ultrasound Grand Challenge (IUGC) focus on the fetal head and pubic symphysis for intrapartum assessment (Bai et al., 2026a; Bai et al., 2025; Bai et al., 2026c), and Fetal Ultrasound Grand Challenge (FUGC) concentrates on cervical analysis (Bai et al., 2026b). Similar target-specific designs are found in other clinical domains: Carotid Plaque Segmentation and Vulnerability Assessment in Ultrasound (CSV) Challenge focuses on carotid plaques, Fetal HearT UltraSound Segmentation and Sizing Challenge (FETUS) on the fetal heart, ThyroidXL and TN5000 on thyroid nodules (Bai et al., 2025; Duong et al., 2026), and Breast ultrasound lesion segmentation dataset (BUS-UCLM) on breast lesions (Vallez et al., 2025), while other datasets address specific targets such as liver lesions (Alshagathrh et al., 2025; Li et al., 2025), brain tumors (Dorosti et al., 2025), or bone surfaces (Wu et al., 2025). Although these benchmarks vary considerably in scale, data source, and methodological task, their evaluation settings are predominantly restricted to a particular anatomical region or clinical problem. As a result, strong performance on an individual benchmark mainly demonstrates competence within a predefined target domain and provides limited evidence regarding whether the same model can generalize across substantially different anatomical structures, sonographic appearances, and clinical applications.

Recent benchmarking efforts have begun to address this limitation by increasing anatomical diversity. As summarized in **Table 1**, Universal UltraSound Image Challenge 2025 (UUSIC25) includes seven anatomical targets, with 12,002 images collected from 11 data sources, and evaluates both segmentation and classification. Universal Multi-Organ Ultrasound Image and Video Analysis Challenge (UUSIVC2026) further extends the anatomical coverage to 14 organs using 13,502 images. By incorporating heterogeneous structures within a common evaluation framework, these benchmarks provide a more challenging setting for assessing cross-organ generalizability than conventional single-target datasets. Nevertheless, their methodological scope remains largely centered on segmentation and classification, leaving other important forms of ultrasound reasoning outside the same unified evaluation setting.

In parallel, several recent benchmarks have expanded the methodological scope of ultrasound analysis beyond conventional segmentation and classification. Trackerless 3D Freehand Ultrasound Reconstruction Challenge 2025 (TUS-REC2025) evaluates three-dimensional reconstruction of the left and right forearms from 170 ultrasound videos, representing a specialized setting for anatomy reconstruction. Foundation Model Challenge for Ultrasound Biometry (FoundUS) instead focuses on regression-based ultrasound biometry, comprising more than 200,000 images from at least seven data sources and covering 27 ultrasound parameters. Together with benchmarks for detection and landmark localization, these efforts illustrate that ultrasound image analysis involves substantially different forms of prediction, including anatomical delineation, disease recognition, object localization, landmark identification, quantitative measurement, and three-dimensional reconstruction. Importantly, however, these methodological advances have generally been explored in task-specific benchmarks rather than within a common multi-organ framework.

Taken together, the evolution summarized in **Table 1** reveals two complementary trends in contemporary ultrasound benchmarking: increasing anatomical diversity, from single-target to multi-organ datasets, and increasing task diversity, from segmentation and classification toward detection, landmark-based measurement, regression, and reconstruction. Consequently, a large-scale benchmark that simultaneously integrates heterogeneous anatomical targets, multiple clinical domains, and fundamentally different ultrasound analysis tasks within a unified evaluation framework remains lacking. In particular, systematic evaluation of segmentation, classification, detection, and landmark-based regression within a single benchmark is still needed to assess whether emerging generalist and foundation models can move beyond task-specific optimization toward broadly generalizable ultrasound image understanding.

**Table 1.** Summary of previous challenges/dataset related to ultrasound image analysis.

| Challenges | Conferences | Biometry | Method type | Dataset | Images/videos | Hospitals |
| --- | --- | --- | --- | --- | --- | --- |
| US | ISBI 2012 | Biparietal Diameter, Occipito-Frontal Diameter, Head Circumference, Femur Length | Segmentation | Private | 284 | 1 (UK) |
| A-AFMA | ISBI 2021 | Amniotic fluid | Landmark detection | Private | / | 1 (UK) |
| FUGC | ISBI 2025 | Cervical length | Segmentation | Public | 890 | 1 (Spain) |
| PSFHS | MICCAI 2023 | Angle of Progression | Segmentation | Public | 5,101 | 3 (China) |
| IUGC | MICCAI 2024 | Angle of Progression and Head Symphysis Distance | Segmentation | Public | 774/68,106 | 3 (China) |
| ACOUSLIC-AI | MICCAI 2024 | Abdomen circumference | Segmentation | Public | 592 | 3 (Sierra Leone, Tanzania, Netherlands) |
| FETAL_PLANE_DB | / | / | Classification | Public | 12,400 | 2 (Spain) |
| MFUSPAC | / | / | Classification | Public | 450 | 5 (Malawi, Egypt, Uganda, Ghana, Algeria) |
| FASSD | / | Abdomen circumference | Segmentation | Public | 1,500 | 1 (Brazil) |
| HC18 | / | Head circumference | Segmentation | Public | 1,334 | 1 (Netherlands) |
| DFHI | / | Head circumference | Segmentation, and object detection | Public | 3,832 | 3 (2 Spain and 1 Netherlands) |
| CSV 2026 | ISBI 2026 | Carotid Plaque | Segmentation, and classification | Public | 3,000 | 12 (China) |
| FETUS 2026 | ISBI 2026 | Heart | Segmentation, and classification | Public | 5000 | 7 (China) |
| UUSIC25 | MICCAI 2025 | Breast, thyroid, liver, kidney, fetal head, heart, and appendix | Segmentation, and classification | Public | 12,002 | 11(-) |
| TUS-REC2025 | MICCAI 2025 | Left and right forearms | Reconstruction | Public | 170 | 1 (UK) |
| UUSIVC2026 | MICCAI 2026 | 14 organs | Segmentation, and classification | Public | 13,502 | 3+ (-) |
| FoundUS | MICCAI 2026 | 27 ultrasound parameters | Regression | Public | 20,000+ | 7+ (-) |
| UltraBones100k | / | Fibula, tibia, and foot bone surfaces | Segmentation | Public | >100,000 | 1 (-) |
| Liver lesion | / | Liver | Segmentation | Private | 519 | 1 (China) |
| NAFLD | / | Steatosis and fibrosis | classification | Public | 10,352 | 2 (Saudi) |
| ThyroidXL | / | Thyroid nodule | Classification, detection, and segmentation | Public | 11,635 | 1 (Vietnam) |
| Annotated US | / | 13 categories | Classification | Public | 1,833 | 1 (China) |
| BUS-UCLM | / | Breast | Classification, detection, and segmentation | Public | 683 | 1 (Spain) |
| Brain tumor | / | Brain | Segmentation | Public | 1,856 | 1 (-) |
| TN5000 | / | Thyroid nodule | Detection and classification | Public | 5,000 | 1 (China) |

## ***2.2 State-of-the-art Foundation Model for Ultrasound Image Analysis***

Foundation models offer a generalizable paradigm by learning transferable representations from large and heterogeneous datasets through self-supervised learning, masked image modeling, contrastive learning, or multimodal pretraining (Moor et al., 2023). These representations can subsequently be adapted to downstream applications through fine-tuning, prompting, parameter-efficient adaptation, or task-specific prediction heads. From the perspective of task coverage, ultrasound foundation models have progressively evolved from classification- or segmentation-oriented models to joint classification–segmentation models and, more recently, to multi-task systems involving detection, regression, image enhancement, text generation, and visual question answering (**Table 2**).

Early ultrasound foundation models predominantly focused on image- or study-level classification, including organ recognition, standard-plane identification, imaging-view classification, lesion characterization, and disease diagnosis. URFM represents a multi-organ classification-oriented model pretrained on more than one million unlabeled images from 15 anatomical organs using representation-based masked image modelling. Rather than reconstructing raw pixels alone, URFM employed high-level BiomedCLIP representations as learning targets, thereby reducing the influence of speckle noise and encouraging the extraction of clinically meaningful semantic features (Kang et al., 2025). In contrast, EchoCLIP and EchoPrime were developed for the single-organ domain of echocardiography but extended conventional classification through language supervision. EchoCLIP aligned 1,032,975 echocardiographic videos with corresponding expert interpretations using vision–language contrastive learning, supporting cardiac classification and language-enabled interpretation (Christensen et al., 2024). EchoPrime further integrated information from complete multi-view echocardiographic examinations through video–text contrastive learning, view classification, anatomical attention, multi-view feature aggregation, and retrieval-augmented interpretation, enabling classification and text-based interpretation across a broad range of cardiac conditions (Vukadinovic et al., 2026). These studies demonstrate the value of self-supervised and multimodal pretraining for learning global semantic representations; however, classification-oriented models provide limited information about the precise location, boundary, and geometry of clinically relevant structures.

To provide the spatial information absent from image-level classification, segmentation-oriented foundation models were developed to transfer large-scale visual representations to the pixel-level delineation of organs and lesions. This direction has been strongly influenced by SAM (Huang et al., 2024; Ma et al., 2024; Mazurowski et al., 2023), although its direct application to ultrasound is limited by the substantial domain gap between natural and ultrasound images, including speckle noise, acoustic shadows, low contrast, and incomplete anatomical boundaries. AoP-SAM addressed this issue in a single clinical domain by adapting SAM to fetal head–pubic symphysis segmentation in intrapartum ultrasound, demonstrating both the potential of large-scale natural-image pretraining and the necessity of ultrasound-specific adaptation (Zhou et al., 2025). Subsequent models expanded segmentation from individual anatomical applications to multiple organs. MOFO combined a shared visual branch with task prompts and anatomical-prior constraints to learn organ-invariant representations while retaining target-specific anatomical information across ten organs (Chen et al., 2025). Jiang et al. proposed an ultrasound-specific UltraSAM incorporating frequency-domain convolution, spatial–frequency feature interaction, and low-rank adaptation to improve segmentation with limited annotations across ten public datasets (Jiang et al., 2026). Independently, Meyer et al. developed another model named UltraSam using more than 280,000 image–mask pairs from 43 open-access datasets spanning 20 clinical applications, achieving strong interactive segmentation performance across heterogeneous and previously unseen structures (Meyer et al., 2026). Although these methods substantially broadened the anatomical scope of ultrasound segmentation, their generality remained largely confined to a single output type—pixel-wise masks.

Recognizing that global semantic recognition and local anatomical delineation provide complementary clinical information, the next stage of development focused on shared visual encoders capable of supporting both classification and segmentation. Within a single-organ setting, EchoNet-Dynamic provided an early large-scale precursor by demonstrating that spatiotemporal video learning from 10,030 echocardiographic videos could support both cardiac classification and left-ventricular segmentation (Ouyang et al., 2020). EchoFM subsequently introduced self-supervised spatiotemporal-consistent masking and periodicity-driven contrastive learning using more than 290,000 echocardiographic videos covering 26 views, thereby improving transferable classification and segmentation within the cardiac domain (Kim et al., 2025). Multi-organ models further extended this paradigm. USFM was pretrained on more than two million images from 12 organs and combined organ-balanced sampling with spatial–frequency dual masked image modeling to support classification, segmentation, and image enhancement with improved label efficiency (Jiao et al., 2024). UltraFedFM employed federated self-supervised learning across 16 institutions in nine countries, using more than one million images covering 19 organs and ten ultrasound modalities to enable privacy-preserving classification and segmentation (Jiang et al., 2025). OpenUS combined a Vision Mamba backbone with global–local masked contrastive learning and self-adaptive masking using publicly accessible multi-organ datasets, emphasizing openness and reproducibility (Zheng et al., 2025). TinyUSFM further introduced feature-gradient-guided coreset selection and knowledge distillation to preserve multi-organ classification and segmentation performance while using only 6.36% of USFM’s parameters and 6.40% of its computational cost (Ma et al., 2026a). These studies demonstrate that a common encoder can support both global and dense prediction tasks, but their evaluations remain dominated by classification and segmentation, providing limited evidence regarding object detection and quantitative regression.

The limited task coverage of classification–segmentation models has motivated the development of broader systems incorporating detection, regression, enhancement, text generation, and visual question answering. FetalCLIP was pretrained on 210,035 fetal ultrasound image–text pairs using multimodal contrastive learning and supported classification, segmentation, and detection within fetal ultrasound (Maani et al., 2026). Sonomate similarly focused on fetal ultrasound but aligned real-world ultrasound videos with transcribed sonographer speech through coarse-grained video–text and fine-grained image–sentence alignment, enabling classification, anatomy detection, and visual question answering (Guo et al., 2026). Other models have pursued broader multi-organ capabilities. EchoVLM employed a dynamic mixture-of-experts vision–language architecture trained on 208,941 cases and 1.47 million key frames covering seven anatomical systems and supported classification, text generation, and visual question answering through task- and content-aware expert routing (She et al., 2026). EchoCare was pretrained on 4.5 million ultrasound images collected from more than 23 countries and used hierarchical self-supervised learning to capture representations across body regions, organs, and local anatomical structures. It was evaluated on classification, segmentation, regression, and image-enhancement tasks across multiple anatomical systems (Zhang et al., 2025b). These models represent an important transition from single-organ multi-task learning toward multi-organ and multimodal ultrasound intelligence.

Overall, ultrasound foundation models have progressed along two closely related dimensions: their task coverage has expanded from classification or segmentation to joint classification–segmentation and broader multi-task analysis, while their anatomical coverage has evolved from single-organ models to multi-organ systems. Existing models have generally been evaluated using different datasets, task-specific heads, adaptation protocols, data partitions, metrics, and test-access policies, making direct comparison difficult and potentially confounding representation generality with task-specific optimization. More importantly, no existing model or benchmark simultaneously and systematically evaluates pixel-level segmentation, image-level classification, object-level detection, and landmark-based regression under a unified and controlled protocol. This gap directly motivates FM-ULTRASOUND, which is designed to determine whether foundation models can maintain balanced performance across these four fundamental ultrasound analysis tasks and across diverse anatomical structures, clinical targets, devices, institutions, and external domains.

**Table 2.** Representative foundation models and benchmarks for ultrasound image analysis.

| Model | Organs | Dataset | Tasks | References |
| --- | --- | --- | --- | --- |
| URFM | 15 anatomical organs | 1,003,465 | Classification | Kang et al. (2025) |
| EchoCLIP | Heart | 1,032,975 | Classification, Text generation | Christensen et al. (2024) |
| EchoPrime | Heart | 12,124,168 | Classification, Text generation | Vukadinovic et al. (2026) |
| UltraSam | 20 clinical applications | >280,000 | Segmentation | Meyer et al. (2026) |
| MOFO | 10 organs | 7,039 | Segmentation | Chen et al. (2024) |
| UltraSAM | 8 organs | - | Segmentation | Jiang et al. (2025) |
| AoP-SAM | Pubic symphysis and fetal head | 4,700 | Segmentation | Zhou et al. (2025) |
| EchoNet-Dynamic | Heart | 10,030 | Classification; Segmentation | Ouyang et al. (2020) |
| USFM | 12 organs | >2,000,000 | Classification; Segmentation | Jiao et al. (2024) |
| TinyUSFM | 15 organs | 200,000 | Classification; Segmentation | Ma et al. (2026) |
| OpenUS | 10 organs | 296,000 | Classification; Segmentation | Zheng et al. (2025) |
| UltraFedFM | 19 organs | >1,000,000 | Classification; Segmentation | Jiang et al. (2025) |
| EchoFM | Heart | >290,000 | Classification; Segmentation | Kim et al. (2025) |
| FetalCLIP | Fetus | 210,035 | Classification; Segmentation; Detection | Maani et al. (2026) |
| U2-BENCH | 15 anatomical regions | 7,241 | Classification; Detection; Regression; Text generation | Le et al. (2026) |
| EchoCare | 52 organs | >4,500,000 | Classification; Segmentation; Regression; Enhancement | Zhang et al. (2025) |
| EchoVLM | 7 anatomical regions | 1,470,000 | Classification; Text generation; Visual Question Answering | She et al. (2026) |
| Sonomate | Fetus | 525 | Classification; Detection; Visual Question Answering | Guo et al. (2026) |

# 3. Materials and Setup

## *3.1 The FM-ULTRASOUND Challenge*

The FM-ULTRASOUND is a collaborative initiative organized in conjunction with the ISBI 2026 to enable rigorous, reproducible, and comprehensive evaluation of generalist ultrasound artificial intelligence. As a repeated event with fixed conference submission deadline, the FM-ULTRASOUND follows the submission timeline aligned with the ISBI 2026 schedule. FM-ULTRASOUND aims to advance ultrasound foundation models from task-specific adaptation toward robust, scalable, and clinically transferable multi-organ and multi-task analysis.

### *3.1.1 Organization*

We submitted a proposal to the ISBI challenge submission system to apply for our FM-ULTRASOUND

challenge. One can access our challenge proposal in the zenodo website (https://zenodo.org/records/15172238). At the same time, we applied for a codabench platform to run this challenge (https://www.codabench.org/competitions/15368/). After preparing all the dataset, we designed tasks, the distribution of dataset and evaluation metrics, and scheduled a timetable. In details, the training dataset was released on November 17, 2025, followed by the opening of registration on December 8, 2025. The submission platform became available on December 8, 2025, allowing participating teams to develop, validate, and iteratively submit their methods. Final submissions opened on January 1, 2026, and the submission deadline was January 15, 2026. Following the final evaluation and analysis of the submitted solutions, the challenge culminated with the FM-ULTRASOUND 2026 event on April 11, 2026, where the challenge results and leading solutions were presented.

### *3.1.2 Registration and Submission*

Prospective participants registered through the official challenge platform and accessed the baseline implementation, output specifications, and submission instructions through the FM-ULTRASOUND GitHub repository. The training dataset could be downloaded through Baidu Netdisk, OneDrive, or Google Drive. The submission process consisted of validation and final test phases. During the validation phase, teams submitted prediction files through Codabench to verify compliance with the output format specified in the repository README. Each team was allowed up to 20 validation submissions; the resulting scores were provided solely for sanity checking and were not considered in the final ranking or award determination. During the final test phase, each team submitted a Docker container capable of reproducing its inference environment on the private test set and was permitted one valid submission, defined as the container that executed successfully on the organizers’ server. If execution failed because of a technical issue, such as an environment error or runtime crash, the team was notified and allowed to correct the problem and resubmit; however, resubmission was not permitted for model-logic errors or unsatisfactory performance. Publicly available datasets and pretrained models were allowed, provided that all external resources were fully disclosed in the final method description.

### *3.1.3 Participants*

We define a benchmark framework for advancing foundation-model-based ultrasound image analysis across diverse organs and diseases (**Figure 1A**). Participants are allowed to adopt public datasets and pre-trained models to develop a unified model capable of performing multiple clinical tasks in ultrasound imaging. Specifically, the challenge addresses four complementary objectives: (i) automatic segmentation of anatomical structures and pathological regions across multiple organs; (ii) classification of clinically relevant categories, such as fetal presentation, disease status, and standard ultrasound planes; (iii) detection of clinically relevant anatomical structures and lesions in ultrasound images; and (iv) regression-based estimation of clinically important biometric parameters through landmark localization (**Figure 1B**). The challenge attracted 167 participants from 12 countries and received 596 submissions over the course of the competition. A total of 24 teams successfully completed the final testing phase, of which 12 finalist teams were included in the structured methodological and performance analysis presented in this paper (**Figure 1C**). These 12 teams collectively covered the top two performing teams across all subtasks, thereby ensuring that the analysis captured the leading methods for each evaluated task. For clarity, the team abbreviations used throughout the manuscript refer to both the participating teams and their corresponding methods, as summarized in **Table 3**. Members affiliated with the organizing institutions were permitted to participate but were ineligible for awards. Certificates and cash awards were presented to the overall top 10 teams and to the top-ranked team in each of the four task categories. All eligible teams were permitted to publish their own papers, and all authors were eligible to be included as co-authors of the challenge paper.

**Table 3.** Winning Team Information of the FM-ULTRASOUND.

| Team | Members | Affiliation | Tasks | | | | Overall |
|---|---|---|---|---|---|---|---|
| | | | **Classification** | **Segmentation** | **Detection** | **Regression** | |
| T1 | Yixuan Zhang, Qing Xu, Yue Li, Xiangjian He, Zhen Chen, | University of Nottingham Ningbo China; University of Nottingham; The Hong Kong Polytechnic University | Runner-up | | | | Winner |
| T2 | Chen Ma, Yunshu Li, Junhu Fu, Shuyu Liang, Yuanyuan Wang, Yi Guo | Fudan University | | | | Runner-up | Runner-up |
| T3 | Hongshun Ling, Jinjing Wu, Shao Tong, Li Zhang, | South-Central Minzu University | | | | | |
| T4 | Zi Yang, Zengxing Li, Qingchen Liu, Kun Wang, Yu Fu | Lanzhou University；Gansu University of Chinese Medicine；Lanzhou Jiaotong University | | | | | |
| T5 | Hui Wan, Libin Lan | Chongqing University of Technology | | Runner-up | | | |
| T6 | Hao Yang, Yue Qi, Zheng Li, Guoquan Ning, Jiuhong Jiang, Fang Bai, Zhichao Miao | ShanghaiTech University；Beijing University of Technology；Dalian University of Technology；Guangzhou National Laboratory | Winner | | | | |
| T7 | Anshuman Swain, Gautham Krishna Priya, Aniketh Vijesh | Amrita Vishwa Vidyapeetam | | | | | |
| T8 | Junjie Hu, Zhikai Yang, Rodrigo Moreno, Guangyuan Li, Felix Nieto Del Amor | Uppsala University; KTH Royal Institute of Technology | | Winner | | | |
| T9 | Yubo Tan, Yong-Jie Li, Xiao Zhang, Shiye Wang | University of Electronic Science and Technology of China | | | Winner | Winner | |
| T10 | Ufaq Khan, Mohammad Yaqub, Lekkala Sai Teja, Ayuba Shakiru, Yutong Xie, Muhammad Haris Khan, Muhammad Bilal | MBZUAI；National Institute of Technology；Birmingham City University | | | | | |
| T11 | Wenpei Liu, Leshui Dong, Zhihan Zhang, Xiuyun Liu, Runnan He, Dong Ming | Tianjin University | | | Runner-up | | |
| T12 | Xuwen Qiu, Xi Chen, Xin Fang, Xuezhi Zhang, Dong Liang, Yiyao Zhu, Lyuyang Tong, Bo Du | Wuhan University | | | | | |

## *3.2 Dataset*

The FM-ULTRASOUND benchmark was designed to evaluate generalist ultrasound models under substantial heterogeneity in task type, anatomical target, clinical application, geographical origin, and imaging device. The benchmark comprised 69,105 ultrasound images, including an internal challenge dataset of 68,988 images for model development and in-domain evaluation and an independent external cohort of 117 images reserved exclusively for cross-domain generalization assessment (**Figure 1D**). The internal dataset was partitioned into 40,388 training images, 6,743 validation images, and 21,857 test images (**Figure 2A** and **Table 4**). The data were derived from two well-defined and traceable sources: publicly released datasets with documented provenance and retrospective clinical cohorts contributed by collaborating medical institutions under institutional ethical approval.

The benchmark encompassed 27 subtasks across four task categories, including 12 segmentation, nine classification, three detection, and three landmark-based regression subtasks. As shown in Fig. 2A, the segmentation component contained 15,991 training, 2,674 validation, and 9,584 internal test images; the classification component contained 16,362, 2,727, and 8,191 images, respectively; the detection component contained 4,333, 725, and 2,171 images; and the regression component contained 3,702, 617, and 1,911 images. The external cohort additionally contained 57 images for fetal-head segmentation and 60 images for fetal-femur landmark regression. Representative examples in **Figure 2B** illustrate the heterogeneous prediction outputs required by the benchmark, ranging from pixel-wise anatomical and lesion segmentation and image-level classification to bounding-box localization and landmark-based biometric estimation.

The benchmark further incorporated substantial anatomical, geographical, and acquisition diversity. More than 30 anatomical structures and pathological targets were represented across maternal–fetal, cardiac, vascular, abdominal, pulmonary, breast, thyroid, ovarian, uterine, and other clinically relevant applications. The complete benchmark included data from 12 countries, acquired using approximately 24 scanner models from more than 10 manufacturers, including GE Healthcare, Mindray, Esaote, Siemens, Philips, Toshiba, Aloka, Edan, Clarius, Lian-med, and Youkey. As detailed in **Table 4**, individual subtasks also exhibit considerable within-task domain variability. This heterogeneous composition was intended to prevent benchmark performance from being dominated by a single high-volume dataset, anatomical region, disease, or acquisition environment. More importantly, the benchmark explicitly separated in-domain challenge evaluation from external generalization assessment. The former was performed using the internal challenge dataset, with the official ranking determined from fully private test data, whereas the latter used an independent external cohort that was never involved in model development or official in-domain evaluation.

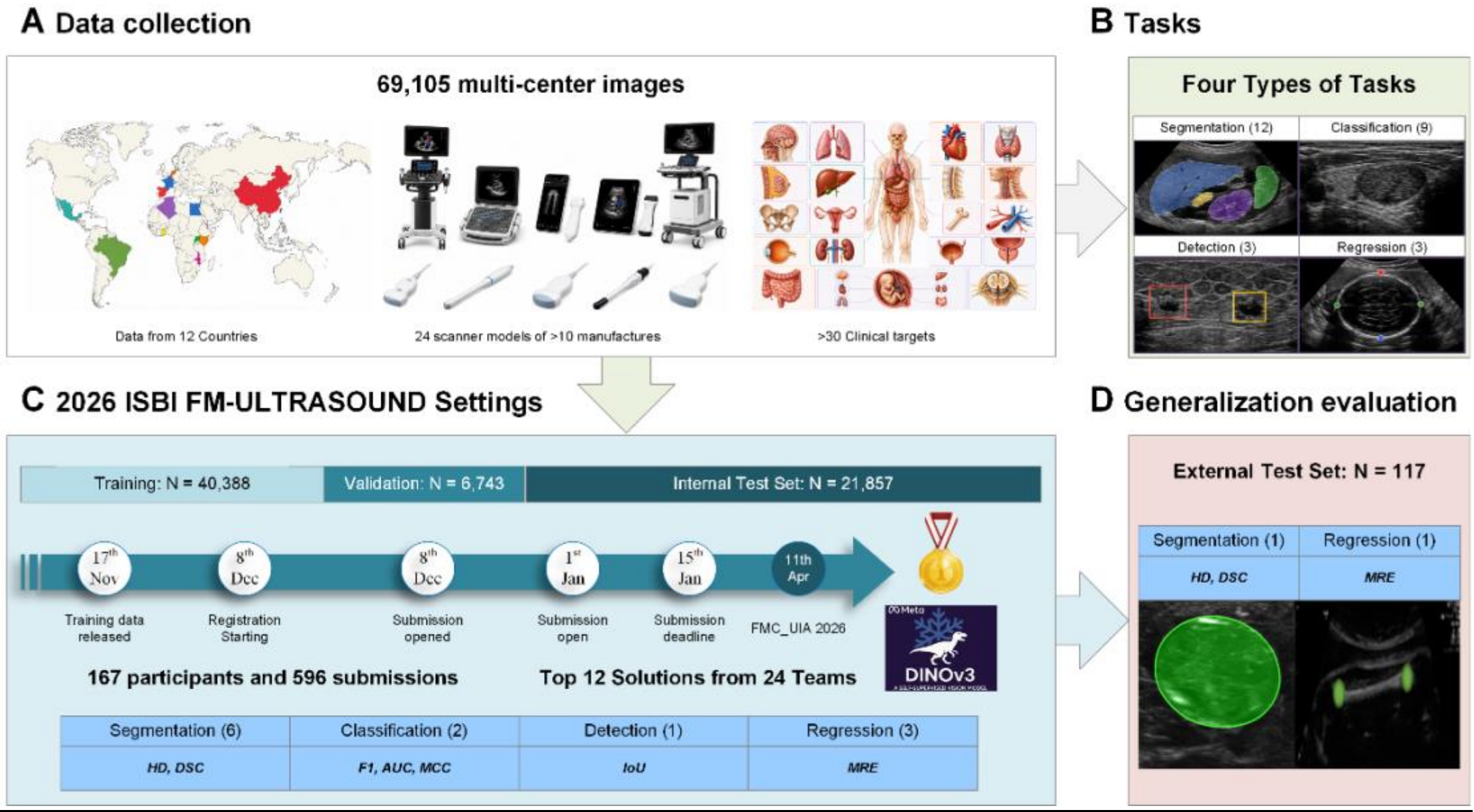

**Figure 1. Overview of the FM-ULTRASOUND 2026 challenge dataset, tasks, challenge settings, and generalization evaluation. (A)** Data collection comprises 69,105 multi-center ultrasound images collected from 12 countries using 24 scanner models from more than 10 manufacturers, covering over 30 clinical targets. **(B)** The benchmark encompasses four types of ultrasound image analysis tasks: segmentation (12 subtasks), classification (9 subtasks), detection (3 subtasks), and regression (3 subtasks). **(C)** Challenge settings and timeline. The dataset was divided into 40,388 training images, 6,743 validation images, and 21,857 internal test images. The challenge attracted 167 participants and received 596 submissions, with 24 teams completing the final evaluation and the top 12 solutions included in the methodological analysis. Official ranking was performed on 12 private subtasks, including six segmentation, two classification, one detection, and three regression subtasks, using HD and DSC, F1, AUC and MCC, IoU, and MRE as task-specific evaluation metrics. **(D)** Generalization evaluation was conducted on an independent external test set of 117 images, comprising one segmentation and one regression subtask, to assess model robustness to previously unseen data distributions.

### *3.2.1 Challenge Dataset*

The internal challenge dataset comprised 68,988 ultrasound images, including 40,388 training, 6,743 validation, and 21,857 test images. Publicly sourced images were obtained from formally released research datasets with documented provenance (Al-Dhabyani et al., 2020; Bai et al., 2026a; Bai et al., 2026b; Bai et al., 2025; Bai et al., 2026c; Boumeridja et al., 2025; Burgos-Artizzu et al., 2020; Chen et al., 2024a; Chen et al., 2024b; Gong et al., 2023; Hou et al., 2024; Katumba et al., 2025; Kumar et al., 2025; Leclerc et al., 2019; Li et al., 2021; Lu et al., 2022b; Niu et al., 2026; Pawłowska et al., 2024; Tak et al., 2026; Vallez et al., 2025; van den Heuvel et al., 2018; Zhang et al., 2025a; Zhang et al., 2025d; Zhao et al., 2022), while the private component consisted of retrospective clinical data contributed by collaborating institutions under the corresponding institutional ethical approvals. All challenge data are released under the Creative Commons Attribution 4.0 International (CC BY 4.0) license. **Table 4** summarizes the number of images, country of origin, imaging device, and public/private status for each subtask and dataset split. This challenge consists of four tracks. The segmentation track includes 12 heterogeneous subtasks covering breast tumor (BT), heart, carotid artery (CA), cervix, cervical os (CO), fetal abdomen organs (FAO), fetal head (FH), fetal heart (FHeart), fetal head and pubic symphysis (FHPS), fetal lung (FLung), ovary tumor (OT), and thyroid nodule (TN). The classification track contains nine heterogeneous subtasks: two-class breast tumor classification (BT (2)), three-class breast tumor classification (BT (3)), eight-class fetal head position classification (FHP (8)), six-class fetal plane classification (FP (6)), eight-class fetal breech position classification (FBP (8)), two-class liver tumor classification (LT (2)), two-class lung disease classification (LD (2)), three-class fetal lung classification (FL (3)), and six-class abdominal-organ classification (AO (6)). The detection track comprises three heterogeneous ultrasound subtasks for spinal cord (SC), uterine fibroid (UF), and thyroid nodule (TN). The landmark-based regression track includes three clinically relevant ultrasound subtasks, namely angle of progression (AoP), cervical length (CL), and femoral length (FL). **Figure 2A** illustrates the data distribution of training, validation, internal test, and external test sets across the four tasks, while **Figure 2B** presents representative images for each task category.

Although predictions were evaluated across all 27 subtasks, the official challenge ranking was based exclusively on 12 subtasks with fully private test data, comprising six segmentation, two classification, one detection, and three regression subtasks. The corresponding test images were withheld from participants throughout the challenge and were evaluated centrally by the organizers using the submitted inference containers. This design reduced the potential influence of prior exposure to publicly released datasets, test-set leakage, and dataset-specific adaptation, thereby providing a more controlled basis for comparing the submitted methods. All private clinical data contributing to the official-ranking subtasks were retrospectively collected under protocols reviewed and approved by the relevant Institutional Review Boards (IRBs) or Ethics Committees. For the segmentation tasks, the FHPS data were approved by the Institutional Review Board of Guangzhou Women and Children’s Medical Center, Guangzhou, China (No. 405A01); the cervix data by the Institutional Review Board of Zhujiang Hospital, Southern Medical University, Guangzhou, China (No. 2023-SYJS-023); the CO data and the FH by the Institutional Review Board of the First Affiliated Hospital of Jinan University, Guangzhou, China (No. JNUKY-2022-019); the FL data by the same institution (No. JNUKY-2023-050); and the heart data by the Institutional Review Board of Guangzhou Women and Children’s Medical Center (No. 279A01). For the classification tasks, the FHP (8) and FBP (8) data were collected under approval from the Institutional Review Board of the First Affiliated Hospital of Jinan University (No. JNUKY-2022-019), while the FL classification data were collected under approval No. JNUKY-2023-050 from the same institution. The private TN detection data were approved by the Institutional Review Board of the First Affiliated Hospital of Naval Military Medical University, Shanghai, China (No. CHEC2025-077). For the regression tasks, AoP, CL, and FL data were collected under approval from the Institutional Review Board of the First Affiliated Hospital of Jinan University (No. JNUKY-2022-019). All private images were de-identified before their inclusion in the benchmark. The requirement for individual informed consent was waived by the respective ethics committees where applicable because of the retrospective study design and the use of de-identified medical imaging data.

### *3.2.2 External Generalization Dataset*

To evaluate robustness beyond the data distributions represented in the internal challenge dataset, an independent external cohort of 117 private ultrasound images acquired in Kenya was used exclusively for generalization assessment. This cohort was completely separated from the internal benchmark and was not used during model training, validation, model selection, or official in-domain testing. It comprised two subtasks: FH segmentation using 57 images and FL landmark regression using 60 images. **Table 4** shows that these images were acquired in Kenya. The study protocol governing the collection and use of the external cohort was reviewed and approved by the relevant ethics committee at Aga Khan University (AKU), Kenya (No. 2021/IERC_155 (v4)). Owing to ethical and data-governance restrictions, the underlying images could not be publicly released or transferred outside the authorized environment. Accordingly, evaluation was performed within a controlled computing environment in Europe, and only the resulting performance metrics were returned for subsequent analysis.

All images were first identified as clinically valid standard biometric planes from blind-sweep ultrasound videos by an experienced sonographer. Reference annotations were subsequently produced in accordance with the ISUOG Practice Guidelines (Bilardo et al., 2023; Salomon et al., 2013; Salomon et al., 2019) by four professional sonographers with 15–20 years of experience. Images were randomly assigned such that each image was independently annotated by one sonographer following a standardized annotation protocol. For FH segmentation, the outer skull boundary was represented by an ellipse defined by its center, semi-major and semi-minor axes, and rotation angle, which was subsequently converted into a binary mask for segmentation evaluation. For FL regression, the long axis of the ossified femoral shaft was represented by a straight line connecting its proximal and distal endpoints, providing the two anatomical landmarks required for regression-based biometry. All annotations were stored in JSON format, with an average annotation time of approximately 40–50 s per image. An important limitation is that annotation-related uncertainty could not be characterized. Since each image was associated with only one consensus reference mask, the extent to which model performance approached the variability between expert annotators remains unknown.

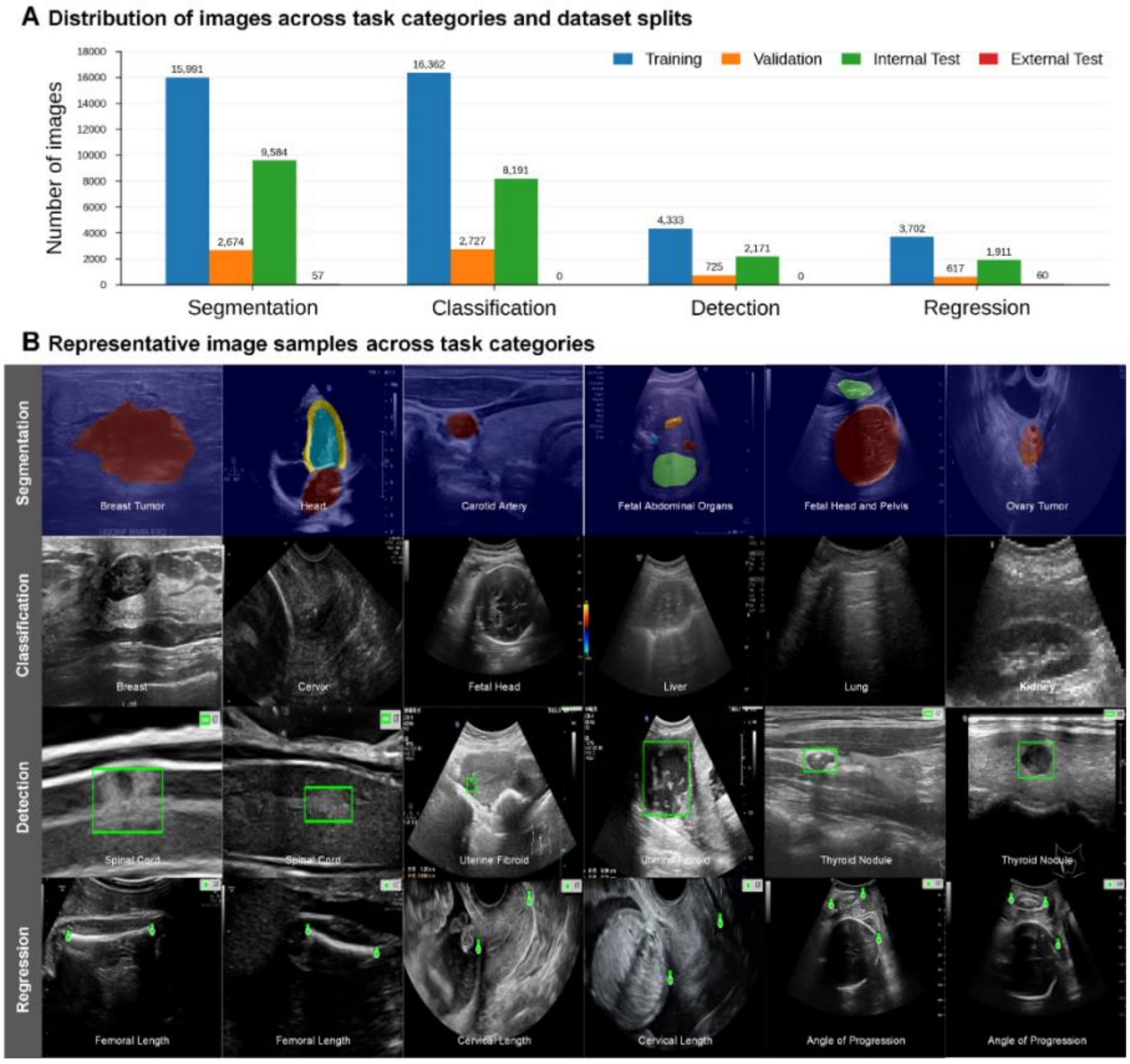

**Figure 2. Distribution and representative examples of the FM-ULTRASOUND benchmark dataset.** **(A)** Distribution of ultrasound images across the four task categories and dataset splits. **(B)**

Representative ultrasound images illustrating the anatomical and clinical diversity of the four task categories.

**Table 4**. Clinical and imaging variables across the FM-ULTRASOUND benchmark datasets.

| **Targets** | **Training (**40,388**)**<br>(Country/Device/Public) | **Validation (**6,743**)**<br>(Country/Device/Public) | **Testing (**21,857**)**<br>(Country/Device/Public) | **External Testing (**117**)**<br>(Country/Device/Public) |
| --- | --- | --- | --- | --- |
| **Segmentation Tasks** | | | | |
| FHPS | 3059<br>(China/Voluson P8, Esaote MyLab, Lian-med ObEye, and Youkey Q7/Yes) | 511<br>(China/Voluson P8, Esaote MyLab, Lian-med ObEye, and Youkey Q7/Yes) | 1584<br>(China/Voluson P8, Esaote MyLab, Lian-med ObEye, and Youkey Q7/**No**) | - |
| Cervix | 261<br>(China/Voluson E8/**No**) | 44<br>(China/Voluson E8/**No**) | 1595<br>(China/Voluson E8/**No**) | - |
| CO | 327<br>(China/Esaote M8/Yes) | 55<br>(China/Esaote M8/ Yes) | 164<br>(China/Esaote M8/**No**) | - |
| FH | 2311<br>(Netherlands, Spain, Malawi, Egypt, Uganda, Ghana, Algeria/Voluson E6, 730, S8, E8, P8, S10, Mindray DC-N2, Aloka, Siemens, Edan DUS 60 /Yes) | 386<br>(Netherlands, Spain, Malawi, Egypt, Uganda, Ghana, Algeria/Voluson E6, 730, S8, E8, P8, S10, Mindray DC-N2, Aloka, Siemens, Edan DUS 60 /Yes) | 1157<br>(Netherlands, Spain, Malawi, Egypt, Uganda, Ghana, Algeria/Voluson E6, 730, S8, E8, P8, S10, Mindray DC-N2, Aloka, Siemens, Edan DUS 60 /Yes) | 57<br>(Kenya/ Voluson E10, LOGIQE9, LOGIQE10<br>Mindray DC 75, DC 70/**No**) |
| FL | 1852<br>(China/Voluson E10, E6, E8, P8/**No**) | 310<br>(China/Voluson E10, E6, E8,P8/**No**) | 927<br>(China/Voluson E10, E6, E8,P8/**No**) | - |
| CA | 659<br>(-/Mindary UMT-500Plus/Yes) | 110<br>(-/Mindary UMT-500Plus/Yes) | 331<br>(-/Mindary UMT-500Plus/Yes) | - |
| FHeart[b] | 177<br>(China/-/Yes) | 30<br>(China/-/Yes) | 93<br>(China/-/Yes) | - |
| FAO[c] | 952<br>(Brazil/Siemens Acuson, Voluson 730, Philips-EPIQ Elite/Yes) | 159<br>(Brazil/Siemens Acuson, Voluson 730, Philips-EPIQ Elite/Yes) | 447<br>(Brazil/Siemens Acuson, Voluson 730, Philips-EPIQ Elite/Yes) | - |
| OT | 881<br>(China/Mindray Resona8/Yes) | 147<br>(China/Mindray Resona8/Yes) | 441<br>(China/Mindray Resona8/Yes) | - |
| BT | 2219<br>(China, Spain, Brazil, Mexico, Egypt/ LOGIQ E9, LOGIQ E9 Agile, GE Logiq 5, Logiq 7, U-Systems, Toshiba Aplio 300, Siemens ACUSON S2000TM/Yes) | 372<br>(China, Spain, Brazil, Mexico, Egypt/ LOGIQ E9, LOGIQ E9 Agile, GE Logiq 5, Logiq 7, U-Systems, Toshiba Aplio 300, Siemens ACUSON S2000TM/Yes) | 1118<br>(China, Spain, Brazil, Mexico, Egypt/ LOGIQ E9, LOGIQ E9 Agile, GE Logiq 5, Logiq 7, U-Systems, Toshiba Aplio 300, Siemens ACUSON S2000TM/Yes) | - |
| TNe | 2094<br>(China /GE Logiq E9, ARIETTA 850, RESONA 70B/Yes) | 350<br>(China /GE Logiq E9, ARIETTA 850, RESONA 70B/Yes) | 1049<br>(China /GE Logiq E9, ARIETTA 850, RESONA 70B/Yes) | - |
| Heart | 1199<br>(France /GE Vivid E95/Yes) | 200<br>(France /GE Vivid E95/Yes) | 678<br>(China/Voluson E10, E6, E8,P8/**No**) | - |
| **Classification Tasks** | | | | |
| FHP (8) | 2546<br>(China/ Lian-med ObEye/**No**) | 423<br>(China/ Lian-med ObEye/**No**) | 1274<br>(China/ Lian-med ObEye/**No**) | - |
| FBP (8) | 483<br>(China/ Lian-med ObEye/**No**) | 77<br>(China/ Lian-med ObEye/**No**) | 242<br>(China/ Lian-med ObEye/**No**) | - |
| LD (2) | 636<br>(Uganda/Clarius C3 and C5/Yes) | 107<br>(Uganda/Clarius C3 and C5/Yes) | 319<br>(Uganda/Clarius C3 and C5/Yes) | - |
| LP (6) | 7439<br>(Spain/Voluson E6, S8, S10, Aloka/Yes) | 1240<br>(Spain/Voluson E6, S8, S10, Aloka/Yes) | 3721<br>(Spain/Voluson E6, S8, S10, Aloka/Yes) | - |
| BT (3) | 876<br>(Mexico, Egypt/Siemens ACUSON S2000TM, LOGIQ E9, Agile/Yes) | 147<br>(Mexico, Egypt/Siemens ACUSON S2000TM, LOGIQ E9, Agile/Yes) | 440<br>(Mexico, Egypt/Siemens ACUSON S2000TM, LOGIQ E9, Agile/Yes) | - |
| BT (2) | 555<br>(China /-/Yes) | 93<br>(China /-/Yes) | 279<br>(China /-/Yes) | - |
| LT (2) | 3279<br>(- / Logiq7, Logiq9/Yes) | 547<br>(- / Logiq7, Logiq9/Yes) | 1640<br>(- / Logiq7, Logiq9/Yes) | - |
| AO (6) | 219<br>(-/-/Yes) | 37<br>(-/-/Yes) | 110<br>(-/-/Yes/No) | - |
| FL (3) | 329<br>(China/Voluson E10, E6, E8,P8/**No**) | 56<br>(China/Voluson E10, E6, E8,P8/**No**) | 166<br>(China/Voluson E10, E6, E8,P8/**No**) | - |
| **Detection Tasks** | | | | |
| TN | 2999<br>(China/GE Logiq E9 and S7/Yes) | 500<br>(China/GE Logiq E9 and S7/Yes) | 1501<br>(China/GE Logiq E9 and S7/**No**) | - |
| UF[d] | 516<br>(-/-/Yes) | 87<br>(-/-/Yes) | 258<br>(-/-/Yes) | - |
| SC | 818<br>(-/-/Yes) | 138<br>(-/-/Yes) | 412<br>(-/-/Yes) | - |
| **Regression Tasks** | | | | |
| AoP | 2818<br>(China/Voluson P8, Esaote MyLab, Lian-med ObEye, and Youkey Q7/Yes) | 470<br>(China/Voluson P8, Esaote MyLab, Lian-med ObEye, and Youkey Q7/Yes) | 1465<br>(China/Voluson P8, Esaote MyLab, Lian-med ObEye, and Youkey Q7/**No**) | - |
| CL | 260<br>(China/Voluson E8/**No**) | 44<br>(China/Voluson E8/**No**) | 134<br>(China/Voluson E8/**No**) | - |
| FL | 624<br>(Spain/Voluson E6, S8, S10, Aloka/**No**) | 103<br>(Spain/Voluson E6, S8, S10, Aloka/ **No**) | 312<br>(Spain/Voluson E6, S8, S10, Aloka/**No**) | 60<br>(Kenya/ Voluson E10, LOGIQE9, LOGIQE10<br>Mindray DC 75, DC 70/**No**) |

[a]10.17632/d4xt63mgjm.1, [b]10.5281/zenodo.14597550, [c]10.17632/4gcpm9dsc3.1, and [d]10.17632/n2zcmcypgb.2.

## ***3.3 Evaluation Metrics***

Given the heterogeneous prediction outputs involved in FM-ULTRASOUND, task-specific evaluation metrics were adopted for the four task categories. Segmentation was evaluated using the Dice similarity coefficient (DSC) and Hausdorff distance (HD); classification was evaluated using the area under the receiver operating characteristic curve (AUC), F1-score (F1), and Matthews correlation coefficient (MCC); detection was evaluated using intersection over union (IoU); and landmark-based regression was evaluated using mean radial error (MRE). These metrics characterize complementary aspects of model performance for pixel-wise delineation, image-level recognition, object localization, and anatomical landmark localization, respectively.

- **Segmentation.** Segmentation performance was evaluated using DSC and HD. Let $P$ and $G$ denote the predicted and ground-truth segmentation masks, respectively. DSC measures the spatial overlap between the two masks and is defined as:

  $$\text{DSC} = 2|P \cap G| / (|P| + |G|)$$

  where $|\cdot|$ denotes the number of pixels within a binary mask. DSC ranges from 0 to 1, with a higher value indicating greater agreement between the predicted and ground-truth segmentations.

  To additionally assess boundary accuracy, HD was calculated between the boundaries of the predicted and ground-truth masks. HD is a spatial metric helpful in evaluating the contours of segmentations as well as the spatial positions of the voxels. The HD between two finite point sets $A$ and $B$ is defined as

  $$\text{HD}(A, B) = max(h(A, B), h(B, A))$$

  $$h(A, B) = \|a - b\|$$

  where $a$ and $b$ are all pixels within $A$ and $B$. In contrast to DSC, a lower HD indicates better segmentation performance, reflecting a smaller maximum boundary discrepancy between the prediction and ground truth.

- **Classification.** Classification performance was assessed using AUC, F1, and MCC. AUC measures the ability of a classifier to discriminate between classes across different decision thresholds and is calculated as the area under the receiver operating characteristic curve. A higher AUC indicates stronger discriminative capability.

F1 summarizes the balance between precision and recall and is defined as:

$$F1 = 2 \times \text{Precision} \times \text{Recall} / (\text{Precision} + \text{Recall})$$

where $\text{Precision} = TP / (TP + FP)$ and $\text{Recall} = TP / (TP + FN)$, and TP, FP, and FN denote the numbers of true-positive, false-positive, and false-negative predictions, respectively.

MCC provides a balanced assessment based on all four elements of the confusion matrix and is particularly informative in the presence of class imbalance. It is defined as:

$$\text{MCC} = \frac{TP \times TN - FP \times FN}{\sqrt{[(TP + FP)(TP + FN)(TN + FP)(TN + FN)]}}$$

where TN denotes the number of true-negative predictions. MCC ranges from −1 to 1, where 1 represents perfect prediction, 0 indicates no correlation between the predicted and ground-truth labels, and −1 represents complete disagreement. Higher AUC, F1, and MCC values indicate better classification performance.

- **Detection.** Detection performance was evaluated using IoU, which quantifies the spatial overlap between the predicted bounding box $B_P$ and the corresponding ground-truth bounding box $B_G$. IoU is defined as:

$$\text{IoU} = |B_P \cap B_G| / |B_P \cup B_G|$$

IoU ranges from 0 to 1, with a higher value indicating greater spatial agreement between the predicted and ground-truth bounding boxes and, consequently, more accurate target localization.

- **Landmark-based regression.** Regression performance was evaluated using MRE, which measures the average Euclidean localization error between predicted anatomical landmarks and their corresponding ground-truth positions. Given a total of N landmarks across the test set, with predicted positions $\hat{p}_i \in R^2$ and ground-truth positions $p_i \in R^2$, MRE is defined as:

$$\text{MRE} = (1/N) \sum_{i=1}^{N} ||\hat{p}_i - p_i||_2$$

where $||\cdot||_2$ denotes the Euclidean norm. For each landmark, the ground-truth position serves as the reference location, and the localization error is measured as the radial Euclidean distance between the predicted and reference points. A lower MRE indicates more accurate anatomical landmark localization and, consequently, more reliable regression-based biometric estimation.

## *3.4 Ranking Scheme*

The competition employed a three-level hierarchical ranking scheme comprising metric-level, task-level, and challenge-level evaluations. This hierarchical design was introduced to accommodate the substantial heterogeneity among the four task categories and their associated evaluation metrics, while preventing the final leaderboard from being disproportionately influenced by any individual metric or task category.

- **Metric-level ranking.** At the first level, each evaluation metric was considered independently to characterize a specific aspect of model performance. Segmentation was evaluated using DSC and HD; classification was evaluated using AUC, F1, and MCC; detection was evaluated using IoU); and landmark-based regression was evaluated using MRE. Metric-level results were retained separately to enable direct comparison of participating methods with respect to each individual evaluation criterion. To analyze and compare performance, we adopted the following multi-step evaluation framework. Significance maps were generated to display the results of pairwise Wilcoxon signed-rank tests without explicit multiple-comparison correction across all pairwise evaluations. In these maps, yellow cells indicated statistically superior performance ($p < 0.05$) of the column method compared to the row method, whereas blue cells indicated statistically comparable performance; diagonal entries were intentionally left blank. All analyses were conducted using the ChallengeR toolkit, which provides standardized methods for reporting imaging challenge results.

- **Task-level ranking.** Because the evaluation metrics differ in numerical range and optimization direction, all raw metric values were transformed to a common scale before calculating task-level ranking scores. Specifically, min–max normalization was applied across all evaluated submissions. For metrics for which higher values indicate better performance, including DSC, AUC, F1, MCC, and IoU, the normalized score was calculated as

$$S_{norm} = (S - S_{min})/(S_{max} - S_{min})$$

where $S_{norm}$ denotes the normalized score (ranging from 0 to 1), $S$ is the original raw metric value, $S_{min}$ is the minimum raw value of the metric across all submissions, and $S_{max}$ is the maximum raw value of the metric across all submissions. For metrics (i.e., HD and MRE) where lower raw values indicate superior algorithm performance, raw values are inverted prior to normalization to ensure normalized scores are positively correlated with actual performance. Based on the above normalized scores, the calculation rules for each task-specific ranking score, paired with the core evaluation metrics for each task, are as follows:

**Segmentation Task Ranking Score ($S_{seg}$).** The segmentation task is evaluated by two core metrics that characterize spatial overlap and boundary alignment performance, with the ranking score integrating the normalized values of these two metrics with equal weighting, defined as:

$$S_{seg} = 0.5(S_{DSC} + S_{HD})$$

where $S_{DSC}$ and $S_{HD}$ are the normalized DSC score and normalized HD score of the segmentation task, respectively.

**Classification Task Ranking Score ($S_{cls}$).** The classification task is evaluated by three core metrics that comprehensively assess discriminative ability, balanced accuracy and prediction correlation, with the ranking score calculated as the unweighted arithmetic mean of the normalized values of these three metrics, defined as:

$$S_{cls} = \frac{1}{3}(S_{AUC} + S_{F1} + S_{MCC})$$

where $S_{AUC}$, $S_{F1}$ and $S_{MCC}$ are the normalized AUC score, normalized F1 score and normalized MCC score of the classification task, respectively.

**Detection Task Ranking Score ($S_{det}$).** The detection task is evaluated by IoU, the fundamental index for assessing bounding box localization accuracy, with the ranking score equivalent to the normalized IoU score, defined as: $S_{det}=S_{IoU}$.

**Regression Task Ranking Score ($S_{reg}$).** The regression task is evaluated by MRE, the key index for quantifying the radial distance difference between corresponding landmark points, with the ranking score equivalent to the normalized MRE score, defined as: $S_{reg}=S_{MRE}$.

- **Challenge-level ranking.** At the third level, the four task-level ranking scores were combined to determine the official overall leaderboard. Because FM-ULTRASOUND was designed to evaluate balanced generalist capability across heterogeneous ultrasound analysis tasks, the four task categories were assigned equal weights irrespective of the number of metrics or subtasks within each category. The overall ranking score was therefore defined as

$$S_{overall} = 0.25(S_{seg} + S_{cls} + S_{det} + S_{reg})$$

where $S_{seg}$, $S_{cls}$, $S_{det}$ and $S_{reg}$ represent the ranking scores of the segmentation, classification, detection and regression tasks, respectively.

# 4. Survey of the methods

## *4.1 The Baseline Method*

The official baseline of the FM-ULTRASOUND benchmark was implemented as a unified multi-head multi-task learning framework. The framework consists of a shared feature extractor and task-specific prediction heads for segmentation, classification, detection, and landmark-based regression. An EfficientNet-B4 network initialized with ImageNet-pretrained weights was adopted as the shared backbone to extract hierarchical image representations. The intermediate features from different backbone stages were further integrated using a Feature Pyramid Network (FPN), providing multi-scale representations for tasks requiring spatially resolved predictions. A deterministic task-routing mechanism was used to select the corresponding prediction head according to the predefined task identity of each input sample. Classification and regression were performed using high-level semantic features from the shared encoder. These features were aggregated by global pooling and subsequently processed by lightweight fully connected prediction heads. In contrast, segmentation and detection used the multi-scale feature maps generated by the FPN to retain spatial information at different resolutions. The segmentation head produced dense pixel-wise predictions through convolutional projection followed by spatial upsampling to the input resolution. The detection head employed an anchor-free, grid-based formulation, in which object localization and confidence scores were predicted directly from the corresponding feature maps. Each task category was optimized using an objective function appropriate to its prediction target. Specifically, Dice loss was used for segmentation, cross-entropy loss for classification, mean squared error loss for landmark-based regression, and a combination of classification and localization losses for detection. During joint training, losses were computed only for the prediction head associated with the task identity of the current sample, while the resulting gradients were propagated through both the corresponding task-specific head and the shared feature extractor. The complete framework was trained end-to-end under a unified optimization scheme, with separate learning rates assigned to the pretrained backbone and the task-specific prediction components (Deng et al., 2026).

## *4.2 Brief Description of Top-12 Methods*

As summarized in **Table 5**, the submitted solutions encompassed diverse methodological designs, including unified multi-task architectures, task-specific model combinations, foundation-model adaptation, semi-supervised learning, and parameter-efficient tuning. For focused methodological analysis, we highlight four representative approaches (i.e., T1, T2, T9, and T12) which illustrate distinct strategies for addressing task heterogeneity (**Figure 4**). T1 employed task-aware foundation-model adaptation within a unified architecture, whereas T2 used a unified architecture with agentic task orchestration to coordinate task-specific reasoning and prediction. T9 adopted a task-specific two-model design, representing an explicit specialization strategy rather than a single unified framework. T12 implemented a unified architecture based on category-wise hard parameter sharing, while further leveraging private unlabeled data and semi-supervised learning to enhance representation learning.

**Table 5.** Original code and detailed description papers of the methods proposed by the top 12 teams.

| Teams | Code & Paper | References |
| --- | --- | --- |
| T1 | 10.5281/zenodo.21911244 | Towards Universal Ultrasound Analysis: Parameter-Efficient Foundation Model with Task-Aware Routing for Heterogeneous Multi-Task Learning |
| T2 | 10.5281/zenodo.21911298 | Unified Ultrasound Intelligence Toward an End-to-End Agentic System |
| T3 | 10.5281/zenodo.21911325 | A Unified Multi-Task Learning Framework for Ultrasound Image Analysis |
| T4 | 10.5281/zenodo.21911356 | UniUltra: A Unified Foundation Model for Universal Ultrasound Analysis |
| T5 | 10.5281/zenodo.21911368 | TAP-SLF: Parameter-Efficient Adaptation of Vision Foundation Models for Multi-Task Ultrasound Analysis |
| T6 | 10.5281/zenodo.21911390 | DualConvUS: A Dual-Encoder Based on ConvNext Multi-Task Learning Framework |
| T7 | 10.5281/zenodo.21911412 | Towards a Generalist Ultrasound via Task-Adaptive Multi-Task Learning |
| T8 | 10.5281/zenodo.21911435 | Transformer-Based Foundation Model for Universal Ultrasound Image Analysis |
| T9 | 10.5281/zenodo.21911454 | Integrating nnU-Net and YOLO for Comprehensive Ultrasound Image Interpretation |
| T10 | 10.5281/zenodo.21911464 | Aurora: Adaptive Unified Representation for Robust Ultrasound Analysis |
| T11 | 10.5281/zenodo.21911470 | YOLO-US: A Unified Multi-Task Foundation Framework for Generalist Ultrasound |
| T12 | 10.5281/zenodo.21912962 | A Unified Framework for Ultrasound Image Analysis Based on Category-Wise Hard Parameter Sharing |

### *4.2.1 T1 Solution*

They proposed UltraTAR, a parameter-efficient Task-Aware Routing framework for universal ultrasound image analysis that jointly supports segmentation, classification, detection, and regression within a single unified architecture (**Figure 4A**). UltraTAR uses a DINOv3 ViT-Large backbone with frozen pretrained weights and introduces Low-Rank Adaptation (LoRA) modules to enable parameter-efficient task adaptation while retaining the pretrained feature representations. Because the ViT backbone produces single-scale token representations, whereas dense prediction tasks require spatially resolved multi-scale features, a Feature Pyramid Adapter is introduced to transform the ViT patch tokens into hierarchical, FPN-compatible feature maps through a sequence of transposed and strided convolutions. These representations are subsequently processed by a task-aware dual-branch routing mechanism according to task category. Dense prediction tasks, including segmentation and detection, are routed through an FPN decoder to obtain multi-scale spatial features, whereas global prediction tasks, including classification and regression, are processed by a classification-token-guided feature fusion module that combines the DINOv3 classification token with globally pooled spatial features to integrate global semantic and spatial contextual information. Dedicated prediction heads are then used for each task type. The segmentation branch employs a convolutional prediction head followed by upsampling, while the detection branch adopts an anchor-free CenterNet formulation with separate Gaussian heatmap and width/height regression branches. The classification branch uses a fully connected fusion head operating on the fused global representation, whereas the regression branch adopts a similar fully connected architecture without BatchNorm to avoid potential distortion of coordinate-related outputs. Task-specific loss functions are used during optimization, including Dice loss for segmentation, cross-entropy loss for classification, mean squared error loss for regression, and a combination of modified focal loss and L1 loss for detection. Empirical loss scaling is additionally applied to reduce differences in gradient magnitude across the 27 heterogeneous subtasks. During training, tasks are sampled uniformly, and each mini-batch contains samples from a single subtask; gradient accumulation is used to obtain an effective batch size of 32. Geometric augmentations, including horizontal and vertical flipping with a probability of 0.5, are applied only to segmentation tasks to avoid introducing inconsistencies in coordinate-dependent targets, whereas photometric augmentations, including random brightness/contrast adjustment and Gaussian noise, are applied across all task categories. All input images are resized to $384 \times 384$ using cubic interpolation and normalized using the ImageNet mean and standard deviation. The model is trained for 150 epochs using an 80/20 training/validation split and optimized with AdamW, together with a cosine annealing learning-rate schedule and gradient clipping with a maximum norm of 1.0. During inference, segmentation predictions are converted to discrete masks using argmax and resized to the original image resolution with nearest-neighbor interpolation. Detection outputs are decoded by applying a sigmoid function to the predicted heatmap, selecting the peak response as the object center, and combining it with the predicted width and height to obtain normalized bounding-box coordinates. Regression outputs are transformed back to pixel coordinates according to the original image dimensions, whereas classification logits are converted to class probabilities using softmax. Test-time augmentation is applied only to segmentation tasks by averaging the predictions obtained from the original image and its horizontally and vertically flipped variants (Zhang et al., 2026b).

### *4.2.2 T2 Solution*

They proposed a two-stage multi-task learning framework for ultrasound image analysis, consisting of a shared hybrid backbone and lightweight task-specific prediction heads (**Figure 4B**). The shared encoder follows an R50–ViT-B/16 TransUNet-style architecture, in which a ResNet-50 (ResNetV2) convolutional stem extracts local representations and multi-scale features for skip connections, followed by a ViT-Base transformer encoder that captures global contextual information from patch tokens. The subsequent processing differs according to the prediction type. For dense prediction tasks, including segmentation, heatmap-based keypoint regression, and detection, the transformer tokens are reshaped into a two-dimensional feature map and passed through a U-Net-style decoder, where progressive upsampling and skip-feature fusion are used to recover high-resolution spatial representations. For classification, the dense decoder is bypassed, and the encoder features are instead aggregated through global pooling and processed by an MLP classifier with dropout regularization. Each dataset-specific subtask is associated with an independent prediction head: segmentation uses a lightweight convolutional head to generate pixel-wise masks; regression predicts keypoint heatmaps; detection directly regresses a single normalized bounding box; and classification produces class probabilities. Training is conducted in two stages. In Stage 1 (USGen), all subtasks are jointly optimized end-to-end under a hard parameter-sharing scheme, with a single backbone shared across all tasks and a separate prediction head assigned to each subtask. Task-homogeneous mini-batches, in which each batch contains samples from only one subtask, are used for multi-task training. The model is trained for 400 epochs on an 80/20 training/validation split using AdamW with a cosine annealing learning-rate schedule. Two learning-rate groups are adopted, with learning rates of $1 \times 10^{-4}$ for the shared backbone and $1 \times 10^{-3}$ for the task-specific heads, together with weight decay for regularization. Input images are resized to $256 \times 256$ and normalized using ImageNet statistics, while keypoint coordinates and bounding boxes are represented in normalized [0, 1] coordinates during training. Task-aware data augmentation is applied: all tasks use geometric transformations, including horizontal and vertical flipping and random rotations within ±30°, while dense prediction tasks additionally employ photometric perturbations, including gamma and contrast jitter; segmentation further incorporates random scaling and cropping. In Stage 2 (USpec), the jointly trained USGen model is specialized for each individual subtask. Specifically, the model is initialized from the Stage-1 checkpoint, the shared backbone is frozen, and each task-specific head is fine-tuned independently using data from its corresponding subtask (Ma et al., 2026b).

### *4.2.3 T3 Solution*

This team proposed a unified multi-task learning framework based on the MiT-B5 encoder to jointly address 27 heterogeneous ultrasound image analysis tasks spanning segmentation, classification, regression, and detection. The framework employs a hierarchical Transformer encoder initialized with ImageNet-pretrained weights to extract multi-scale visual representations, together with a task-aware feature routing mechanism that directs shared features to specialized prediction branches according to task type. For segmentation, an FPN decoder aggregates multi-scale encoder features to generate high-resolution pixel-wise predictions, while classification utilizes globally pooled high-level features followed by a lightweight classification head. Regression similarly operates on global representations to estimate normalized anatomical landmark coordinates, whereas detection employs a Faster R-CNN architecture with region proposal and ROI-based prediction modules for object localization. Model optimization is conducted in two stages: an initial joint multi-task learning stage enables the shared encoder and task-specific heads to learn transferable representations across all tasks, followed by task-specific fine-tuning to further adapt the learned features to individual prediction objectives. A uniform multi-task sampling strategy is employed during joint training to balance exposure across the heterogeneous subtasks and prevent larger datasets from dominating optimization. Task-specific objective functions are adopted, including Dice Loss for segmentation, Cross-Entropy Loss for classification, Mean Squared Error Loss for regression, and combined classification and bounding-box regression losses for detection. To improve robustness to annotation uncertainty and device-related variability, perturbations are additionally introduced into regression labels during training, while image-level photometric augmentation and detection-specific transformations are applied according to task requirements. During inference, dedicated post-processing procedures convert the outputs of each branch into segmentation masks, classification probabilities, anatomical landmark coordinates, and detection bounding boxes (Ling et al., 2026).

### *4.2.4 T4 Solution*

This team proposed a unified multi-task learning framework based on the Swin Transformer V2 Tiny backbone to jointly address segmentation, classification, detection, and landmark regression in ultrasound images. The framework adopts a hard parameter-sharing strategy, in which hierarchical features extracted by the shared backbone are routed to specialized task-specific prediction heads. For dense prediction tasks, including segmentation and detection, a U-Net-style decoder enhanced with Atrous Spatial Pyramid Pooling (ASPP) and Attention Gates is employed to capture multi-scale contextual information while emphasizing task-relevant spatial features. A Task-Specific Evolution Block is further introduced to dynamically adapt the final prediction layers using learnable task queries, thereby improving task-specific feature specialization within the shared architecture. For classification, a Transformer Decoder integrates high-level semantic representations with auxiliary pixel-level information derived from the segmentation branch, enabling spatial knowledge learned from dense prediction to contribute to image-level decision-making. Landmark regression is performed using a Differentiable Spatial Numerical Transformer (DSNT) head, which combines high-level semantic information with shallow texture features to generate heatmaps and estimate anatomical landmark coordinates in a fully differentiable manner. During training, a task-balanced sampling strategy is employed to facilitate joint optimization across heterogeneous subtasks, while task-specific objective functions are adopted according to the characteristics of each prediction problem, including combined Cross-Entropy and Dice losses for dense prediction, Cross-Entropy Loss for classification, and a composite DSNT-based objective for landmark regression. Standard image preprocessing and augmentation are additionally applied to improve model robustness, together with adaptive learning-rate scheduling and early stopping to stabilize optimization. During inference, task-specific post-processing is performed to recover landmark coordinates and detection results in the original image space (Yang et al., 2026b).

### *4.2.5 T5 Solution*

This team proposed a unified multi-task learning framework based on the Florence-2 vision foundation model to jointly address segmentation, classification, detection, and regression in ultrasound image analysis. The framework employs a DaViT-based hierarchical Transformer encoder and introduces a parameter-efficient adaptation strategy termed Task-Aware Prompting and Selective Layer Fine-Tuning (TAP-SLF) to adapt pretrained visual representations to heterogeneous ultrasound tasks. Under a hard parameter-sharing scheme, the vision encoder is shared across all tasks, with the lower Transformer layers frozen to preserve general visual representations learned from large-scale pretraining and the higher layers selectively adapted using Low-Rank Adaptation (LoRA). This strategy enables effective domain and task adaptation while updating only a small proportion of the model parameters, substantially reducing the computational cost compared with full fine-tuning. To further enhance task discrimination, task-aware soft prompts inspired by Visual Prompt Tuning are introduced for segmentation, classification, and regression, allowing the shared encoder to incorporate task-specific priors without substantially modifying the backbone architecture. In contrast, prompt tokens are excluded from the detection branch to preserve the spatial correspondence required for accurate object localization. For dense prediction tasks, including segmentation and detection, a Feature Pyramid Network (FPN) aggregates hierarchical encoder features to construct multi-scale representations and recover spatial information, whereas classification and regression employ globally pooled encoder features followed by lightweight task-specific prediction heads. Task-specific objective functions are adopted during joint optimization, including a combination of Cross-Entropy and Dice losses for segmentation, Cross-Entropy Loss for classification, Mean Squared Error Loss for regression, and combined classification and bounding-box regression losses for detection. Standard image preprocessing and data augmentation strategies, including random flipping and rotation, are further employed to improve model robustness.

#### *4.2.6 T6 Solution*

This team proposed DualConvUS, a unified multi-task learning framework for jointly addressing 27 ultrasound image analysis subtasks. To mitigate negative transfer among heterogeneous tasks with different representation requirements, the framework adopts a dual-encoder architecture based on ConvNeXt-Base. Specifically, detection tasks are assigned a dedicated encoder that focuses on spatial localization, whereas segmentation, classification, and regression share a second encoder that emphasizes semantic representation learning. For dense prediction tasks, multi-scale features extracted by the corresponding encoder are aggregated through a lightweight Feature Pyramid Network (FPN) to recover spatial information. The segmentation branch employs a convolutional prediction head to generate pixel-wise masks, while the detection branch uses an anchor-free prediction head enhanced with Squeeze-and-Excitation (SE) attention to estimate bounding boxes. In contrast, classification and regression directly utilize high-level features from the shared semantic encoder, followed by global feature pooling and lightweight task-specific heads to predict class labels and anatomical landmark coordinates, respectively. During training, a uniform multi-task sampling strategy is employed to balance optimization across the heterogeneous subtasks, with task-homogeneous mini-batches preventing tasks with larger datasets from dominating the learning process. Task-specific loss functions are adopted according to the characteristics of each prediction problem, including Dice and Focal losses for segmentation, Cross-Entropy Loss for classification, Mean Squared Error Loss for regression, and Smooth L1 Loss for detection, with increased weighting assigned to selected clinically important tasks. Data augmentation is primarily applied to dense prediction tasks to improve robustness to variations in image appearance and spatial configuration, whereas global prediction tasks use more conservative preprocessing to preserve semantic consistency. During inference, a task identifier routes each input through the appropriate encoder and prediction head, enabling the same framework to efficiently perform different ultrasound analysis tasks.

### *4.2.7 T7 Solution*

This team proposed a unified multi-task learning framework based on a ConvNeXt V2 Tiny backbone to jointly address segmentation, classification, regression, and detection tasks in ultrasound image analysis. The framework adopts a hard parameter-sharing strategy, in which a shared encoder and Feature Pyramid Network (FPN) are used to learn transferable representations across heterogeneous tasks, while independent task-specific branches are employed to accommodate different prediction objectives. The backbone is initialized with pretrained weights to leverage general visual representations, and multi-scale features are aggregated through the FPN for subsequent task-specific processing. To improve feature adaptation across different ultrasound tasks, a lightweight Squeeze-and-Excitation-inspired Task Adapter is introduced before the prediction heads to dynamically recalibrate feature channels according to task-specific requirements. For dense prediction tasks, segmentation and detection exploit multi-scale FPN features to preserve both semantic and spatial information. The segmentation branch employs convolutional refinement and upsampling to generate high-resolution pixel-wise predictions, whereas the detection branch adopts an anchor-free FCOS-style formulation to jointly estimate object locations and confidence scores. For global prediction tasks, classification and regression primarily utilize high-level encoder features. The classification branch incorporates a Spatial Attention module to emphasize diagnostically relevant regions before generating image-level predictions, while the regression branch employs a differentiable spatial soft-argmax operation to derive continuous landmark coordinates from probability heatmaps, enabling accurate anatomical localization. Task-specific objective functions are used during joint optimization, including Dice Loss for segmentation, Cross-Entropy Loss with label smoothing for classification, Mean Squared Error Loss for regression, and a combination of objectness and bounding-box regression losses for detection. The network is trained end-to-end using AdamW with a differential learning-rate strategy and cosine annealing, allowing the pretrained encoder to be updated conservatively while task-specific components undergo stronger adaptation. Data augmentation, including intensity perturbation, Gaussian noise, and stochastic depth, is further employed to reduce overfitting and improve robustness.

#### *4.2.8 T8 Solution*

This team proposed a unified end-to-end multi-task framework for ultrasound image analysis, enabling segmentation, classification, detection, and landmark regression to be performed within a single model. The framework adopts a hard parameter-sharing strategy based on an ImageNet-pretrained Swin-Base Transformer encoder, which extracts hierarchical multi-scale representations that are subsequently routed to different task-specific branches. For dense prediction tasks, separate Feature Pyramid Network (FPN) decoders are employed for segmentation and detection to aggregate multi-scale encoder features and preserve spatial information. The segmentation branch generates pixel-wise masks and is optimized using Dice Loss, while the detection branch adopts an anchor-free CenterNet-style formulation to jointly predict object heatmaps, bounding-box sizes, and spatial offsets. For global prediction tasks, classification and regression directly exploit high-level encoder representations through global feature pooling followed by lightweight fully connected prediction heads. Classification is optimized using Cross-Entropy Loss, whereas regression predicts normalized anatomical landmark coordinates using Mean Squared Error Loss. To accommodate datasets with heterogeneous annotations within a unified training pipeline, images and annotations from different tasks are organized through a common data-loading framework, with bounding boxes and landmark coordinates normalized to provide consistent supervision across datasets. A task-uniform sampling strategy is further employed, in which each mini-batch contains samples from a single randomly selected task, thereby balancing optimization across heterogeneous tasks and annotation formats. Standard image preprocessing and intensity-based data augmentation are applied during training to improve model robustness. During inference, task-specific post-processing converts the network outputs into segmentation masks, classification labels, detection bounding boxes, and landmark coordinates according to the corresponding task requirements (Yang et al., 2026a).

#### *4.2.9 T9 Solution*

This team proposed an efficient multi-task framework for ultrasound image analysis that balances model generalization with computational efficiency across heterogeneous segmentation, classification, detection, and regression tasks. Rather than adopting a single unified architecture, the framework follows a divide-and-conquer strategy in which different task categories are addressed using specialized lightweight models (**Figure 4C**). For segmentation, a standard U-Net architecture is employed to generate pixel-wise predictions of anatomical structures, leveraging its effectiveness and robustness for dense medical image segmentation. For classification, detection, and regression, the framework primarily utilizes models from the YOLO family, exploiting their efficient feature extraction and flexible task-specific prediction capabilities. To further enhance classification performance, deep visual representations extracted using backbones such as ConvNeXt and DINO-based encoders are combined with conventional machine-learning classifiers, including Random Forest, resulting in a hybrid pipeline that integrates powerful deep feature representations with lightweight classification. A unified preprocessing strategy is applied across the heterogeneous datasets to standardize image resolution and annotation formats, while bounding-box coordinates and regression targets are normalized to facilitate stable optimization across different data sources. During training, each model is optimized according to its corresponding task-specific objective, and ablation experiments are conducted to investigate different model configurations and training settings. The results indicate that competitive performance can be achieved with relatively moderate training requirements, with limited improvements observed from substantially longer optimization.

#### *4.2.10 T10 Solution*

This team proposed AURORA, a unified framework for robust ultrasound image analysis designed to address segmentation, classification, detection, and landmark regression across heterogeneous organs, scanners, and clinical environments. The framework employs the vision encoder of Qwen3-VL as a shared foundation backbone, while removing the language-model component to reduce computational and memory requirements. Intermediate Transformer representations are extracted at multiple levels and converted into spatial feature maps, which are projected to a common feature dimension and integrated through a Feature Pyramid Network (FPN) to construct hierarchical representations suitable for heterogeneous downstream tasks. Dense prediction tasks, including segmentation and detection, directly exploit these multi-scale pyramid features, whereas classification and landmark regression use a global representation obtained by pooling and combining features from multiple pyramid levels. Dedicated lightweight heads are subsequently employed for each task category. The segmentation branch incorporates multi-scale contextual modeling and gated feature fusion to generate pixel-wise predictions and is optimized using a combination of Cross-Entropy and Dice losses. Detection adopts an anchor-free grid-based formulation that integrates multi-scale features with spatial coordinate information to predict object locations and confidence scores. Classification uses a lightweight multilayer perceptron-based head operating on the global representation, while regression predicts normalized anatomical landmark coordinates using a dedicated global prediction head. To accommodate substantial differences in dataset size and optimization difficulty among the heterogeneous subtasks, AURORA introduces a task-aware sampling and dynamic loss-reweighting strategy that jointly considers task frequency and recent task-specific training losses, thereby promoting more balanced multi-task optimization. Data augmentation is intentionally kept relatively lightweight to preserve clinically meaningful ultrasound structures, and inference is performed using a single forward pass without test-time augmentation (Khan et al., 2026).

#### *4.2.11 T11 Solution*

This team proposed a unified multi-task foundation model based on YOLOv11 to simultaneously address segmentation, classification, detection, and biometric regression in ultrasound image analysis. The framework enhances the YOLOv11 backbone with customized C3_MViTBv3 and lightweight MBTransformer modules to jointly capture fine-grained local information and long-range global dependencies. Specifically, the C3_MViTBv3 module employs a dual-branch design to facilitate complementary local and global feature extraction, while the MBTransformer module incorporates lightweight Transformer encoding to strengthen global contextual modeling. Multi-scale representations generated by the shared backbone and pyramid neck are subsequently routed to four decoupled task-specific heads according to the corresponding ultrasound analysis task. The detection branch follows the YOLO detection paradigm and integrates multi-scale features for accurate object localization; the classification branch exploits high-level semantic representations with global feature pooling and a lightweight classifier for image-level prediction; the segmentation branch employs a prototype-based mechanism that combines learned prototype masks with task-specific mask coefficients to generate pixel-level predictions; and the regression branch performs keypoint-based biometric estimation by predicting normalized anatomical landmark coordinates that are subsequently transformed back to the original image space. During joint training, task-specific objective functions are employed, including classification and localization losses for detection, Cross-Entropy Loss for classification, pixel-wise mask supervision for segmentation, and coordinate- and visibility-based losses for landmark regression. The individual loss components are combined using fixed weighting coefficients to jointly optimize the heterogeneous tasks. Standard image preprocessing and Mosaic augmentation are applied to improve robustness, and the entire framework is trained end-to-end under a unified optimization strategy. During inference, the model directly generates task-specific outputs through the corresponding prediction heads, with biometric measurements derived from the predicted landmark coordinates (Liu et al., 2026).

#### *4.2.12 T12 Solution*

This team proposed a unified ultrasound analysis framework based on category-wise hard parameter sharing for the 27 heterogeneous FMC-UIA subtasks. The framework adopts a self-supervised DINOv2 ViT-B/14 backbone as a universal feature extractor for learning robust and transferable ultrasound representations. Rather than forcing all subtasks to share a single encoder, which may induce negative transfer across substantially different task types, the method instantiates four encoders initialized from the same pretrained DINOv2 weights and fine-tunes them independently for segmentation, classification, detection, and regression (**Figure 4D**). Within each task category, related subtasks jointly optimize the same encoder to promote positive transfer, while the separation between categories preserves task-specific feature learning. Features from the final Transformer block are then forwarded to lightweight task-specific prediction heads. For segmentation, a simple decoder comprising a $1 \times 1$convolution and $16 \times$bilinear upsampling produces pixel-wise predictions at the original resolution. Classification applies global average pooling, dropout, and a linear classifier to generate category probabilities. For detection, the final feature map is transformed into a simplified multi-scale feature pyramid, fused into a 256-dimensional representation, and processed by a decoupled head with separate bounding-box regression and object-classification branches. For landmark-based regression, a U-Net-like decoder progressively upsamples encoder features while generating auxiliary segmentation maps and keypoint heatmaps; landmark coordinates are subsequently estimated through differentiable soft-argmax operations. To improve performance on sparse or structure-dependent tasks, the framework further incorporates teacher–student knowledge distillation and semi-supervised learning using private unlabeled data. A fine-tuned YOLOv8 detector provides pseudo-label supervision for detection, whereas a pretrained TransUNet supplies pseudo-segmentation masks to guide regression. Task-specific objectives include

Dice loss for segmentation, cross-entropy loss for classification, combined localization and classification losses for detection, and Smooth-L1 and distillation losses for regression. All images are resized to $448 \times 448$ and optimized using AdamW with automatic mixed precision and balanced multi-task sampling; augmentation includes brightness and contrast perturbations, Gaussian noise, and image flipping.

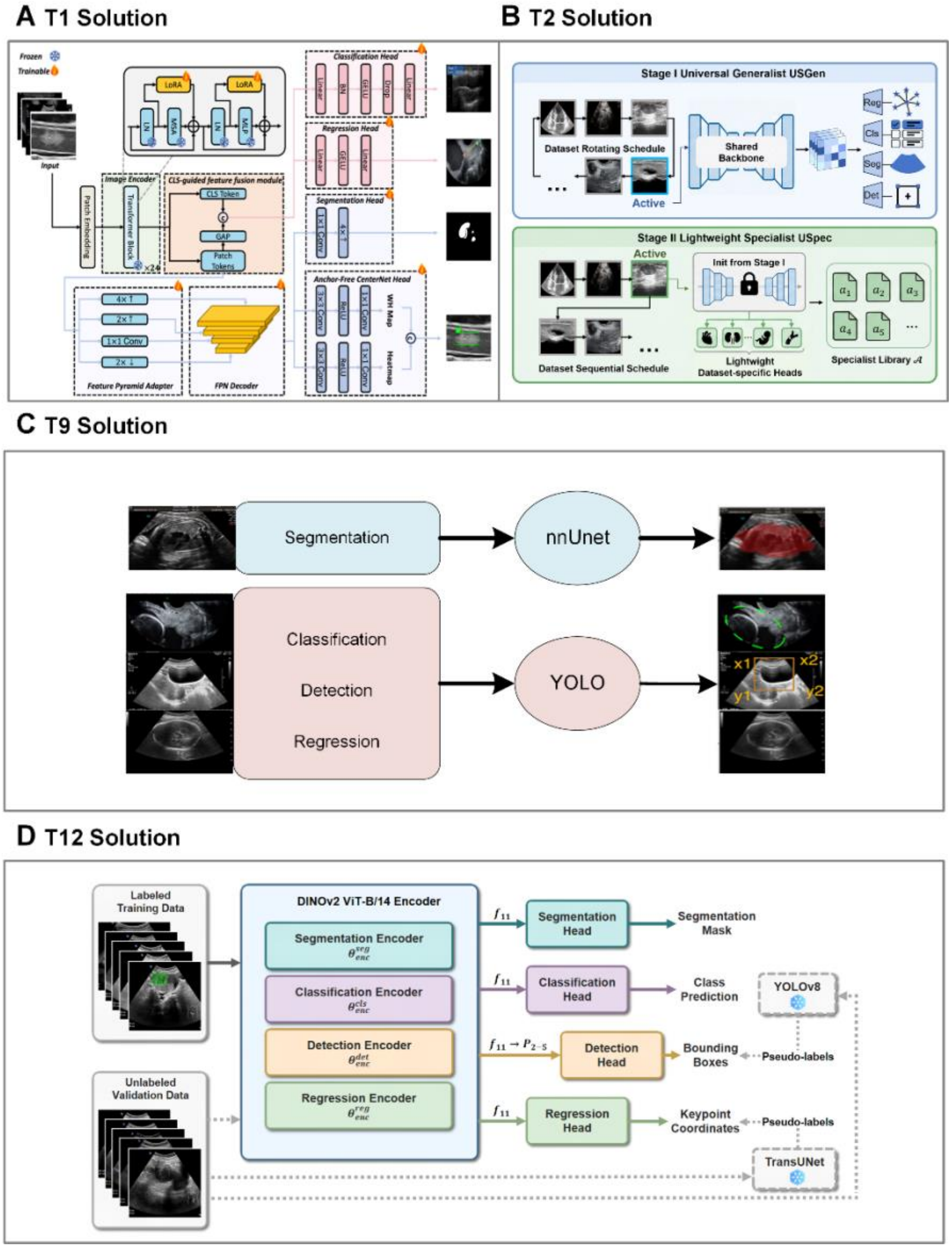

**Figure 3. Representative solution architectures of four participating teams. (A)** T1, a unified multi-task framework integrating a frozen pretrained encoder, LoRA-based parameter-efficient adaptation, CLS-guided feature fusion, an FPN-based multi-scale decoder, and task-specific prediction heads. **(B)** T2, a two-stage framework comprising a universal generalist model (USGen) with a shared backbone and a lightweight specialist model (USpec) for sequential task-specific adaptation. **(C)** T9, a task-specific two-model strategy, using specialized architectures to handle heterogeneous ultrasound tasks rather than relying on a single shared model. **(D)** T12, a DINOv2 ViT-B/14-based multi-task framework with task-

specific encoders and prediction heads, further incorporating pseudo-labels generated by YOLOv8 and TransUNet to exploit unlabeled data.

## *4.3 Survey of the methods*

The FM-ULTRASOUND challenge attracted a diverse range of methodological solutions for addressing heterogeneous ultrasound image analysis tasks within a unified benchmark. In contrast to conventional ultrasound challenges that focus on a single anatomical structure or prediction objective, FM-ULTRASOUND requires models to simultaneously accommodate four fundamentally different task categories across multiple organs, diseases, imaging devices, and clinical scenarios. Consequently, the major methodological challenge is not only to achieve high performance on individual tasks, but also to learn transferable ultrasound representations while mitigating negative transfer among tasks with substantially different output spaces and optimization objectives. The submitted methods explored a broad spectrum of solutions, ranging from fully shared multi-task architectures to category-wise parameter sharing and divide-and-conquer pipelines, and from conventional convolutional networks to large vision foundation models. Here, we summarize the benchmarked methods from the perspectives of multi-task learning and parameter-sharing strategies, network architectures and foundation-model adaptation, task-specific prediction and feature routing, preprocessing and data augmentation, optimization and loss design, and inference and post-processing strategies (**Table 6**).

### *4.3.1 Multi-task learning and parameter-sharing strategies*

A dominant methodological trend in FMC-UIA was the use of hard parameter sharing, in which a common visual encoder was shared across heterogeneous tasks while lightweight task-specific heads were used for different prediction objectives. This strategy was adopted by the majority of participating teams, including T1, T2, T3, T4, T5, T7, T8, T10, and T11. Such designs enable segmentation, classification, detection, and regression to benefit from a common representation space while limiting task-specific parameters to the decoding or prediction stages. For example, T1 employed a shared DINOv3 ViT-Large backbone and separated dense and global prediction tasks through task-aware routing, while T5 shared a Florence-2 vision encoder and introduced task-aware prompting and selective LoRA adaptation. T8 similarly used a shared Swin-Base encoder with separate FPN pathways for dense tasks, whereas T11 built a YOLO-based shared backbone and neck followed by task-specific output branches.

Several teams explicitly modified conventional hard sharing to reduce negative transfer between heterogeneous tasks. T6 adopted a dual-backbone design based on ConvNeXt-Base, assigning one encoder to detection and another to segmentation, classification, and regression. Hard parameter sharing was retained within each task group, while parameters were decoupled between groups with substantially different representation requirements. T12 introduced an even more explicit category-wise hard parameter-sharing strategy: four DINOv2 encoders were initialized from the same pretrained weights but independently optimized for segmentation, classification, detection, and regression. Subtasks within the same category shared encoder parameters, thereby preserving positive transfer among structurally related tasks while reducing gradient conflicts across heterogeneous task categories. At the opposite end of the spectrum, T9 followed a divide-and-conquer strategy, training independent nnU-Net and YOLO11 models for different task types without cross-task parameter sharing.

Another notable strategy was multi-stage optimization. T2 introduced a two-stage USGen–USpec paradigm, in which heterogeneous tasks were first jointly optimized using a shared R50–ViT backbone and subsequently specialized by freezing the learned backbone and fine-tuning individual task heads. Similarly, T3 combined joint multi-task representation learning with subsequent task-specific fine-tuning. These approaches represent an intermediate solution between fully unified training and completely independent task optimization, allowing transferable representations to be learned globally before specialization to individual downstream objectives.

### *4.3.2 Network architectures and foundation-model adaptation*

The submitted methods demonstrated a clear transition from conventional CNN architectures toward Transformer-based and foundation-model-based representations. Vision Transformers and hierarchical Transformers were extensively employed, including DINOv3 ViT-Large in T1, R50–ViT-B/16 in T2, MiT-B5 in T3, Swin Transformer V2 Tiny in T4, Florence-2/DaViT in T5, Swin-Base in T8, Qwen3-VL in T10, and DINOv2 ViT-B/14 in T12. In contrast, ConvNeXt-based architectures were adopted by T6 and T7, while T9 and T11 employed task-specialized nnU-Net/YOLO and YOLO-based architectures, respectively. This architectural diversity reflects two complementary directions: exploiting increasingly powerful pretrained representations and retaining computationally efficient task-specialized architectures.

A particularly prominent trend was the use of parameter-efficient adaptation of pretrained foundation models. T1 froze the DINOv3 backbone and introduced LoRA modules to inject ultrasound-specific knowledge while retaining the pretrained representation space. Its Feature Pyramid Adapter further transformed the single-scale ViT representation into hierarchical features suitable for dense prediction. T5 proposed TAP-SLF, where the lower layers of the Florence-2 encoder were frozen and higher layers were selectively adapted using LoRA, together with task-aware soft prompts for segmentation, classification, and regression. Another distinctive example was T10, which employed the vision encoder of Qwen3-VL while removing its language-model component. Intermediate Transformer tokens were extracted and transformed into spatial feature maps, followed by FPN-style multi-scale fusion. Collectively, these approaches suggest that successful adaptation of foundation models to ultrasound analysis does not necessarily require full fine-tuning; instead, preserving generic pretrained representations while introducing lightweight task- or domain-specific adaptation emerged as an important design principle.

### *4.3.3 Task-specific prediction and feature routing*

Despite substantial diversity in backbone architectures, the submitted methods exhibited a remarkably consistent dense-versus-global feature routing paradigm. Segmentation and detection generally require fine-grained spatial representations and therefore relied on multi-scale feature decoders, whereas classification and regression were frequently performed using high-level encoder representations and global pooling.

Feature Pyramid Networks were particularly prevalent. T1 routed segmentation and detection through an FPN while classification and regression used direct encoder features combined with the DINOv3 classification token. T5 similarly routed FPN features to segmentation and detection and final encoder features to classification and regression. T7 used the same principle with a shared ConvNeXt V2–FPN architecture, explicitly assigning FPN representations to dense tasks and deep encoder features to global tasks. T8 employed separate FPN branches for segmentation and detection while bypassing the decoder for classification and regression.

Several teams introduced more specialized task interaction mechanisms. T4 combined ASPP, Attention Gates, and a Task-Specific Evolution Block for dense prediction, while its classification branch incorporated pixel-level information from the segmentation pathway into a Transformer decoder. Landmark localization was handled using DSNT, enabling differentiable coordinate estimation from spatial heatmaps. T7 introduced a task adapter together with spatial attention for classification and spatial soft-argmax for regression. T12 adopted a U-Net-like heatmap decoder with soft-argmax for regression and a ViTDet-style feature pyramid for detection.

Detection exhibited the greatest architectural diversity. Submitted solutions included CenterNet-style anchor-free detection, FCOS-like grid prediction, Faster R-CNN, YOLO-family detectors, direct bounding-box regression, pseudo-mask-derived detection, and custom grid-based detection heads. This diversity indicates that, unlike segmentation and classification, for which relatively consistent design patterns emerged, the optimal formulation for universal ultrasound detection remains less settled.

### *4.3.4 Preprocessing and data augmentation*

Input standardization was widely adopted to reduce variations arising from heterogeneous datasets and imaging devices. Most Transformer- and ConvNeXt-based methods resized ultrasound images to a fixed spatial resolution and applied ImageNet normalization when using ImageNet-pretrained encoders. The adopted resolutions varied according to the computational requirements of individual architectures, including 224, 256, 384, 448, and 512 pixels. Detection bounding boxes and regression landmarks were commonly normalized relative to image dimensions, facilitating consistent optimization across datasets with different native resolutions.

Data augmentation primarily consisted of geometric and photometric transformations. Geometric augmentation included horizontal and vertical flipping, rotation, scaling, translation, and cropping, whereas photometric augmentation commonly involved brightness and contrast adjustment, Gaussian noise, blur, and color perturbation. Importantly, several methods adopted task-aware augmentation, recognizing that transformations suitable for one prediction type may invalidate the labels of another. T1, for example, applied geometric transformations selectively to segmentation while sharing photometric augmentation across tasks. T5 used bounding-box-aware geometric transformations for detection, and T6 applied stronger augmentation to dense prediction tasks while using more conservative transformations for global prediction tasks. These strategies reflect the need to balance robustness enhancement against preservation of geometric consistency, particularly for landmark regression and object detection.

#### *4.3.5 Optimization, sampling, and loss functions*

The heterogeneous scale and difficulty of the 27 subtasks made balanced multi-task optimization an important component of many submissions. A commonly adopted strategy was task-homogeneous mini-batch construction combined with uniform or balanced task sampling. Rather than mixing samples with incompatible annotation types within the same mini-batch, a task was selected at each iteration and optimization was performed using samples from that task. This strategy was employed by several teams, including T1, T3, T5, and T6. T10 introduced a more adaptive alternative, using temperature-based sampling that jointly considered task frequency and the exponential moving average of task losses, together with dynamic loss reweighting to mitigate imbalance.

Loss functions were largely determined by the prediction objective. Dice-based losses were dominant for segmentation, often combined with Cross-Entropy or Focal Loss to improve robustness to class imbalance. Cross-Entropy Loss was the standard choice for classification. Regression was predominantly optimized using MSE, Smooth L1, coordinate-based losses, or heatmap-based objectives, with DSNT and soft-argmax formulations providing differentiable alternatives for landmark localization. Detection showed considerably greater variation, combining objectness classification with L1/Smooth L1, IoU-based localization, focal-style heatmap losses, or distribution-based bounding-box regression depending on the underlying detector. Several teams additionally investigated loss balancing and optimization strategies to mitigate gradient conflicts. T1 manually scaled detection and regression losses to harmonize gradient magnitudes across heterogeneous tasks. T6 assigned larger weights to selected clinically important tasks, while T10 dynamically adjusted sampling and task contributions according to recent training behavior. These designs highlight that balancing heterogeneous tasks is not solely an architectural problem but also an optimization problem.

#### *4.3.6 Inference and post-processing strategies*

Compared with the substantial architectural diversity observed during training, most teams employed relatively lightweight post-processing at inference. Segmentation predictions were typically converted to discrete masks using argmax or thresholding and subsequently resized to the original image resolution. Classification outputs were generally converted to probabilities using softmax or directly assigned according to the maximum logit. Regression predictions were commonly denormalized from the model coordinate space to the original pixel coordinates, whereas detection required task-specific decoding, confidence filtering, coordinate restoration, or non-maximum suppression depending on the adopted detector. Test-time augmentation was therefore relatively uncommon, although T1 applied flip-based TTA to segmentation predictions.

#### *4.3.7 Overall methodological trends*

Taken together, the submitted methods reveal several important trends in the development of generalist ultrasound models. First, shared representation learning with task-specific prediction heads emerged as the dominant paradigm, but complete parameter sharing was not universally optimal; dual-backbone and category-wise sharing strategies suggest that selectively decoupling heterogeneous tasks can alleviate negative transfer. Second, foundation models and Transformer-based encoders were extensively adopted, with DINOv2/DINOv3, Florence-2, Qwen3-VL, Swin Transformer, MiT, and hybrid CNN–ViT architectures demonstrating the increasing importance of large-scale pretraining for ultrasound representation learning. Third, parameter-efficient adaptation, particularly LoRA, selective layer fine-tuning, and task-aware prompting, provided a practical means of adapting large pretrained models without the computational burden of full fine-tuning. Fourth, multi-scale feature construction and task-aware routing were critical for reconciling the fundamentally different representation requirements of dense and global prediction tasks. Finally, balanced task sampling, task-specific losses, and selective loss reweighting emerged as important complements to architectural design for mitigating optimization conflicts across heterogeneous tasks. Together, these findings suggest that the development of universal ultrasound models depends not simply on increasing backbone capacity, but on achieving an appropriate balance among shared representation learning, task specialization, parameter-efficient adaptation, multi-scale feature modeling, and balanced multi-task optimization.

**Table 6.** Technical summary of top-performing methods.

| | T1 | T2 | T3 | T4 | T5 | T6 | T7 | T8 | T9 | T10 | T11 | T12 |
|---|---|---|---|---|---|---|---|---|---|---|---|---|
| **Preprocessing Strategy** | | | | | | | | | | | | |
| Resample | 384×384 | 256×256 | 512×512 | 384×384 | 256×256 | 384×384 | 384×384 | 224×224 | 256×256 | 448×448 | 256×256 | 448×448 |
| Geometric | √ | √ | × | √ | √ | √ | √ | √ | √ | × | √ | √ |
| Photometric | √ | √ | √ | √ | √ | √ | √ | √ | √ | √ | √ | √ |
| Crop or pad | × | √ | × | × | × | × | × | × | × | × | × | × |
| Noise Injection | × | × | √ | × | × | × | √ | × | × | × | × | √ |
| Normalize | √ | √ | √ | √ | √ | √ | √ | √ | √ | √ | √ | √ |
| **Training Strategy** | | | | | | | | | | | | |
| Method type | End-to-end | End-to-end | Two-stage | End-to-end | End-to-end | End-to-end | End-to-end | End-to-end | Two Models | End-to-end | End-to-end | End-to-end |
| Backbone | DINOv3 | R50-ViT-B | MiT-B5 | Swin_v2_t | DaViT | ConvNeXt | ConvNeXt | Swin_B | nnU-Net v2/ YOLO11m | Qwen3 VL | YOLO11 | DINOv2 |
| Pretrained | √ | √ | √ | √ | √ | √ | √ | √ | √ | √ | × | √ |
| Optimizer | AdamW | AdamW | AdamW | AdamW | AdamW | AdamW | AdamW | AdamW | SGD | AdamW | SGD | AdamW |
| Batch size | 32 | 20 | 10 | 4 | 8 | 16 | 80 | 20 | 32 | 16 | 2/8/16 | 8/16/32 |
| SEG loss/Weight | DICE/1.0 | DICE/1.0 | DICE/1.0 | DICE+CE/D | DICE+CE/1.0 | DICE+CE/1.0 | DICE/1.0 | DICE/1.0 | DICE+CE/1.0 | DICE+CE/1.0 | CE/1.0 | DICE/1.0 |
| CLS loss/Weight | CE/1.0 | CE/1.0 | CE/1.0 | CE/D | CE/1.0 | CE/1.0 | CE/1.0 | CE/1.0 | CE/1.0 | CE/1.0 | CE/1.0 | CE/1.0 |
| DET loss/Weight | CenterNetLoss/0.25 | SmoothL1Loss+ IoU-based loss /1.0 | SmoothL1Loss+ CE/1.0 | DICE+CE/D | DICE+ IoU-based loss+L1/1.0 | SmoothL1Loss+CE/1.0 | IoU-based loss +CE/1.0 | CenterNetLoss/1.0 | IoU-based loss +Focal/1.0 | SmoothL1Loss+ IoU-based loss +Focal/1.0 | IoU-based loss +Focal/1.0 | CE/1.0+ IoU-based loss /8.0 |
| REG loss/Weight | MSE/50 | MSE/1.0 | MSE/1.0 | DSNTLoss/D | MSE/1.0 | SmoothL1Loss/1.0 | MSE/1.0 | MSE/1.0 | SmoothL1Loss/1.0 | SmoothL1Loss/1.0 | MSE/1.0 | SmoothL1Loss/0.6+CE/0.4 |
| **Inference Strategy** | | | | | | | | | | | | |
| Ensemble | × | × | × | × | × | × | × | × | × | × | × | × |
| Post-processing (SEG) | Argmax/TTA | Argmax | Argmax | Argmax | Argmax | Argmax | n/a | Argmax | Thresholding Connected | n/a | Thresholding | Argmax |
| Post-processing (CLS) | Softmax | Softmax | Argmax | Softmax | Softmax | Softmax | n/a | Argmax | Softmax | n/a | Argmax | Softmax |
| Post-processing (DET) | Sigmoid | denormalization | denormalization | n/a | denormalization | denormalization | denormalization | denormalization | denormalization | denormalization | denormalization | denormalization |
| Post-processing (REG) | denormalization | denormalization | denormalization | denormalization | denormalization | denormalization | n/a | denormalization | Non-Maximum Suppression | denormalization | denormalization | denormalization |
| Device | RTX A5000 | Tesla A100 | RTX 4090 | L40 | RTX 3090 | RTX 3090 | RTX 6000 | Tesla A100 | RTX 3090 | L40 | RTX 5090 | RTX 4090 |

# 5. Results

## *5.1 Overall performance of participating teams*

### *5.1.1 Challenge-level ranking*

**Table 7** and **Figure 4A** summarize the overall performance of the 12 finalist teams across the four task categories. The overall scores ranged from 0.7747 to 0.9421, with a mean of 0.8694, indicating substantial performance variation among the submitted approaches. All finalist teams substantially outperformed the official baseline, which achieved an overall score of 0.5187. T1 achieved the highest overall score of 0.9421, followed by T2 (0.9282) and T3 (0.9215). T4, T5, and T6 also achieved strong overall performance, with scores of 0.9182, 0.9156, and 0.9036, respectively. The remaining teams obtained overall scores below 0.90, including T7 (0.8583), T8 (0.8538), T9 (0.8229), T10 (0.8184), T11 (0.7752), and T12 (0.7747). Notably, T1 did not rank first in any individual task category; instead, it achieved consistently strong performance across all four tasks, ranking 5th in segmentation with a score of 0.8931, 2nd in classification with 0.9492, 6th in detection with 0.9621, and 6th in regression with 0.9640. This balanced task-specific performance enabled T1 to attain the highest aggregated score and ultimately rank first overall.

**Table 7.** Final leaderboard.

| Teams | $S_{seg}$ | $S_{cls}$ | $S_{det}$ | $S_{reg}$ | $S_{overall}$ | Rank |
| --- | --- | --- | --- | --- | --- | --- |
| T1 | 0.8931 | 0.9492 | 0.9621 | 0.9640 | **0.9421** | 1 |
| T2 | 0.8518 | 0.8891 | 0.9777 | 0.9942 | 0.9282 | 2 |
| T3 | 0.8794 | 0.8948 | 0.9630 | 0.9487 | 0.9215 | 3 |
| T4 | 0.9331 | 0.8072 | 0.9639 | 0.9686 | 0.9182 | 4 |
| T5 | 0.9645 | 0.8241 | 0.9584 | 0.9155 | 0.9156 | 5 |
| T6 | 0.8511 | **0.9718** | 0.8923 | 0.8992 | 0.9036 | 6 |
| T7 | 0.8178 | 0.7912 | 0.9112 | 0.9128 | 0.8583 | 7 |
| T8 | **0.9819** | 0.8590 | 0.6690 | 0.9052 | 0.8538 | 8 |
| T9 | 0.7908 | 0.5060 | **1.0000** | **0.9949** | 0.8229 | 9 |
| T10 | 0.7122 | 0.8074 | 0.9198 | 0.8343 | 0.8184 | 10 |
| T11 | 0.3733 | 0.7778 | 0.9810 | 0.9687 | 0.7752 | 11 |
| T12 | 0.9564 | 0.7783 | 0.3708 | 0.9935 | 0.7747 | 12 |
| B | 0.5375 | 0.8114 | 0.0000 | 0.7259 | 0.5187 | - |

### *5.1.2 Task-level ranking*

The task-level results in **Table 7** and **Figures 4B–E** reveal substantial variation in the relative strengths of the finalist teams across the four task categories. For segmentation **(Figure 4B)**, normalized scores ranged from 0.3733 to 0.9819. T8 achieved the highest score of 0.9819, followed by T5 (0.9645), T12 (0.9564), and T4 (0.9331). T1 ranked 5th with a score of 0.8931, followed by T3 (0.8794), T2 (0.8518), T6 (0.8511), T7 (0.8178), T9 (0.7908), T10 (0.7122), and T11 (0.3733). For classification **(Figure 4C)**,

scores ranged from 0.5060 to 0.9718. T6 ranked first with 0.9718, while T1 achieved the second-highest score of 0.9492. T3 ranked third with 0.8948, followed by T2 (0.8891), T8 (0.8590), T5 (0.8241), T10 (0.8074), T4 (0.8072), T7 (0.7912), T12 (0.7783), T11 (0.7778), and T9 (0.5060). For detection **(Figure 4D)**, T9 achieved the highest normalized score of 1.0000, followed by T11 (0.9810), T2 (0.9777), T4 (0.9639), T3 (0.9630), and T1 (0.9621), placing T1 6th in this category. T5 (0.9584), T10 (0.9198), T7 (0.9112), and T6 (0.8923) followed, whereas T8 (0.6690) and T12 (0.3708) achieved markedly lower scores. For regression **(Figure 4E)**, T9 again ranked first with 0.9949, closely followed by T2 (0.9942) and T12 (0.9935). T11 (0.9687) and T4 (0.9686) ranked fourth and fifth, respectively, while T1 achieved 0.9640, corresponding to 6th place. The remaining teams were T3 (0.9487), T5 (0.9155), T7 (0.9128), T8 (0.9052), T6 (0.8992), and T10 (0.8343).

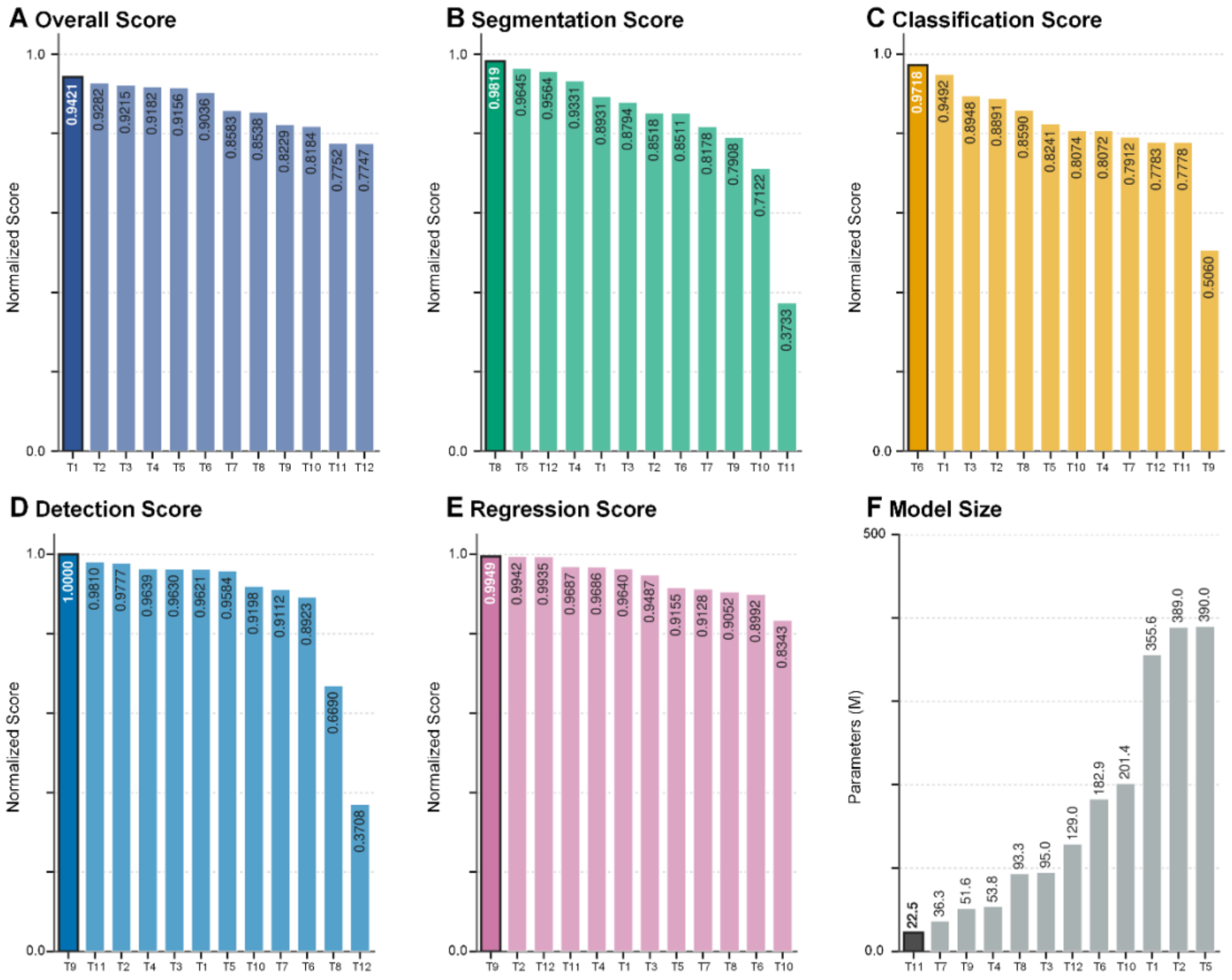

**Figure 4. Overall and task-specific performance of the finalist teams.** **(A)** Overall normalized scores and final rankings of the 12 finalist teams. **(B)** Segmentation scores, **(C)** classification scores, **(D)** detection scores, and **(E)** regression scores, with teams ranked independently according to their performance in each task category. **(F)** Model size measured by the number of trainable parameters (in millions). The results demonstrate substantial variation in task-specific performance and model capacity across the submitted approaches.

### *5.1.3 Model size comparison*

**Figure 4F** illustrates substantial variation in model size among the submitted solutions, with parameter counts spanning approximately 22.5 M to 390.0 M. The largest models were used by T5, T2, and T1, whereas several competitive approaches employed considerably smaller models. Notably, model size did not show a direct correspondence with overall ranking: T1 and T2, with approximately 355.6 M and 389.0 M parameters, ranked first and second, respectively, whereas T5 used the largest model (390.0 M) but ranked fifth. Conversely, T9 achieved strong task-specific performance in detection and regression with a substantially smaller model of approximately 51.6 M parameters, yet ranked ninth overall because of its weaker segmentation and classification performance.

### *5.1.4 Robustness of the overall ranking*

In the official challenge-level ranking, the four task categories were assigned equal weights of 0.25, such that each task contributed equally to the final overall score. This design was intended to emphasize balanced multi-task capability and to avoid allowing any single task category to dominate the final leaderboard. To further evaluate whether the resulting ranking was robust to this specific weighting choice, we performed a weight-sensitivity analysis over the feasible weight simplex (**Figure 5**), systematically varying the weights assigned to the four task categories with $S_{overall} = w_1 S_{seg} + w_2 S_{cls} + w_3 S_{det} + (1 - w_1 - w_2 - w_3) S_{reg}$. Across 23,426 sampled feasible weight configurations, T1 exhibited the strongest ranking robustness, remaining the top-ranked team in 50.72% of all configurations, substantially exceeding T2 (18.17%) and T5 (14.01%). T4 ranked first in 6.73% of the configurations, followed by T8 (3.52%), T6 (2.67%), T9 (2.31%), and T12 (1.87%), whereas T3, T7, T10, and T11 did not attain the top rank under any sampled configuration. The spatial distribution of the rank-1 regions further revealed distinct task-specific preferences: T5 and T8 were favored when greater emphasis was placed on segmentation, T6 under classification-dominant weighting, and T9 under detection-dominant weighting, whereas T12 was favored when regression received greater emphasis. Collectively, these results demonstrate that although the official leaderboard was based on equal task weights, T1's overall superiority was maintained across a broad range of alternative weighting schemes, supporting the robustness of its top ranking and indicating that its advantage primarily arose from balanced performance across heterogeneous task categories rather than dependence on the specific equal-weight setting.

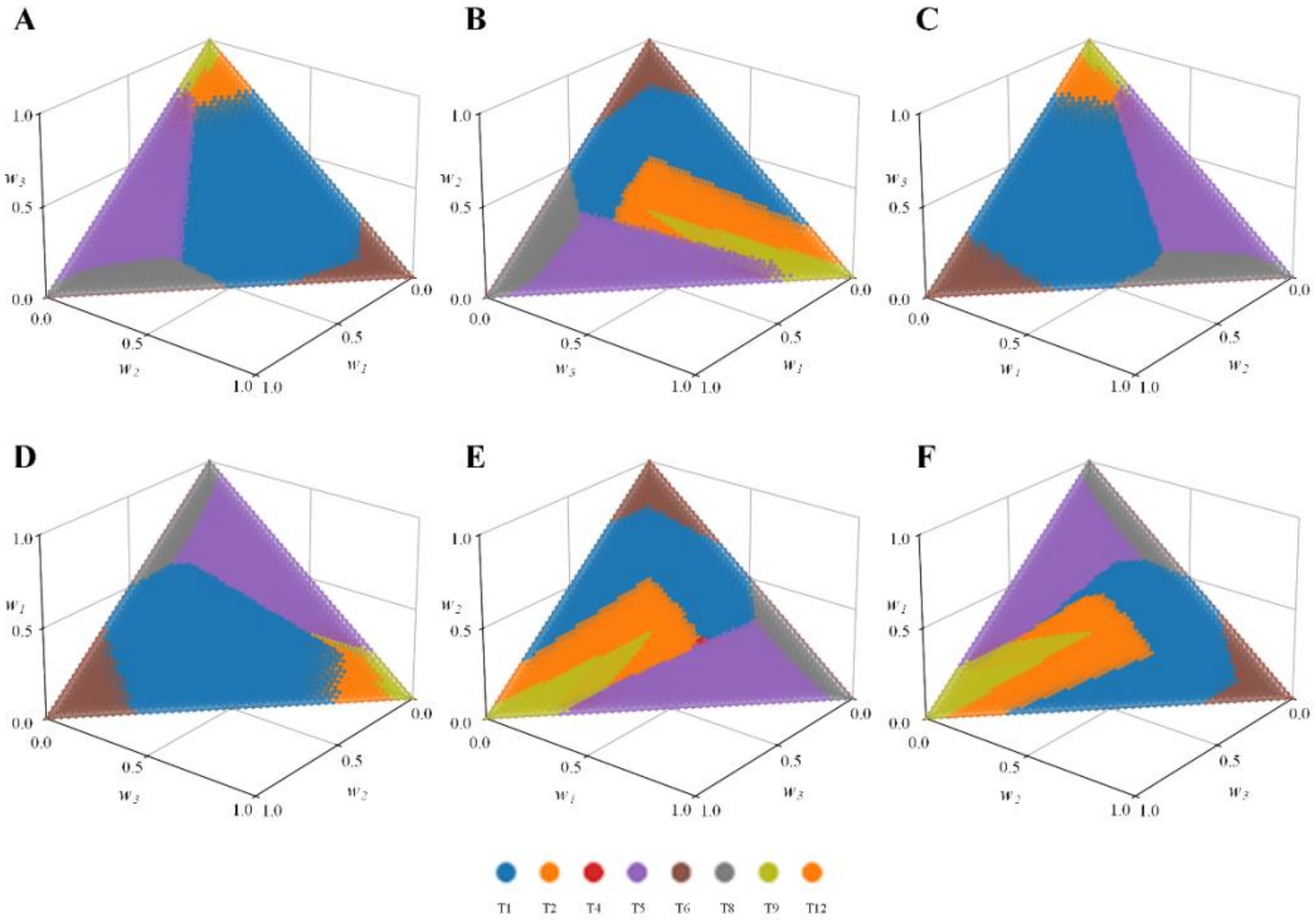

**Figure 5. Weight-sensitivity analysis of the overall ranking across different task-category weighting schemes.** The overall score for each team was calculated as $S_{overall} = w_1 S_{seg} + w_2 S_{cls} + w_3 S_{det} + (1 - w_1 - w_2 - w_3) S_{reg}$. Each point in the feasible weight simplex represents a valid weighting configuration and is assigned to the team achieving the highest overall score under that configuration. The six panels show all permutations of $w_1$, $w_1$ and $w_3$ along the three Cartesian axes, providing complementary views of the same weight simplex. Colors indicate the corresponding rank-1 team.

## *5.2 Metric-level performance of participating teams*

### *5.2.1 Segmentation performance*

As illustrated in **Figure 6**, all 12 segmentation subtasks were evaluated, but only the six segmentation subtasks (i.e., FH, FHPS, cervices, CO, FLung, and heart) with fully private test data contributed to the official challenge ranking. The normalized DSC and inverse-HD radar plots in **Figure 6A–B** reveal substantial target-dependent variations across anatomical structures, rather than uniformly high performance across all segmentation subtasks. In both plots, values closer to the outer boundary indicate better relative performance. As shown in **Figure 6A**, T12 demonstrated the broadest advantage in terms of region overlap, achieving the highest DSC on five of the 12 subtasks, including cervices, CO, FHPS, FLung, and TN. T9 ranked first on three subtasks, namely BT, CA, and FH, whereas T1 achieved the best DSC on FHeart and OT. The remaining two subtasks were led by T4 for heart and T2 for FAO. A similarly heterogeneous pattern was observed for boundary accuracy (**Figure 6B**). T12 achieved the best inverse-HD performance on four of the 12 subtasks, including CO, FLung, OT, and TN, while T9 ranked first on BT, CA, and FH. T1 obtained the lowest HD for cervices and FHeart, whereas T4, T10, and T5 achieved the best boundary accuracy for heart, FAO, and FHPS, respectively.

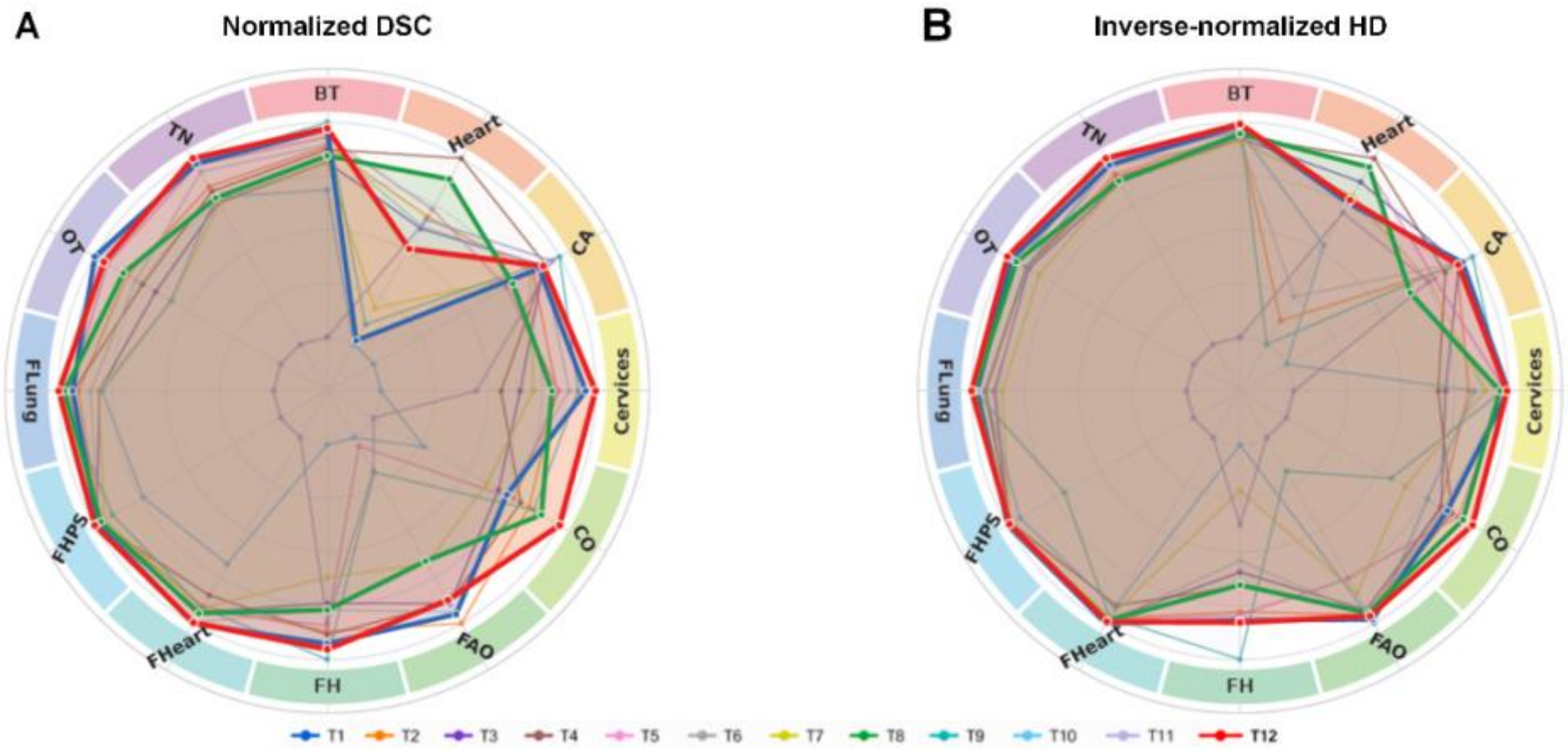

**Figure 6. Radar plots of segmentation performance across the 12 ultrasound subtasks:** breast tumor (BT), heart, carotid artery (CA), cervices, cervical os (CO), fetal abdomen organs (FAO), fetal head (FH), fetal heart (FHeart), fetal head and pubic symphysis (FHPS), fetal lung (FLung), ovary tumor (OT), and thyroid nodule (TN)**.** DSC and HD were independently normalized within each subtask to facilitate comparison across heterogeneous anatomical targets. DSC was normalized such that higher values indicate better performance, whereas HD was inversely normalized because lower HD represents superior boundary accuracy. Consequently, values closer to the outer boundary indicate better relative performance in both panels.

The quantitative results of all participating teams for the two segmentation metrics, DSC and HD, are summarized in **Table 8**. Across the 12 segmentation subtasks, the DSC values ranged from 0.7080 to 0.8827 for BT, 0.5251 to 0.8542 for heart, 0.8192 to 0.9626 for CA, 0.7947 to 0.9199 for cervices, 0.6766 to 0.8409 for CO, 0.5446 to 0.7774 for FAO, 0.9572 to 0.9805 for FH, 0.6236 to 0.9356 for FHeart, 0.4532 to 0.9352 for FHPS, 0.7409 to 0.8865 for FLung, 0.7438 to 0.8569 for OT, and 0.6478 to 0.8295 for TN. The corresponding HD values ranged from 28.7749 to 156.8030, 43.6309 to 329.3875, 7.7515 to 17.2098, 10.2826 to 51.0974, 95.9753 to 277.5500, 52.3614 to 200.2144, 8.5218 to 17.8069, 16.2856 to 229.2244, 13.8956 to 455.2970, 24.3354 to 78.5266, 49.5328 to 155.3466, and 39.7295 to 137.5761, respectively. Overall, FH and CA were relatively easier segmentation targets, as most methods achieved consistently high DSC values together with low HD values and comparatively narrow inter-team variation. In contrast, heart, FAO, FHeart, FHPS, CO, and TN were more challenging, exhibiting substantially lower overlap accuracy, larger boundary errors, and/or markedly wider inter-method variability. In particular, FHPS showed the largest performance dispersion, with DSC ranging from 0.4532 to 0.9352 and HD from 13.8956 to 455.2970. Heart and FHeart also showed considerable inter-team variation, while BT, FLung, and OT demonstrated intermediate difficulty, with relatively moderate DSC but larger boundary discrepancies than those observed for FH and CA.

Here, we focused on the difference between the subtask top solution with T8 (i.e., the highest task-level segmentation score) and T1 (i.e., the overall challenge winner) particularly on the six fully private segmentation subtasks (i.e., FH, FHPS, cervices, CO, FLung, and heart). For heart, T4 achieved the highest DSC of 0.8542, compared with 0.5319 for T1 and 0.8174 for T8; the difference between T4 and T1 was statistically significant, whereas that between T4 and T8 was not (**Figure 7**). For cervices, T12 achieved the highest DSC of 0.9199, while T1 and T8 achieved 0.9163 and 0.9039, respectively; neither comparison with T12 reached statistical significance (**Figure 7**). Similarly, for CO, T12 achieved 0.8409, compared with 0.7943 for T1 and 0.8249 for T8; both differences were statistically significant (**Figure 7**). For FH, T9 achieved the highest DSC of 0.9805, whereas T1 and T8 achieved 0.9791 and 0.9761, respectively; despite the relatively small numerical differences, both comparisons with T9 were statistically significant (**Figure 7**). A different pattern was observed for FHPS, where T12 achieved the highest DSC of 0.9352, compared with 0.9282 for T1 and 0.9195 for T8; with neither difference reaching statistical significance (**Figure 7**). Finally, for FLung, T12 achieved the highest DSC of 0.8865, while T1 and T8 achieved 0.8771 and 0.8827, respectively; the difference between T12 and T8 was not statistically significant, whereas that between T12 and T1 was statistically significant (**Figure 7**).

For HD, the subtask-specific winners showed a similarly heterogeneous pattern across the six fully private segmentation subtasks. For heart, T4 achieved the lowest HD of 43.6309, compared with 112.3916 for T1 and 57.0594 for T8; the difference between T4 and T1 was statistically significant, whereas that between T4 and T8 was not (**Figure 8**). For cervices, T1 itself achieved the lowest HD of 10.2826, compared with 11.8780 for T8, and the difference between T1 and T8 was statistically significant (**Figure 8**). For CO, T12 achieved the lowest HD of 95.9753, compared with 120.4278 for T1 and 105.1789 for T8; both the T12–T1 and T12–T8 differences were statistically significant (**Figure 8**). For FH, T9 achieved the lowest HD of 8.5218, while T1 and T8 obtained 10.2097 and 11.7384, respectively; both the T9–T1 and T9–T8 differences were statistically significant (**Figure 8**). For FHPS, T5 achieved the lowest HD of 13.8956, compared with 14.1695 for T1 and 16.3631 for T8; the difference between T5 and T8 was statistically significant, whereas that between T5 and T1 was not (**Figure 8**). Finally, for FLung, T12 achieved the lowest HD of 24.3354, compared with 25.6515 for T1 and 24.9785 for T8; the difference between T12 and T1 was statistically significant, whereas that between T12 and T8 was not (**Figure 8**).

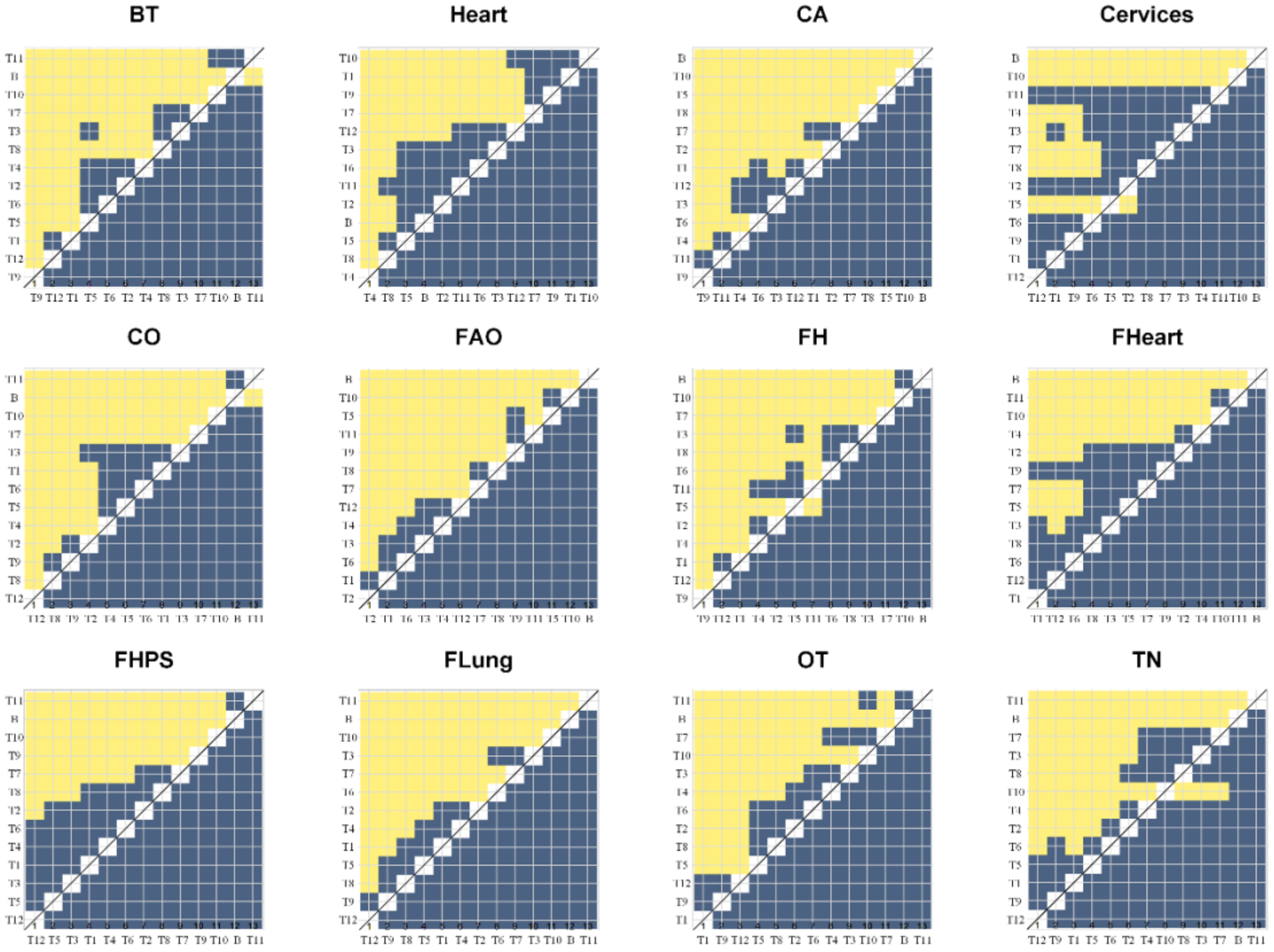

**Figure 7. Pairwise statistical comparison of DSC performance among the participating teams across the segmentation subtasks.** Each matrix presents the pairwise statistical significance of DSC differences between teams for a specific segmentation subtask. Yellow cells indicate statistically significant differences between the corresponding pair of teams ($p < 0.05$), whereas non-yellow cells indicate no statistically significant difference ($p \geq 0.05$).

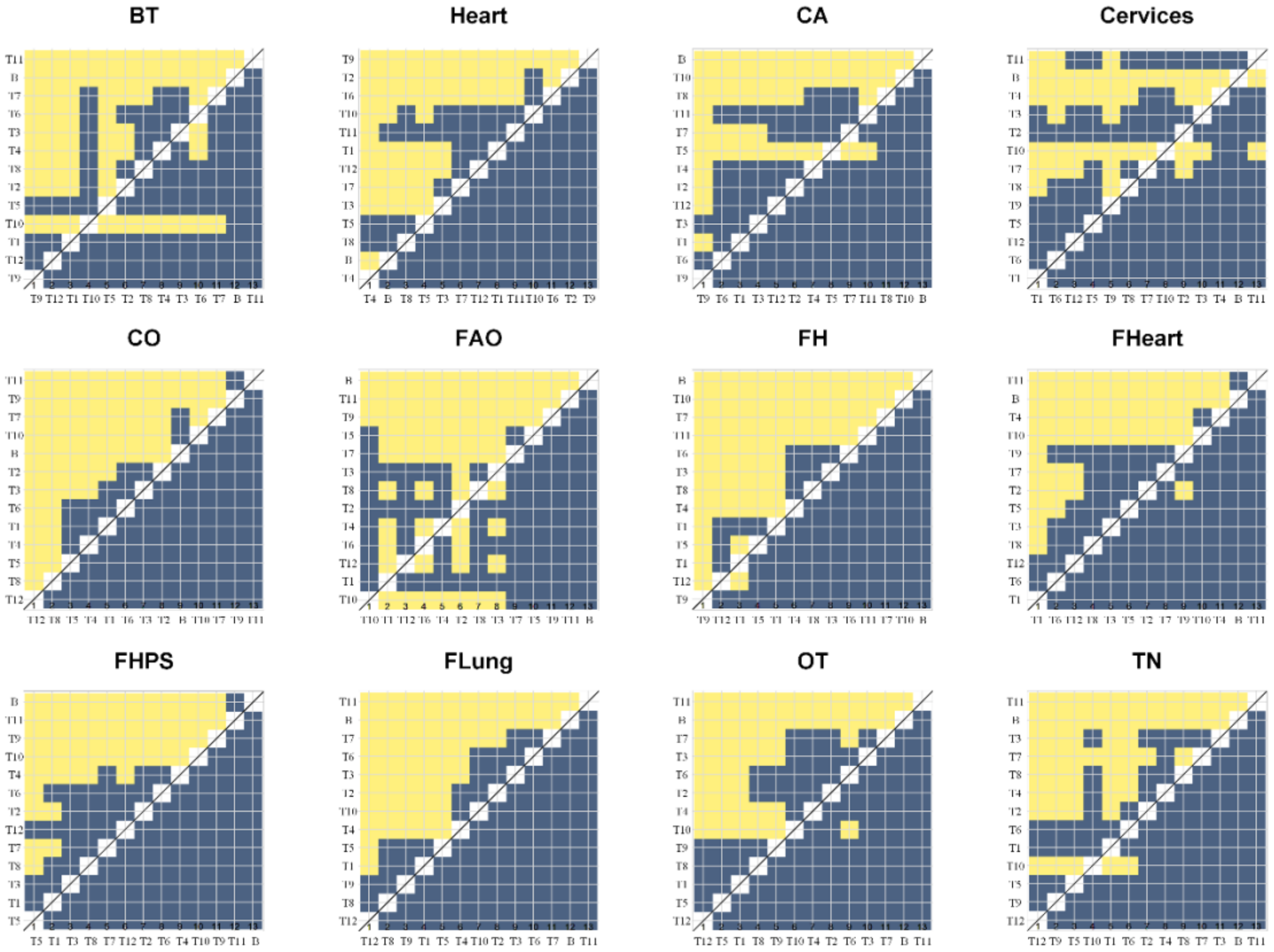

**Figure 8. Pairwise statistical comparison of HD performance among the participating teams across the segmentation subtasks.** Each matrix presents the pairwise statistical significance of HD differences between teams for a specific segmentation subtask. Yellow cells indicate statistically significant differences between the corresponding pair of teams ($p < 0.05$).

**Table 8.** Segmentation performance of top-performing methods.

| Metrics | Teams | BT | Heart | CA | Cervices | CO | FAO | FH | FHeart | FHPS | FLung | OT | TN |
|---|---|---|---|---|---|---|---|---|---|---|---|---|---|
| **DSC** | T1 | 0.8774 (0.1499) | 0.5319 (0.2312) | 0.9557 (0.0162) | 0.9163 (0.0850) | 0.7943 (0.1654) | 0.7714 (0.1271) | 0.9791 (0.0164) | **0.9356 (0.0263)** | 0.9282 (0.0242) | 0.8771 (0.0858) | **0.8569 (0.1952)** | 0.8242 (0.1768) |
| | T2 | 0.8636 (0.1685) | 0.7508 (0.0703) | 0.9535 (0.0163) | 0.9057 (0.1164) | 0.8139 (0.1396) | 0.7774 (0.1297) | 0.9780 (0.0191) | 0.9179 (0.0399) | 0.9211 (0.0379) | 0.8733 (0.0873) | 0.8372 (0.2071) | 0.8019 (0.2035) |
| | T3 | 0.8505 (0.1775) | 0.7301 (0.1060) | 0.9572 (0.0177) | 0.8922 (0.1503) | 0.7870 (0.1679) | 0.7646 (0.1293) | 0.9755 (0.0259) | 0.9239 (0.0408) | 0.9297 (0.0301) | 0.8590 (0.1097) | 0.8199 (0.2151) | 0.7865 (0.2045) |
| | T4 | 0.8609 (0.1625) | **0.8542 (0.0354)** | 0.9579 (0.0254) | 0.8852 (0.1425) | 0.8064 (0.1280) | 0.7641 (0.1236) | 0.9783 (0.0160) | 0.9066 (0.0397) | 0.9256 (0.0266) | 0.8766 (0.0821) | 0.8278 (0.1950) | 0.7974 (0.1898) |
| | T5 | 0.8709 (0.1497) | 0.7647 (0.1575) | 0.9446 (0.0172) | 0.9063 (0.0850) | 0.8004 (0.1559) | 0.6623 (0.1354) | 0.9775 (0.0162) | 0.9224 (0.0387) | 0.9326 (0.0231) | 0.8792 (0.0892) | 0.8492 (0.1940) | 0.8231 (0.1735) |
| | T6 | 0.8648 (0.1597) | 0.7340 (0.1021) | 0.9572 (0.0152) | 0.9102 (0.1002) | 0.7943 (0.1565) | 0.7699 (0.1244) | 0.9761 (0.0246) | 0.9346 (0.0264) | 0.9247 (0.0224) | 0.8651 (0.0956) | 0.8319 (0.2084) | 0.8164 (0.1780) |
| | T7 | 0.8504 (0.1655) | 0.5893 (0.0944) | 0.9525 (0.0251) | 0.8971 (0.1219) | 0.7767 (0.1561) | 0.7386 (0.1318) | 0.9732 (0.0212) | 0.9198 (0.0404) | 0.9101 (0.0274) | 0.8595 (0.0984) | 0.8104 (0.2092) | 0.7849 (0.2043) |
| | T8 | 0.8556 (0.1662) | 0.8174 (0.0668) | 0.9467 (0.0194) | 0.9039 (0.0997) | 0.8249 (0.1308) | 0.7370 (0.1242) | 0.9761 (0.0217) | 0.9252 (0.0382) | 0.9195 (0.0172) | 0.8827 (0.0769) | 0.8395 (0.2023) | 0.7909 (0.2172) |
| | T9 | **0.8827 (0.1456)** | 0.5602 (0.1469) | **0.9626 (0.0145)** | 0.9135 (0.1126) | 0.8181 (0.1387) | 0.6794 (0.0942) | **0.9805 (0.0205)** | 0.9197 (0.0627) | 0.8892 (0.0296) | 0.8852 (0.0788) | 0.8554 (0.1913) | 0.8261 (0.1686) |
| | T10 | 0.8280 (0.1481) | 0.5251 (0.2801) | 0.8995 (0.0432) | 0.8410 (0.1399) | 0.7213 (0.1777) | 0.6567 (0.1207) | 0.9614 (0.0300) | 0.8746 (0.0683) | 0.8100 (0.1139) | 0.8573 (0.0846) | 0.8105 (0.1961) | 0.7915 (0.1787) |
| | T11 | 0.7080 (0.3570) | 0.7458 (0.1931) | 0.9602 (0.0211) | 0.8761 (0.2139) | 0.6766 (0.2592) | 0.6786 (0.1755) | 0.9772 (0.0330) | 0.7442 (0.3313) | 0.4532 (0.3355) | 0.7409 (0.2933) | 0.7438 (0.3092) | 0.6478 (0.3288) |
| | T12 | 0.8779 (0.1521) | 0.6942 (0.1274) | 0.9571 (0.0164) | **0.9199 (0.0774)** | **0.8409 (0.1190)** | 0.7623 (0.1221) | 0.9796 (0.0142) | 0.9348 (0.0253) | **0.9352 (0.0310)** | **0.8865 (0.0794)** | 0.8513 (0.2077) | **0.8295 (0.1651)** |
| | B | 0.7501 (0.2279) | 0.7567 (0.0821) | 0.8192 (0.0976) | 0.7947 (0.1827) | 0.6865 (0.1756) | 0.5446 (0.1424) | 0.9572 (0.0549) | 0.6236 (0.2750) | 0.4664 (0.0149) | 0.8370 (0.1131) | 0.7747 (0.2339) | 0.6987 (0.2553) |
| **HD** | T1 | 30.4813 (71.5457) | 112.3916 (50.8202) | 8.2538 (3.1428) | **10.2826 (8.8785)** | 120.4278 (93.2532) | 55.5166 (103.2486) | 10.2097 (12.6203) | **16.2856 (5.9923)** | 14.1695 (3.5593) | 25.6515 (17.3838) | 51.7152 (80.6573) | 43.1820 (81.4039) |
| | T2 | 35.3756 (81.3248) | 293.0828 (62.7622) | 8.5423 (3.2773) | 17.7951 (72.0238) | 127.2552 (93.4227) | 59.4448 (115.9576) | 10.5827 (11.3360) | 22.4884 (10.1769) | 18.6511 (11.9960) | 28.0357 (19.9071) | 60.1740 (67.8486) | 47.9936 (83.8880) |
| | T3 | 38.0678 (71.0814) | 79.9145 (47.7626) | 8.4349 (5.3539) | 22.2338 (84.4161) | 126.3662 (97.4936) | 63.1086 (109.8520) | 12.2950 (14.4967) | 20.6182 (10.6851) | 16.2735 (7.6993) | 30.0492 (21.5713) | 61.4586 (66.0271) | 52.3505 (94.3639) |
| | T4 | 37.1398 (66.1684) | **43.6309 (43.0855)** | 9.1308 (6.1317) | 23.6005 (74.2671) | 115.9356 (76.4677) | 59.3693 (102.2908) | 11.6915 (10.3461) | 36.8701 (52.4747) | 22.1854 (13.1777) | 27.6636 (20.1946) | 60.1201 (61.3416) | 49.7536 (81.5176) |
| | T5 | 33.8453 (86.1005) | 58.6913 (78.0845) | 9.6853 (2.9795) | 10.8260 (9.1198) | 110.1372 (84.6120) | 88.1686 (138.9905) | 10.4401 (10.3112) | 20.9465 (8.8358) | **13.8956 (4.7826)** | 25.8587 (18.9234) | 49.7878 (57.3901) | 40.5027 (70.2959) |
| | T6 | 38.6023 (78.2239) | 256.4338 (83.6982) | 8.1582 (2.9668) | 10.4992 (8.4986) | 123.8931 (93.7920) | 58.2164 (102.3342) | 12.7956 (17.5219) | 17.7598 (6.3331) | 20.3655 (16.2706) | 30.5512 (27.6829) | 60.3051 (72.8143) | 44.0198 (82.8390) |
| | T7 | 39.8191 (72.8161) | 101.2957 (45.9314) | 9.9554 (13.1648) | 14.6701 (16.0453) | 161.2960 (129.4861) | 76.2333 (120.3807) | 15.8216 (21.6277) | 22.8652 (13.9202) | 18.0236 (6.1153) | 32.0773 (29.6210) | 67.3934 (82.6882) | 51.6783 (75.9632) |
| | T8 | 35.3942 (78.9601) | 57.0594 (44.1859) | 10.9161 (19.6932) | 11.8780 (12.2963) | 105.1789 (81.6870) | 60.7549 (106.0203) | 11.7384 (13.5436) | 19.7937 (8.0206) | 16.3631 (5.0752) | 24.9785 (17.3938) | 54.5162 (68.6613) | 51.5941 (99.0894) |

| | | | | | | | | | | | | |
|---|---|---|---|---|---|---|---|---|---|---|---|---|
| T9 | **28.7749<br>(48.9759)** | 329.3875<br>(76.7156) | **7.7515<br>(3.1327)** | 11.3875<br>(15.3417) | 175.2435<br>(73.5968) | 173.4787<br>(69.0215) | 8.5218<br>(9.6220) | 23.6480<br>(27.8965) | 148.8338<br>(9.6351) | 25.0640<br>(17.2392) | 55.3500<br>(68.4404) | 40.4606<br>(60.2954) |
| T10 | 33.3642<br>(51.8547) | 177.1951<br>(233.3529) | 17.2098<br>(25.5263) | 16.7141<br>(11.6387) | 139.7258<br>(88.4567) | **52.3614<br>(86.3221)** | 17.8069<br>(11.6188) | 33.9942<br>(18.7221) | 43.1638<br>(88.8000) | 27.6833<br>(18.1870) | 59.8810<br>(62.2013) | 42.6453<br>(55.4653) |
| T11 | 156.8030<br>(283.2358) | 126.7522<br>(200.4518) | 9.9655<br>(21.2181) | 51.0974<br>(174.5510) | 277.5500<br>(300.3056) | 200.2144<br>(223.6134) | 14.3459<br>(27.1873) | 229.2244<br>(411.7453) | 455.2970<br>(347.9674) | 78.5266<br>(111.3777) | 155.3466<br>(254.5321) | 137.5761<br>(203.6255) |
| T12 | 29.7149<br>(61.7501) | 107.8206<br>(53.7115) | 8.4659<br>(3.7586) | 10.5332<br>(8.0617) | **95.9753<br>(71.9331)** | 58.1990<br>(100.0443) | 10.1199<br>(7.5736) | 18.3795<br>(7.0155) | 18.2237<br>(16.9970) | **24.3354<br>(16.7038)** | **49.5328<br>(61.0632)** | **39.7295<br>(72.1479)** |
| B | 57.2491<br>(98.1427) | 54.1312<br>(30.4513) | 22.3013<br>(34.4820) | 39.0340<br>(122.0783) | 138.1247<br>(73.9147) | 340.7489<br>(222.6893) | 28.9704<br>(40.7489) | 108.2793<br>(199.9253) | 469.5307<br>(5.9119) | 33.9785<br>(23.0459) | 69.6411<br>(65.3077) | 66.9639<br>(107.4348) |

BT: Breast Tumor; CA: Carotid Artery; CO: Cervical Os; FAO: Fetal Abdomen Organs; FH: Fetal Head; FHeart: Fetal Heart; FHPS: Fetal Head and Pubic Symphsis; Flung: Fetal Lung; OT: Ovary Tumor; TN: Thyroid Nodule;

### *5.2.2 Classification performance*

As illustrated in **Figure 9**, classification performance was evaluated on nine heterogeneous datasets using three complementary metrics (i.e., AUC, F1-score, and MCC). For AUC (**Figure 9A** and **Table 9**), T1 achieved the highest values on BT (2) (0.9328), BT (3) (0.9747), and FL (0.9693). T2 ranked first on FHP (0.9884) and LT (0.9829), while T6 achieved the best AUC on FBP (0.9271). T9 obtained the highest AUC on FP (0.9965), and T12 performed best on LD (0.6519). For AO, nearly all finalist teams reached an AUC of 1.0000, indicating near-ceiling discriminative performance on this subtask. For F1-score **(Figure 9B** and **Table 9)**, the leading teams differed substantially across subtasks. T8 achieved the highest F1 on BT (2) (0.8402), T5 led BT (3) (0.9040) and FP (0.9557), and T7 achieved the best F1 on FHP (0.8873) and FL (0.9051). T1 obtained the highest F1 on FBP (0.7793), whereas T2 led LT (0.9311) and T6 achieved the best result on LD (0.6085). For AO, several teams achieved the maximum F1-score of 1.0000, again reflecting very strong performance on this relatively easier classification target. For MCC **(Figure 9C** and **Table 9)**, T8 achieved the highest value on BT (2) (0.6820), while T5 performed best on BT (3) (0.8626) and FP (0.9493). T2 achieved the highest MCC on FHP (0.8609) and LT (0.8627), whereas T1 ranked first on FBP (0.7542). T6 obtained the strongest MCC on LD (0.2170), and T7 achieved the highest MCC on FL (0.8592). For AO, multiple methods achieved an MCC of 1.0000.

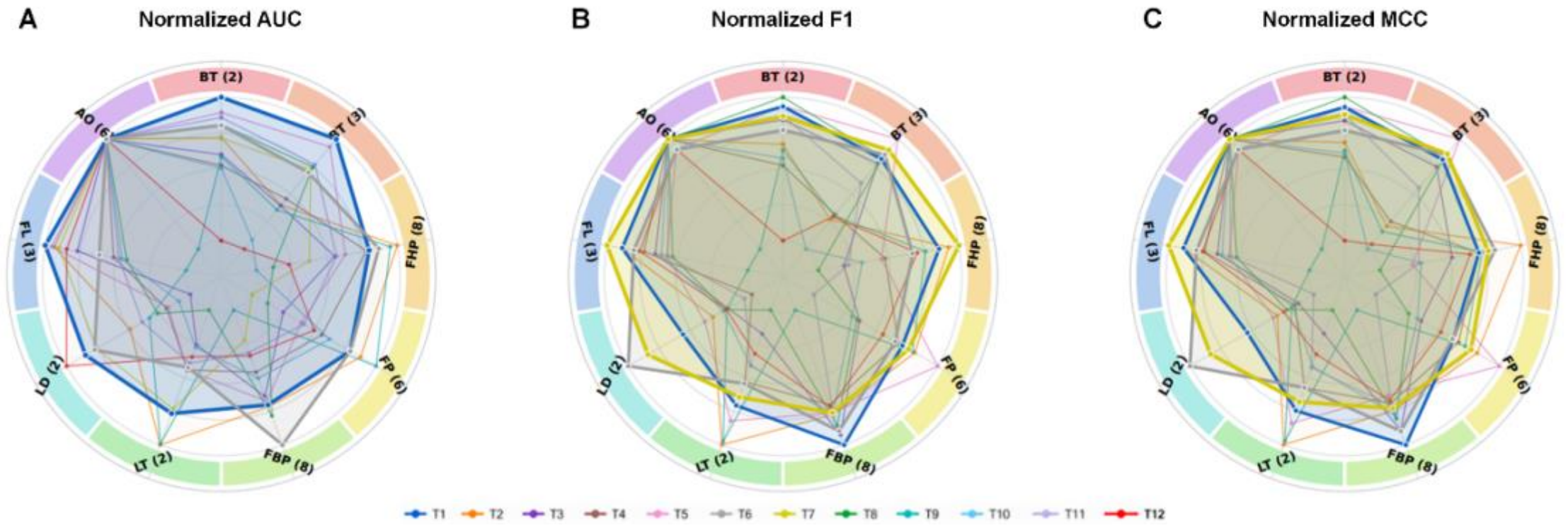

**Figure 9. Radar plots comparing classification performance across the ultrasound classification subtasks using three complementary metrics: (A)** area under the receiver operating characteristic curve (AUC), **(B)** F1-score, and **(C)** Matthews correlation coefficient (MCC). There are 9 subtasks: two-class classification of breast tumor (BT (2)), three-class classification of breast tumor (BT (3)), eight-class classification of fetal head position (FHP(8)), six-class classification of fetal plance (FP(6)), eight-class classification of fetal breech position (FBP(8)), two-class classification of lung tumor (LT (2)), two-class classification of lung disease (LD (2)), three-class classification of fetal lung (FL (3)), and six-class classification of abdominal organs (AO(6)). For all three metrics, higher values indicate better performance; therefore, points closer to the outer boundary represent superior classification performance.

**Table 9.** Classification performance of top-performing methods.

| Metrics | Teams | BT (2) | BT (3) | FHP (8) | FP (6) | FBP (8) | LT (2) | LD (2) | FL (3) | AO (6) |
|---|---|---|---|---|---|---|---|---|---|---|
| **AUC** | T1 | **0.9328** | **0.9747** | 0.9852 | 0.9955 | 0.9088 | **0.9764** | 0.6369 | **0.9693** | **1.000** |
| | T2 | 0.8926 | 0.9493 | **0.9884** | 0.9959 | 0.9097 | 0.9829 | 0.6017 | 0.9678 | **1.000** |
| | T3 | 0.8756 | 0.9491 | 0.9813 | 0.9929 | 0.9049 | 0.9622 | 0.5542 | 0.9639 | **1.000** |
| | T4 | 0.8648 | 0.9517 | 0.9849 | 0.9944 | 0.8938 | 0.9674 | 0.5730 | 0.9578 | **1.000** |
| | T5 | 0.9176 | 0.9718 | 0.9825 | 0.9936 | 0.9072 | 0.9674 | 0.5716 | 0.9682 | **1.000** |
| | T6 | 0.9048 | 0.9619 | 0.9863 | 0.9955 | **0.9271** | 0.9669 | 0.6297 | 0.9602 | **1.000** |
| | T7 | 0.8920 | 0.9630 | 0.9784 | 0.9917 | 0.8792 | 0.9755 | 0.6281 | 0.9670 | **1.000** |
| | T8 | 0.9056 | 0.9640 | 0.9743 | 0.9923 | 0.9138 | 0.9550 | 0.5801 | 0.9556 | **1.000** |
| | T9 | 0.8734 | 0.9475 | 0.9876 | **0.9965** | 0.8654 | 0.9827 | 0.5865 | 0.9456 | 0.9987 |
| | T10 | 0.8622 | 0.9360 | 0.9724 | 0.9947 | 0.8966 | 0.9627 | 0.5633 | 0.9564 | **1.000** |
| | T11 | 0.9126 | 0.9649 | 0.9815 | 0.9937 | 0.8849 | 0.9660 | 0.5921 | 0.9569 | **1.000** |
| | T12 | 0.7898 | 0.9324 | 0.9761 | 0.9941 | 0.8863 | 0.9647 | **0.6519** | 0.9657 | **1.000** |
| | B | 0.9047 | 0.9523 | 0.9765 | 0.9920 | 0.8921 | 0.9644 | 0.6039 | 0.9676 | **1.000** |
| **F1** | T1 | 0.8319 | 0.8847 | 0.8771 | 0.9477 | **0.7793** | 0.9168 | 0.5688 | 0.8950 | **1.000** |
| | T2 | 0.7978 | 0.8251 | **0.8821** | 0.9505 | 0.6925 | **0.9311** | 0.5471 | 0.8950 | **1.000** |
| | T3 | 0.8199 | 0.8802 | 0.8284 | 0.9380 | 0.7506 | 0.8909 | 0.5362 | 0.8730 | **1.000** |
| | T4 | 0.7787 | 0.8304 | 0.8495 | 0.9468 | 0.6651 | 0.9082 | 0.5188 | 0.8805 | **1.000** |
| | T5 | 0.8324 | **0.9040** | 0.8476 | **0.9557** | 0.6870 | 0.9224 | 0.5530 | 0.8654 | 0.9912 |
| | T6 | 0.8106 | 0.8888 | 0.8635 | 0.9461 | 0.7397 | 0.9089 | **0.6085** | 0.8873 | 0.9907 |
| | T7 | 0.8230 | 0.8933 | 0.8873 | 0.9491 | 0.6874 | 0.9138 | 0.5942 | **0.9051** | **1.000** |
| | T8 | **0.8402** | 0.8863 | 0.8152 | 0.9374 | 0.7242 | 0.8823 | 0.5380 | 0.8615 | **1.000** |
| | T9 | 0.7926 | 0.8293 | 0.8702 | 0.9500 | 0.3930 | 0.9299 | 0.5370 | 0.8116 | 0.9022 |
| | T10 | 0.7852 | 0.7964 | 0.8377 | 0.9363 | 0.6907 | 0.9024 | 0.5395 | 0.8690 | **1.000** |
| | T11 | 0.8237 | 0.8610 | 0.8307 | 0.9277 | 0.6958 | 0.9023 | 0.5242 | 0.8646 | **1.000** |
| | T12 | 0.7109 | 0.8281 | 0.8659 | 0.9433 | 0.6706 | 0.8981 | 0.5375 | 0.8835 | 0.9907 |
| | B | 0.8307 | 0.8093 | 0.7975 | 0.9201 | 0.7332 | 0.8283 | 0.5803 | 0.8582 | 0.8295 |
| **MCC** | T1 | 0.6641 | 0.8380 | 0.8415 | 0.9394 | **0.7542** | 0.8378 | 0.1407 | 0.8448 | **1.000** |
| | T2 | 0.6005 | 0.7573 | **0.8609** | 0.9445 | 0.6695 | **0.8627** | 0.1010 | 0.8447 | **1.000** |
| | T3 | 0.6398 | 0.8293 | 0.8291 | 0.9325 | 0.7195 | 0.7818 | 0.07317 | 0.8118 | **1.000** |
| | T4 | 0.5737 | 0.7630 | 0.8416 | 0.9405 | 0.6517 | 0.8211 | 0.07736 | 0.8245 | **1.000** |
| | T5 | 0.6654 | **0.8626** | 0.8107 | **0.9493** | 0.6328 | 0.8470 | 0.1062 | 0.8004 | 0.9892 |
| | T6 | 0.6223 | 0.8436 | 0.8489 | 0.9392 | 0.7204 | 0.8211 | **0.2170** | 0.8322 | 0.9892 |
| | T7 | 0.6507 | 0.8447 | 0.8459 | 0.9432 | 0.6644 | 0.8314 | 0.1897 | **0.8592** | **1.000** |
| | T8 | **0.6820** | 0.8419 | 0.7956 | 0.9298 | 0.6894 | 0.7647 | 0.08797 | 0.7932 | **1.000** |
| | T9 | 0.5855 | 0.7508 | 0.8430 | 0.9419 | 0.4219 | 0.8599 | 0.08206 | 0.7224 | 0.8852 |
| | T10 | 0.5808 | 0.7297 | 0.8148 | 0.9317 | 0.6797 | 0.8054 | 0.08057 | 0.8074 | **1.000** |
| | T11 | 0.6509 | 0.8039 | 0.8138 | 0.9227 | 0.6575 | 0.8067 | 0.05269 | 0.7991 | **1.000** |
| | T12 | 0.4231 | 0.7355 | 0.8375 | 0.9367 | 0.6444 | 0.7969 | 0.09248 | 0.8261 | 0.9892 |
| | B | 0.6662 | 0.7261 | 0.7865 | 0.9119 | 0.7093 | 0.7015 | 0.1610 | 0.8004 | 0.8487 |

BT: Breast Tumor; FHP: Fetal Head Position; FP: Fetal Plane; FBP: Fetal Breech Position; LT: Liver Tumor; LD: Lung Disease; AO: Abdominal Organs.

Here, we focused on the difference between T6, which achieved the highest task-level classification score, and T1, the overall challenge winner, particularly on the two fully private classification subtasks, i.e., FHP (8) and FBP (8) (**Table 9**). For AUC, T6 consistently outperformed T1 on both private subtasks. On FHP (8), T6 achieved an AUC of 0.9863, slightly higher than 0.9852 for T1, corresponding to a relatively small absolute difference of 0.0011. On FBP (8), the advantage of T6 was more pronounced, with an AUC of 0.9271 compared with 0.9088 for T1, yielding an absolute difference of 0.0183. Notably, T6 achieved the highest AUC among all participating teams on FBP (8), whereas the highest AUC on FHP (8) was achieved by T2 (0.9884). For F1-score, an opposite pattern was observed, with T1 outperforming T6 on both private subtasks. On FHP (8), T1 achieved an F1-score of 0.8771, compared with 0.8635 for T6, corresponding to an absolute advantage of 0.0136. On FBP (8), T1 achieved an F1-score of 0.7793, exceeding T6 (0.7397) by 0.0396. For MCC, the relative performance of T1 and T6 was subtask dependent. On FHP (8), T6 achieved an MCC of 0.8489, slightly higher than 0.8415 for T1, corresponding to an absolute difference of only 0.0074; however, neither method achieved the best MCC on this subtask, which was obtained by T2 (0.8609). In contrast, on FBP (8), T1 achieved an MCC of 0.7542, substantially higher than 0.7204 for T6, representing an absolute advantage of 0.0338.

### *5.2.3 Detection performance*

As illustrated in **Figure 10**, T9 achieved the highest IoU for both SC and TN, while T4 achieved the highest IoU for UF. The quantitative results in **Table 10** reveal substantial target-dependent variation in detection performance. Across the 12 finalist teams, IoU values ranged from 0.6531 to 0.8856 for SC, 0.4173 to 0.7741 for TN, and 0.3499 to 0.7812 for UF. Among the subtasks, SC was generally the easiest detection target, as most teams achieved relatively high IoU values and the strongest solutions exceeded 0.88. TN was moderately more challenging, with lower mean localization accuracy and comparatively large standard deviations across cases. UF exhibited the greatest inter-method heterogeneity, with IoU ranging from only 0.3499 for T8 to 0.7812 for T4.

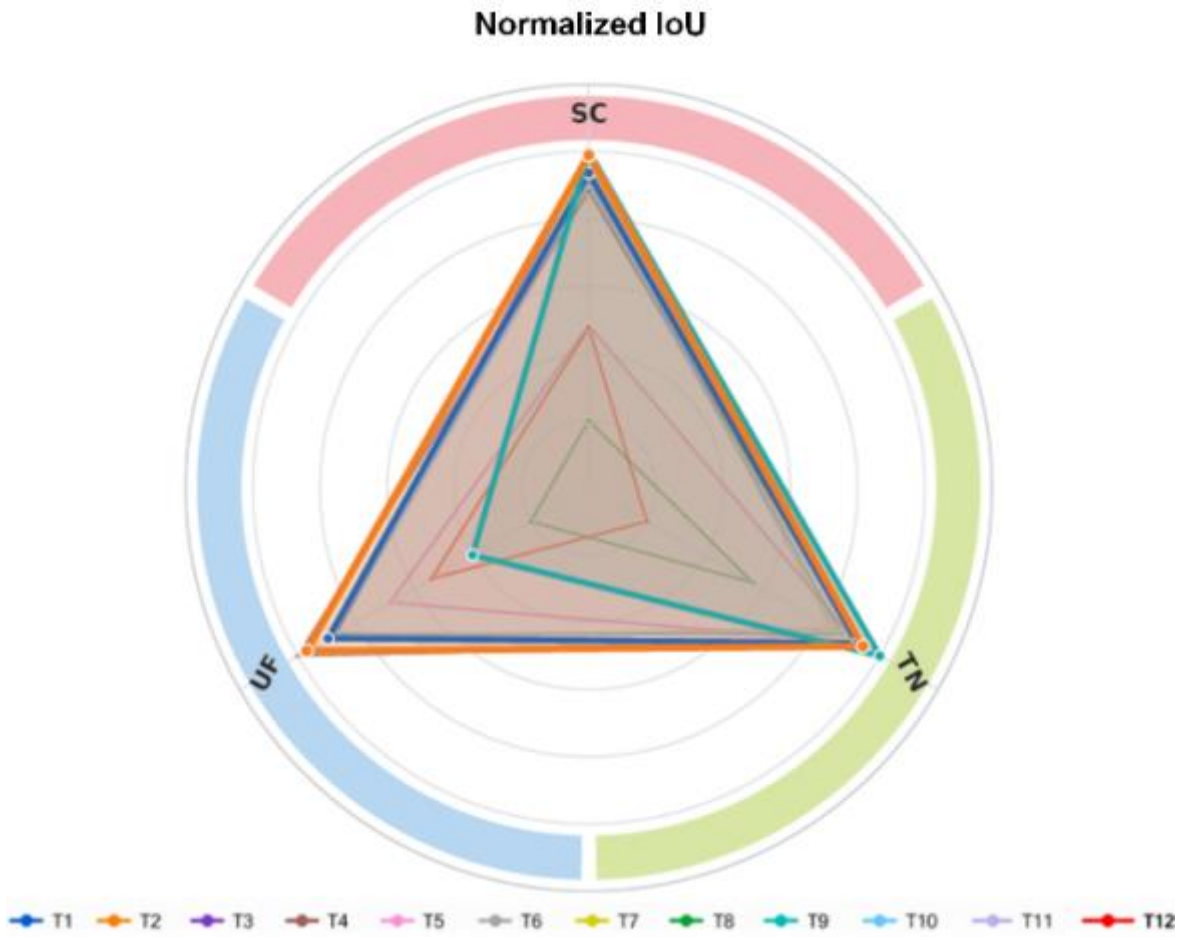

**Figure 10. Radar plot of detection performance across three ultrasound subtasks.** IoU values were independently min–max normalized within each subtask to facilitate comparison across heterogeneous detection targets. Larger radial values indicate better relative localization performance, with the outer boundary corresponding to the best-performing method for each subtask.

Here, we focused on the difference between T9, which achieved the highest task-level detection score, and T1, the overall challenge winner, particularly on the fully private detection subtask, TN. T9 achieved an IoU of $0.7741 \pm 0.2220$, compared with $0.7399 \pm 0.2064$ for T1, yielding an absolute difference of 0.0342. This difference was statistically significant ($p < 0.05$), demonstrating a clear performance advantage of T9 over T1 on the private TN detection subtask (**Figure 11**).

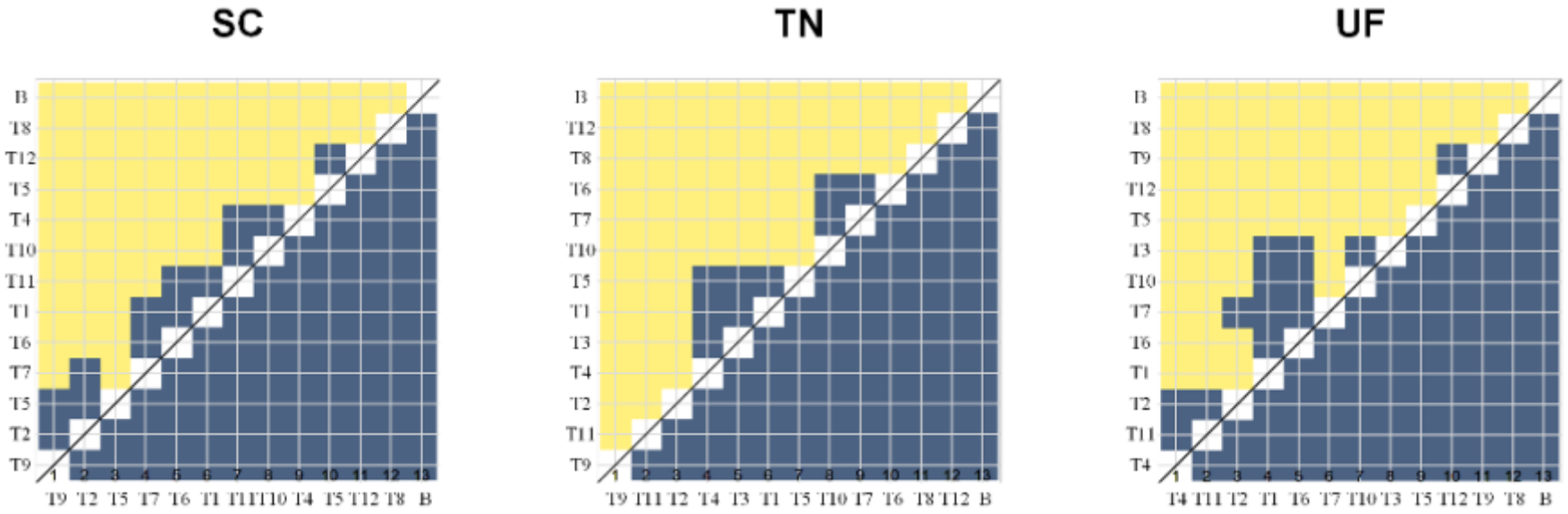

**Figure 11. Pairwise statistical comparison of IoU performance among the participating teams across the detection subtasks.** Each matrix presents the pairwise statistical significance of IoU differences between teams for a specific segmentation subtask. Yellow cells indicate statistically significant differences between the corresponding pair of teams ($p < 0.05$).

**Table 10.** Detection performance of top-performing methods.

| Metrics | Teams | SC | TN | UF |
|---|---|---|---|---|
| IoU | T1 | 0.8671 (0.0833) | 0.7399 (0.2064) | 0.7253 (0.1320) |
| | T2 | 0.8826 (0.0779) | 0.7484 (0.2138) | 0.7650 (0.1396) |
| | T3 | 0.8811 (0.0891) | 0.7404 (0.2095) | 0.7104 (0.1626) |
| | T4 | 0.8511 (0.0957) | 0.7409 (0.2166) | **0.7812 (0.1353)** |
| | T5 | 0.7353 (0.1093) | 0.7379 (0.2032) | 0.6099 (0.1875) |
| | T6 | 0.8694 (0.0752) | 0.7018 (0.2205) | 0.7245 (0.1581) |
| | T7 | 0.8746 (0.0793) | 0.7121 (0.2335) | 0.7147 (0.2295) |
| | T8 | 0.6531 (0.1705) | 0.5800 (0.2348) | 0.3499 (0.2249) |
| | T9 | **0.8856 (0.0907)** | **0.7741 (0.2220)** | 0.4575 (0.3243) |
| | T10 | 0.8574 (0.0767) | 0.7168 (0.2156) | 0.7108 (0.1531) |
| | T11 | 0.8622 (0.0849) | 0.7502 (0.2500) | 0.7740 (0.1826) |
| | T12 | 0.7335 (0.1206) | 0.4173 (0.2517) | 0.5335 (0.2299) |
| | B | 0.5104 (0.1838) | 0.2140 (0.2325) | 0.0795 (0.1285) |

SC: Spinal Cord; UF: Uterine Fibroid; TN: Thyroid Nodule.

#### *5.2.4 Regression performance*

As illustrated in **Figure 12**, MRE was independently transformed using reverse min–max normalization within each subtask, such that larger radial values indicate better relative performance and the outer boundary corresponds to the lowest MRE achieved for the respective target. T12 achieved the best performance on both CL and FL, while T9 achieved the lowest MRE for AoP.

The quantitative results in **Table 11** demonstrate substantial target-dependent variation in regression performance. Across the 12 finalist teams, MRE ranged from 11.7500 to 47.9148 for AoP, 7.5777 to 17.9107 for CL, and 26.5927 to 97.5640 for FL. CL generally showed the lowest absolute localization errors, whereas FL exhibited substantially larger MREs and considerably greater inter-case variability, with several methods showing standard deviations exceeding their corresponding mean errors. AoP showed an intermediate level of difficulty.

Here, we focused on the difference between T9, which achieved the highest task-level regression score, and T1, the overall challenge winner, across the three fully private regression subtasks. T9 achieved the highest normalized regression score of 0.9949, whereas T1 obtained 0.9640 and ranked sixth in the regression category (**Table 7**). For AoP, T9 achieved an MRE of 11.7500 ± 7.2107, substantially lower than 24.8426 ± 7.9509 for T1, corresponding to an absolute reduction of 13.0926. Importantly, the pairwise statistical analysis in **Figure 13** showed that this difference was statistically significant, confirming a clear advantage of T9 over T1 for AoP localization. For CL, T9 also achieved a lower MRE than T1 (8.1294 ± 19.0345 vs. 8.5527 ± 15.5407), corresponding to an absolute reduction of 0.4233; despite the relatively small difference in mean MRE, the pairwise comparison in **Figure 13** indicated that the difference between T9 and T1 was statistically significant. An opposite pattern was observed for FL. T1 achieved an MRE of 38.1056 ± 60.2084, whereas T9 obtained 47.7127 ± 100.4669, corresponding to an absolute difference of 9.6071 in favor of T1. This difference was also statistically significant according to **Figure 13**, indicating that T1 provided more accurate fetal-femur landmark localization than the regression task-level winner on this subtask.

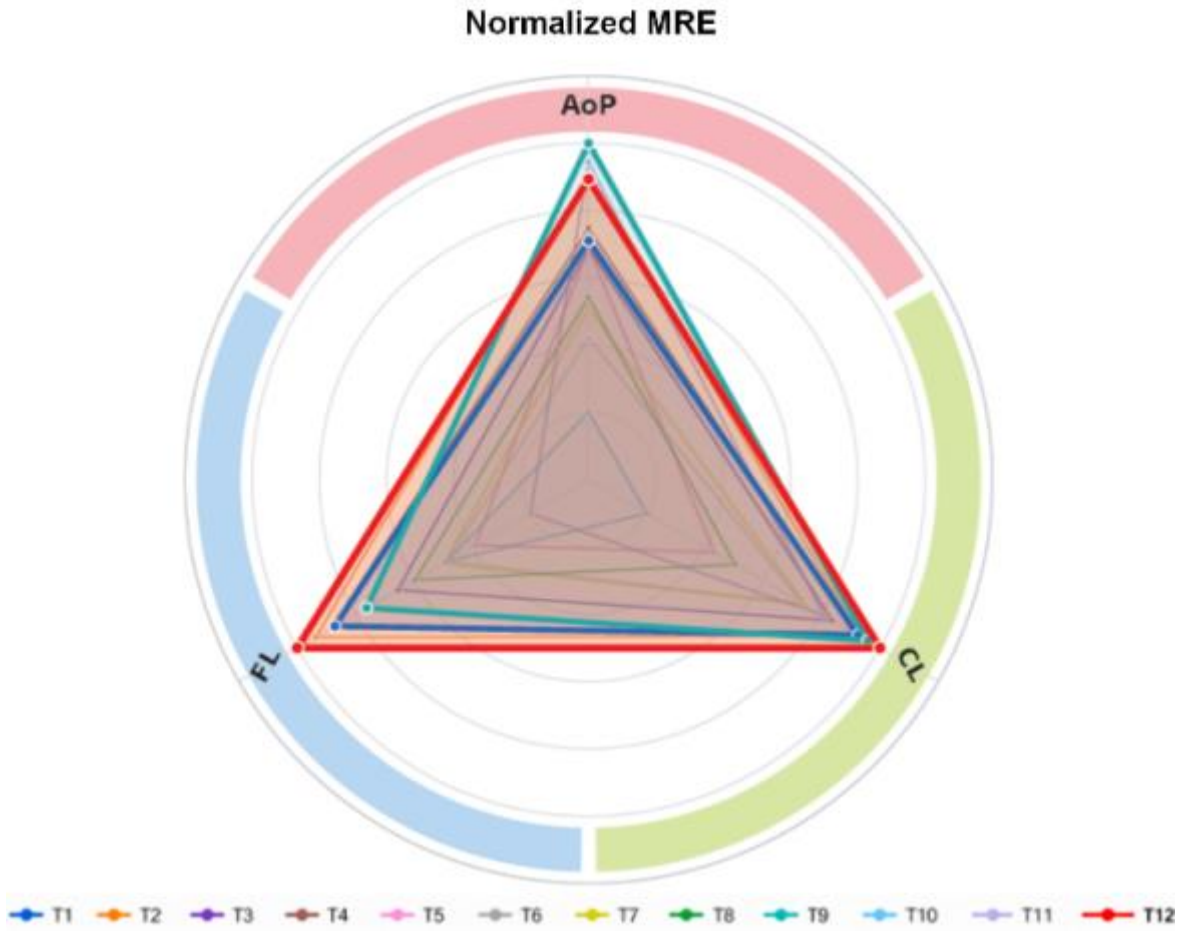

**Figure 12. Radar plot of landmark-based regression performance across three ultrasound subtasks.** Mean radial error (MRE) was independently transformed using reverse min–max normalization for each subtask, such that larger radial values indicate better performance and the outer boundary represents the lowest MRE achieved for the corresponding task. AoP, angle of progression; CL, cervical length; FL, femoral length.

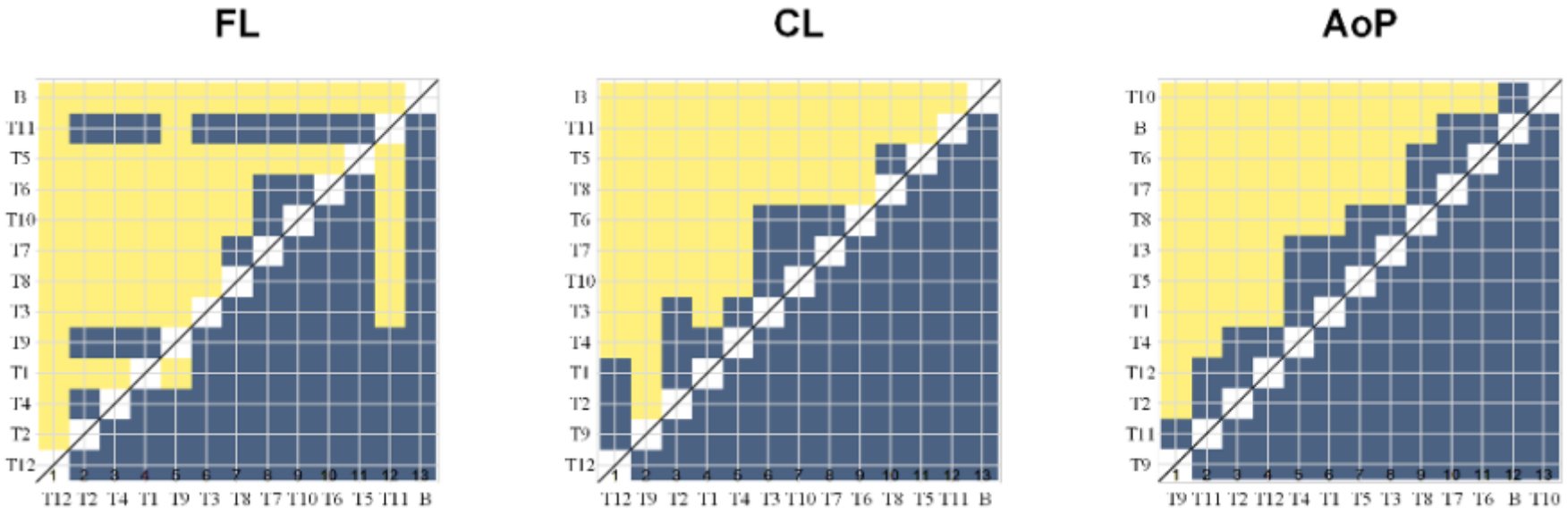

**Figure 13. Pairwise statistical comparison of MRE performance among the participating teams across the regression subtasks.** Each matrix presents the pairwise statistical significance of MRE differences between teams for a specific segmentation subtask. Yellow cells indicate statistically significant differences between the corresponding pair of teams ($p < 0.05$).

**Table 11.** Regression performance of top-performing methods.

| Metrics | Teams | AoP | CL | FL |
|---|---|---|---|---|
| MRE | T1 | 24.8426 (7.9509) | 8.5527 (15.5407) | 38.1056 (60.2084) |
| | T2 | 15.9177 (6.5846) | 8.4842 (15.6093) | 32.2561 (64.3812) |
| | T3 | 25.8519 (9.7354) | 9.6877 (15.5428) | 57.2139 (58.7687) |
| | T4 | 23.1409 (14.4929) | 8.7610 (15.7841) | 37.2383 (69.5792) |
| | T5 | 25.7805 (8.3773) | 14.9232 (15.1476) | 80.6687 (64.4758) |
| | T6 | 37.9565 (16.1766) | 10.9815 (18.6347) | 72.2368 (64.5291) |
| | T7 | 33.9154 (13.3628) | 10.8694 (16.5613) | 71.1081 (66.4172) |
| | T8 | 32.4802 (15.1201) | 13.9880 (16.0177) | 62.4518 (58.6071) |
| | T9 | **11.7500 (7.2107)** | 8.1294 (19.0345) | 47.7127 (100.4669) |
| | T10 | 47.9148 (17.1204) | 17.9107 (16.8445) | 71.9545 (63.2812) |
| | T11 | 14.2814 (5.3087) | 10.0576 (16.2188) | 97.5640 (190.3128) |
| | T12 | 16.5849 (4.9186) | **7.5777 (15.8003)** | **26.5927 (65.0294)** |
| | B | 24.8426 (7.9509) | 8.5527 (15.5407) | 38.1056 (60.2084) |

AoP: Angle of Progression; CL: Cervical Length; FL: Femoral Length.

## *5.3 Qualitative Analysis of Challenge Results*

**Figure 14** presents a qualitative comparison between the ground truth (GT) and the predictions generated by the 12 finalist teams (T1–T12) on representative cases from the fully private challenge test sets, covering six segmentation subtasks (heart, cervices, CO, FHPS, FH, and FLung), one detection subtask (TN), and three landmark-based regression subtasks (FL, CL, and AoP). Overall, most teams produced predictions that were visually consistent with the GT, but clear method-dependent differences were observed across both task categories and anatomical targets.

For the segmentation tasks **(Figure 14A)**, most methods accurately recovered the principal anatomical regions, although the magnitude and type of errors varied considerably across teams. The heart example showed one of the most pronounced method-specific failures: while most teams generated cardiac masks closely resembling the GT, T9 produced extensive spurious segmentation regions outside the target anatomy, resulting in substantial over-segmentation. In the cervices case, predictions were considerably more consistent across teams, with most masks showing close agreement with the GT in both location and extent and only relatively minor boundary differences. For CO, greater inter-team variability was apparent, particularly around the interface between the two segmented structures; several methods showed localized over- or under-segmentation and irregular boundaries compared with the GT. The FHPS example further revealed an isolated failure for T11, where the fetal-head region was largely missed compared with the GT and the predictions of the other teams. By contrast, the FH example showed highly consistent predictions across almost all teams, with only subtle differences along the fetal-head contour. Similarly, for FLung, most methods successfully captured the principal lung region, although modest variations in contour shape and spatial extent remained visible. These examples demonstrate that segmentation failures were not uniformly shared across teams: a difficult case for one method could still be successfully handled by most competing solutions, indicating substantial differences in model robustness.

For the private TN detection task **(Figure 14B)**, all 12 teams successfully localized the target nodule in the representative image, and the predicted bounding boxes generally showed substantial overlap with the GT. Nevertheless, variations in the position, width, height, and spatial coverage of the predicted boxes were still evident. Some teams produced bounding boxes closely aligned with the GT, whereas others slightly over- or underestimated the target extent.

For the landmark-based regression tasks **(Figure 14C)**, distinct task-dependent error patterns were observed. For FL, although several methods localized the femoral landmarks close to the GT, T3, T5, T6, T7, and T10 exhibited clearly visible localization errors, with one or both predicted landmarks showing substantial displacement from the reference positions. These deviations resulted in inaccurate estimation of the femoral endpoints and illustrate the comparatively high sensitivity of FL regression to method-specific localization failures. In contrast, the CL predictions were highly consistent across all 12 teams, with the predicted landmarks closely clustered around the GT and only minor positional differences, indicating relatively stable performance for this representative case. For AoP, most methods again produced anatomically plausible landmark locations, whereas T10 showed an obvious localization error, with its predicted landmark markedly displaced from the GT.

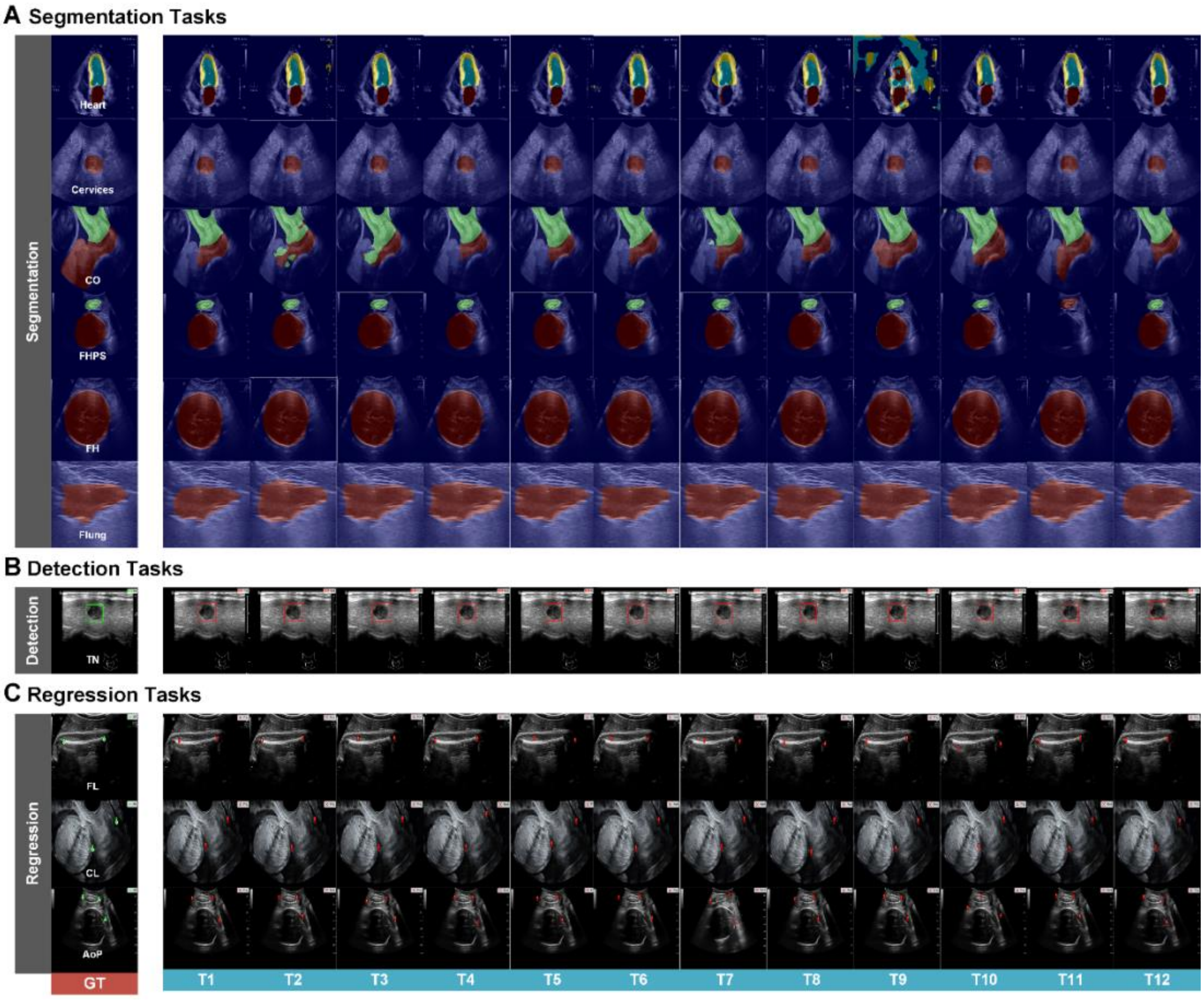

**Figure 14. Qualitative comparison of predictions from the 12 finalist teams on representative cases from the fully private challenge test sets.** Representative ground-truth annotations (GT) and predictions from T1–T12 are shown for (A) six segmentation subtasks, including heart, cervices, cervical os (CO), fetal head and pubic symphysis (FHPS), fetal head (FH), and fetal lung (FLung); (B) one detection subtask, thyroid nodule (TN); and (C) three landmark-based regression subtasks, including femoral length (FL), cervical length (CL), and angle of progression (AoP).

## *5.4 External Test Set Evaluation*

To further assess the cross-domain generalizability of the participating methods, all 12 finalist solutions were evaluated on an independent external test set comprising 117 ultrasound images, including 57 images for FH segmentation and 60 images for FL landmark-based regression. Importantly, this external cohort was collected in an unseen clinical environment and was not involved in model development or the official in-domain challenge evaluation.

Quantitatively, the external evaluation revealed markedly different generalization patterns between segmentation and landmark-based regression (**Table 12** and **Figure 15A-B**). For FH segmentation, all 12 methods maintained relatively high overlap accuracy, with mean DSC values ranging within a narrow interval of 0.9338–0.9554. T12 achieved the highest DSC (0.9554 ± 0.0195), closely followed by T1 (0.9552 ± 0.0186), T9 (0.9549 ± 0.0222), and T6 (0.9543 ± 0.0154). Boundary accuracy showed somewhat greater variation, with HD ranging from 27.1177 to 45.8633. T9 achieved the lowest HD (27.1177 ± 14.7224), followed by T12 (29.5227 ± 14.0995), T5 (30.6945 ± 22.1320), and T6 (30.8068 ± 13.9147). In contrast, substantially greater inter-method and inter-case variability was observed for FL landmark-based regression. Mean MRE ranged from 36.6322 to 198.3765, representing more than a five-fold difference between the best and worst-performing methods. T12 demonstrated the strongest external regression performance, achieving the lowest MRE of 36.6322 ± 80.7471, followed by T2 (47.1866 ± 84.5242), T4 (52.1280 ± 79.8269), and T1 (60.4881 ± 80.1437). In contrast, T5, T6, T8, T10, and T11 showed mean MREs exceeding 100, with T11 reaching 198.3765 ± 325.2671. Particularly large standard deviations were observed for several teams, including T9 (103.6931 ± 165.6909) and T11, indicating the presence of substantial case-level localization failures despite acceptable performance on some external images (**Table 12** and **Figure 15C**).

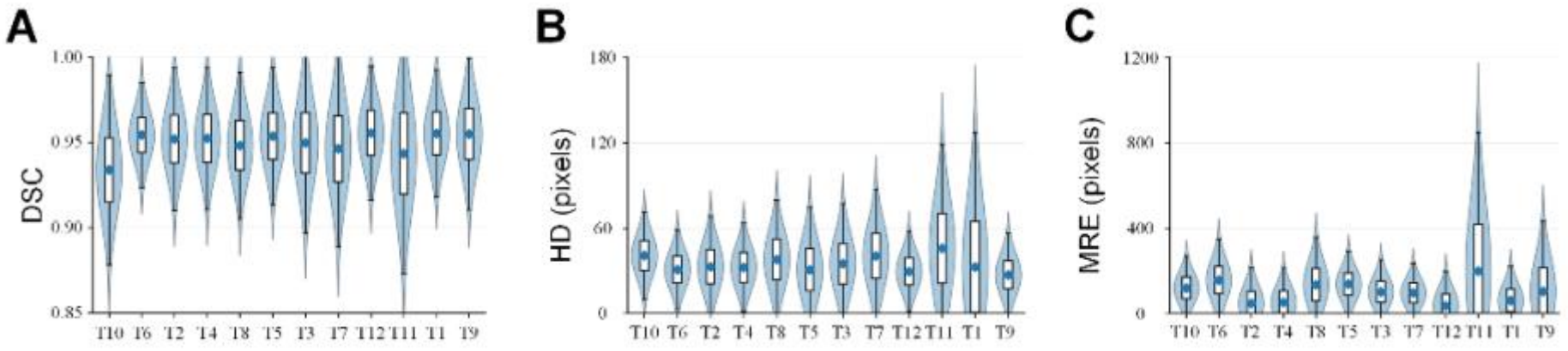

**Figure 15. Distribution of segmentation and landmark-based regression performance of the 12 finalist teams on the independent external test set.** Violin plots show the sample-level distributions of (A) Dice similarity coefficient (DSC) and (B) Hausdorff distance (HD) for fetal-head (FH) segmentation, and (C) mean radial error (MRE) for fetal-femur (FL) landmark-based regression.

The qualitative results in **Figure 16** provide complementary case-level evidence for these quantitative findings. For the representative FH segmentation example, predictions from most teams closely followed the ground-truth fetal-head contour, with only relatively small differences in boundary position and shape. For the representative landmark-based regression case in **Figure 16**, substantially greater inter-method variation was observed than for FH segmentation. Although several teams localized the anatomical landmarks close to the GT, T3, T5, T6, T7, T8, and T10 exhibited clearly erroneous predictions, with one or both predicted landmarks showing substantial displacement from the reference positions. Taken together, the qualitative results indicate that external-domain landmark regression was considerably less stable than FH segmentation.

**Table 12.** Segmentation and Regression performance of top-performing methods on an external test set.

| Teams | Segmentation (FH) | | Regression (FL) |
| --- | --- | --- | --- |
| | **DSC** | **HD** | **MRE** |
| T1 | 0.9552 (0.0186) | 32.6623 (47.2905) | 60.4881 (80.1437) |
| T2 | 0.9519 (0.0210) | 32.8708 (17.8736) | 47.1866 (84.5242) |
| T3 | 0.9497 (0.0264) | 34.9954 (21.1408) | 101.6261 (75.5999) |
| T4 | 0.9523 (0.0209) | 32.3876 (15.5922) | 52.1280 (79.8269) |
| T5 | 0.9536 (0.0201) | 30.6945 (22.1320) | 137.6113 (77.3518) |
| T6 | 0.9543 (0.0154) | 30.8068 (13.9147) | 156.5535 (95.9558) |
| T7 | 0.9463 (0.0288) | 40.4274 (23.5265) | 96.4193 (69.3775) |
| T8 | 0.9482 (0.0215) | 37.9316 (20.8884) | 135.2986 (111.6240) |
| T9 | 0.9549 (0.0222) | **27.1177 (14.7224)** | 103.6931 (165.6909) |
| T10 | 0.9338 (0.0279) | 40.7458 (15.4333) | 119.3561 (74.3657) |
| T11 | 0.9434 (0.0351) | 45.8633 (36.4084) | 198.3765 (325.2671) |
| T12 | **0.9554 (0.0195)** | 29.5227 (14.0995) | **36.6322 (80.7471)** |

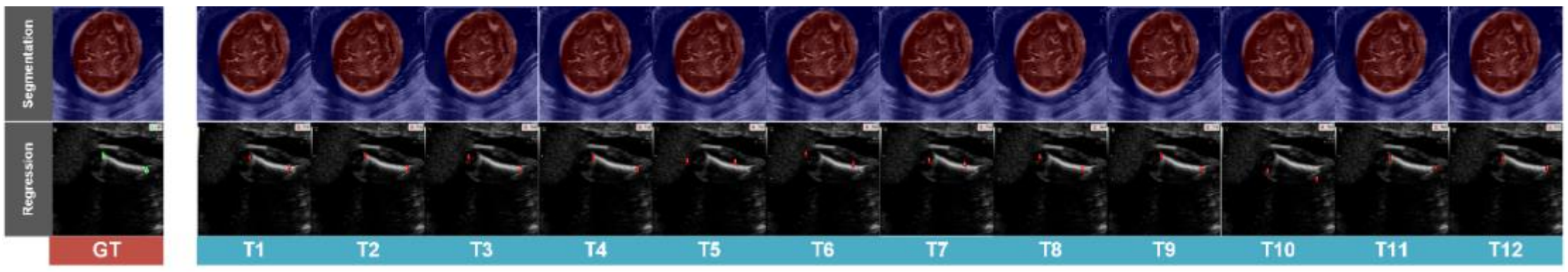

**Figure 16. Qualitative comparison of predictions from the 12 finalist teams on representative cases from the independent external test set.** Fetal-head (FH) segmentation example, where the ground-truth mask delineates the fetal-head region in the ultrasound image. Fetal-femur (FL) regression example, where the ground-truth landmarks indicate the two anatomical endpoints used for FL measurement.

# 6. Discussion

The FM-ULTRASOUND challenge establishes a large-scale and comprehensive benchmark for evaluating generalist ultrasound artificial intelligence across heterogeneous anatomical targets, clinical applications, acquisition environments, and prediction tasks. In contrast to previous ultrasound benchmarks that predominantly focus on individual organs or a limited range of tasks, FM-ULTRASOUND integrates 69,105 ultrasound images covering more than 30 anatomical structures and pathological targets, acquired using approximately 24 scanner models from more than 10 manufacturers, and systematically evaluates 27 subtasks spanning segmentation, classification, detection, and landmark-based regression. Importantly, the official ranking was determined using 12 fully private subtasks, while an independent external cohort was used to assess robustness under previously unseen clinical conditions, thereby separating in-domain performance from cross-domain generalization. By systematically comparing the leading solutions submitted by the finalist teams, FM-ULTRASOUND provides a controlled assessment of the current capabilities and limitations of foundation models, unified multi-task architectures, task-specialized pipelines, and agentic systems for generalist ultrasound analysis. Our principal findings can be summarized as follows:

- Balanced multi-task capability, rather than dominance on an individual task, determined overall success. The winning solution, T1, achieved the highest overall score of 0.9421, despite not being the best-performing method in every individual task category. Its advantage arose from consistently strong performance across segmentation, classification, detection, and regression rather than extreme specialization in any single task. This conclusion was further supported by the weight-sensitivity analysis: across 23,426 feasible task-weight configurations, T1 remained the top-ranked method in 50.72% of configurations, considerably more frequently than T2 (18.17%) or T5 (14.01%).
- Agentic orchestration provides a complementary route toward generalist ultrasound intelligence. Beyond conventional unified neural architectures, the challenge demonstrated the feasibility of an agentic paradigm in which a biomedical vision–language model orchestrates task-specific specialist models as callable tools. The agentic solution ranked second overall with a score of 0.9282, approaching the performance of the overall winner while providing a fundamentally different mechanism for integrating heterogeneous capabilities.
- Large pretrained visual encoders (i.e., DINOv2/DINOv3, Florence-2, Qwen3-VL, Swin Transformer, MiT, and CNN–Transformer hybrids) were widely adopted by the participating teams, confirming the growing importance of transferable pretrained representations for heterogeneous ultrasound analysis. However, the strongest solutions generally complemented these representations with task-aware routing, multi-scale feature construction, task-specific prediction heads, LoRA or other parameter-efficient adaptation strategies, and balanced optimization. Thus, the results suggest that further progress is unlikely to arise from simply increasing foundation-model capacity; rather, the key challenge is determining what information should be shared across tasks, what should remain task-specific, and how pretrained representations should be efficiently adapted to the distinct spatial and semantic requirements of ultrasound applications.
- External generalization remains a major bottleneck. The independent external evaluation provided

an important distinction between strong in-domain benchmark performance and true robustness to unseen clinical environments. Whereas several methods maintained comparatively strong segmentation performance under domain shift, landmark regression showed substantially greater variability. This discrepancy suggests that coarse anatomical overlap can remain relatively stable across domains while precise landmark localization and biometric measurement are considerably more sensitive to changes in image appearance. Consequently, high performance on heterogeneous internal data should not be interpreted as sufficient evidence of clinical generalizability; external-domain robustness must be treated as an explicit design and evaluation objective for future ultrasound foundation models.

## *6.1 Unique contribution of this study*

Unlike most existing ultrasound benchmarks (Bai et al., 2026a; Bai et al., 2026b; Bai et al., 2025; Bai et al., 2026c; Lin et al., 2025; Rueda et al., 2014; Salomon et al., 2019; Sappia et al., 2025), which are restricted to a particular organ, disease, or prediction task, and unlike current ultrasound foundation models whose evaluations are still largely dominated by classification and segmentation, FM-ULTRASOUND systematically evaluates pixel-level segmentation, image-level classification, object-level detection, and landmark-based regression within a single controlled framework. The benchmark spans 27 subtasks, more than 30 anatomical structures and pathological targets, 12 countries, and approximately 24 scanner models from more than 10 manufacturers. This breadth was deliberately designed to prevent performance from being dominated by a single organ, disease, acquisition environment, or high-volume dataset, and therefore provides a substantially more rigorous assessment of whether learned representations are genuinely transferable across heterogeneous ultrasound applications.

The challenge demonstrates that progress toward generalist ultrasound AI depends critically on how transferable representations are shared while preserving sufficient task-specific specialization. This issue is particularly well illustrated by T1, the overall winning solution. Rather than applying the same backbone representation uniformly to all downstream tasks, T1 proposed UltraTAR, which combines a shared DINOv3 ViT-Large foundation backbone with a task-aware routing mechanism. The pretrained backbone was frozen and adapted through LoRA, preserving broadly transferable visual representations while introducing ultrasound-specific information with relatively limited parameter updates. Importantly, the architecture explicitly recognized the different representation requirements of heterogeneous prediction objectives: a Feature Pyramid Adapter converted the single-scale ViT tokens into hierarchical spatial representations, after which segmentation and detection were routed through an FPN-based pathway for fine-grained dense prediction, whereas classification and regression were processed through a classification-token-guided fusion module integrating global semantic information with pooled spatial features. Dedicated task-specific prediction heads were subsequently used for the four output types. This dense-versus-global routing strategy therefore preserved a common representation space without forcing fundamentally different tasks to rely on an identical feature hierarchy (Zhang et al., 2026b). T1 achieved the strongest overall challenge performance, and its superiority remained robust when the relative weights assigned to segmentation, classification, detection, and regression were varied: across 23,426 feasible weighting configurations, T1 remained the top-ranked solution in 50.72% of cases. By contrast, other methods became optimal mainly when individual task categories were emphasized—for example, T5 and T8 under segmentation-dominant weighting, T6 under classification-dominant weighting, T9 under detection-dominant weighting, and T12 under regression-dominant weighting. This pattern indicates that T1's advantage was not derived from extreme specialization in a single task, but from maintaining comparatively strong performance across heterogeneous objectives.

A further distinctive contribution is the explicit separation between in-domain benchmark performance and external-domain generalization. The official leaderboard was based on fully private internal test subsets to reduce potential data leakage, while an independent external cohort of 117 images was reserved exclusively for cross-domain evaluation and was never used during training, validation, model selection, or internal testing. Under this domain shift, segmentation remained comparatively robust for several methods, whereas landmark regression exhibited substantially greater variability. This finding highlights a clinically important limitation of current generalist models: successful transfer of coarse or dense anatomical representations does not necessarily imply equally reliable transfer of precise geometric localization required for ultrasound biometry. Improving cross-device, cross-site, and cross-population robustness should therefore be considered a central target for future foundation-model development.

## *6.2. Architectural efficiency*

The finalist methods covered a broad architectural spectrum, ranging from large pretrained models, including DINOv3 ViT-Large, DINOv2 ViT-B/14, R50–ViT, MiT, Swin Transformer, Florence-2, and Qwen3-VL, to established architectures such as ConvNeXt, nnU-Net, and YOLO. Despite this substantial diversity, the results indicate that how an architecture is designed around the characteristics of ultrasound imaging and the heterogeneous requirements of downstream tasks is at least as important as the choice or scale of the backbone itself. In particular, T1, T2, T9, and T12 illustrate four complementary strategies for improving architectural efficiency: task-aware adaptation of a shared foundation encoder, progressive generalist-to-specialist modeling, divide-and-conquer task specialization, and foundation-model learning augmented by unlabeled data.

- T1 shows that a large foundation encoder can be effective for generalist ultrasound analysis when its representation is adapted according to downstream task requirements. UltraTAR froze DINOv3 and introduced LoRA for parameter-efficient adaptation, while its dual-branch design routed dense tasks through FPA/FPN and global tasks through CLS-guided fusion. The ablation results further indicate that these task-aware architectural adaptations contributed more substantially than test-time augmentation, suggesting that the benefit of a foundation model depends not only on scale, but also on how its representations are adapted and routed across heterogeneous tasks (Zhang et al., 2026b).
- T2 addressed architectural efficiency through a generalist-to-specialist-to-agent hierarchy. USTri first learns transferable ultrasound priors with USGen, then adapts dataset-specific heads through USpec while keeping the shared representation frozen, and finally uses USAgent to orchestrate specialists for multi-step inference and structured reporting. This design separates generalization, specialization, and orchestration rather than forcing a single model to optimize all objectives simultaneously (Ma et al., 2026b).
- T9 adopted a divide-and-conquer strategy, using nnU-Net for segmentation and primarily YOLO-based models for classification, detection, and regression. Its results suggest that well-established task-specific architectures can remain highly competitive when their inductive biases match the prediction problem, indicating that task suitability may be more important than architectural novelty or scale.
- T12 further extends architectural efficiency toward data efficiency by combining DINOv2-based representations with semi-supervised learning and pseudo-labeling to exploit additional unlabeled ultrasound images. This strategy highlights that the effectiveness of a foundation model depends not only on model capacity, but also on how efficiently abundant unlabeled clinical data are converted into useful supervision, which is particularly important in ultrasound where expert annotation is costly.

The representative solutions highlight several complementary principles: adapting shared foundation representations to task-specific requirements, balancing generalization with specialization, selecting architectures with appropriate task-specific inductive biases, and exploiting abundant unlabeled ultrasound data to improve data efficiency. Together, these findings suggest a shift from simply scaling model capacity toward ultrasound-oriented architectural design, where representation sharing, task specialization, and supervision are jointly optimized. Such task- and data-aware design may ultimately be more important for developing scalable and clinically applicable generalist ultrasound AI than increasing model complexity alone.

## *6.3. Failure modes and anatomical challenges*

The challenge further reveals that failure modes in generalist ultrasound AI are not randomly distributed, but are closely related to anatomical complexity, sonographic visibility, and the level of spatial precision required by the task. Current models tend to be more stable when the target is relatively large, visually coherent, and clearly distinguishable from surrounding tissues. In contrast, performance becomes less reliable when the task involves multiple adjacent structures, complex anatomical interfaces, small targets, low-contrast tissues, or incomplete boundaries. These difficulties are inherent to ultrasound imaging, where image appearance is strongly affected by probe orientation, acoustic window, operator technique, scanner settings, and patient-specific factors, while speckle noise, acoustic shadowing, reverberation, signal dropout, and incomplete anatomical visualization further complicate interpretation (Rueda et al., 2014).

The qualitative analysis also indicates that global performance metrics alone may not adequately capture anatomically meaningful failure modes. Models with similar overall scores can produce qualitatively different errors, including local over-segmentation, under-segmentation, irregular boundaries, spurious regions, or partial omission of clinically relevant structures. Such failures are particularly important in tasks that require simultaneous delineation of adjacent structures or precise separation of anatomical interfaces, because the model must learn not only where a target is located but also how it is spatially related to neighboring tissues. The representative cases in **Figure 14** further suggest that an image that is difficult for one model may still be correctly handled by others, indicating that failure is not determined solely by image quality, but also by the robustness of the learned representation, anatomical priors, and spatial constraints.

Compared with regional segmentation, landmark-based regression and ultrasound biometry are substantially more sensitive to anatomical localization errors (Bai et al., 2026a; Bai et al., 2026c). Segmentation can tolerate moderate local boundary deviations while still maintaining reasonable regional overlap, whereas landmark-based measurement requires the identification of clinically defined anatomical endpoints or reference points with high geometric precision. Consequently, recognizing the correct organ or anatomical region does not necessarily imply that a model has learned its fine-grained geometry. This limitation becomes particularly pronounced when landmarks are weakly defined, only partially visible, or strongly affected by imaging-plane variation and ultrasound artifacts (Bai et al., 2026a). The regression analysis in the benchmark supports this distinction, showing that the difficulty of localization varies substantially across different anatomical measurements.

This issue becomes even more important under domain shift. The external evaluation indicates that relatively coarse anatomical representations can remain comparatively stable across previously unseen acquisition conditions, whereas tasks requiring precise landmark localization are more vulnerable to changes in image appearance (**Figure 16**). This suggests that representation transfer and geometric transfer are not equivalent: a model may correctly recognize what a structure is and approximately where it is located, yet still fail to determine the precise anatomical geometry required for reliable clinical measurement in a new domain. Therefore, strong cross-domain segmentation performance alone may provide an overly optimistic indication of clinical generalizability, particularly for applications such as biometry, quantitative assessment, and image-guided intervention, where small spatial errors may have direct clinical consequences.

These observations suggest that future generalist ultrasound models should move beyond optimizing average benchmark performance and explicitly model anatomical structure, geometric relationships, and prediction reliability. Anatomy-aware constraints, topological priors, and explicit relationships among landmarks may help enforce anatomically plausible predictions, while uncertainty estimation and failure-detection mechanisms could enable models to identify low-quality, atypical, or out-of-distribution cases rather than producing overconfident outputs. For anatomically complex and measurement-oriented tasks, high-resolution local modeling, multi-scale representations, and relational reasoning between structures may also be more valuable than simply increasing foundation-model capacity.

## ***6.4 Limitations and future directions***

Despite the broad scope and methodological rigor of FM-ULTRASOUND, several limitations warrant consideration. First, the benchmark was primarily designed to evaluate how existing foundation models and pretrained representations can be adapted to heterogeneous ultrasound analysis tasks, rather than how an ultrasound foundation model should be pretrained from scratch. Foundation models typically derive their transferable representations from large-scale self-supervised or weakly supervised pretraining, often using hundreds of thousands to millions of unlabeled images; for example, existing ultrasound foundation models have been pretrained on datasets at substantially larger scales than those generally available for supervised downstream adaptation (Moor et al., 2023). In contrast, FM-ULTRASOUND provides a heterogeneous but predominantly labeled collection spanning multiple organs and task types. Consequently, the challenge primarily benchmarks foundation-model adaptation rather than foundation-model pretraining, and does not determine whether the architectures identified as effective here would remain optimal when trained from scratch on substantially larger collections of unlabeled ultrasound data. Second, computational efficiency was not incorporated into the official evaluation criteria. This is particularly relevant for ultrasound because one of its major clinical advantages is real-time imaging, and automated analysis may need to operate interactively during scanning, point-of-care assessment, or image-guided procedures. The submitted solutions ranged from large vision foundation models to lightweight task-specialized architectures, and some methods explicitly reduced model or training complexity. However, without a standardized evaluation of inference latency, throughput, memory consumption, parameter count, FLOPs, or hardware requirements, the present benchmark cannot establish whether improvements in predictive accuracy translate into practically deployable systems. Clinical usability therefore remains to be validated under realistic hardware and workflow constraints. Third, although the independent external evaluation provides an important assessment of cross-domain robustness, it evaluates domain generalization rather than true task generalization. The external cohort was collected under previously unseen clinical conditions, but its segmentation and regression targets correspond to task types and anatomical objectives already represented during model development. Thus, this setting tests whether learned representations remain robust when the data distribution changes, but not whether a generalist model can acquire a genuinely new ultrasound capability that was absent from its training experience. This distinction is important because a true foundation model should ideally transfer not only across scanners, institutions, and populations, but also to previously unseen anatomical targets and downstream tasks with minimal additional supervision.

Based on these limitations and the findings of FM-ULTRASOUND, the development of clinically useful ultrasound foundation models will require progress along two closely related directions: scaling data and reducing deployment complexity. On the one hand, truly generalizable ultrasound foundation models are likely to depend on substantially larger and more diverse pretraining corpora, particularly large-scale unlabeled data spanning different organs, devices, institutions, operators, and clinical populations, so that the learned representations capture modality-level rather than dataset-specific priors. On the other hand, models pretrained at such scale may be too computationally demanding for routine ultrasound workflows, where real-time or near-real-time inference is often essential. Therefore, model distillation will be particularly important for translating large ultrasound foundation models into clinical practice, enabling knowledge learned by high-capacity teacher models to be transferred into compact student models with lower memory consumption, faster inference, and reduced hardware requirements.

# 7. Conclusion

This study presents FM-ULTRASOUND, a large-scale and comprehensive benchmark for systematically evaluating foundation models and generalist artificial intelligence in ultrasound image analysis across heterogeneous anatomical targets, clinical applications, acquisition environments, and four fundamental task categories: segmentation, classification, detection, and landmark-based regression. The challenge demonstrates that strong generalist performance depends not simply on increasing model scale or maximizing parameter sharing, but on how transferable representations are effectively adapted, shared, and specialized according to the distinct requirements of heterogeneous ultrasound tasks. The leading solutions highlight the value of pretrained foundation representations, parameter-efficient adaptation, task-aware feature routing, task-specific specialization, exploitation of unlabeled data, and agent-based orchestration, while the external evaluation further shows that robust transfer of anatomical representations does not necessarily guarantee reliable transfer of fine-grained geometric information.

Looking forward, progress toward clinically useful generalist ultrasound AI will require large-scale ultrasound-specific pretraining with more diverse unlabeled data, stronger generalization to previously unseen anatomies and tasks, and greater attention to computational efficiency, prediction reliability, and model compression. In particular, distillation and related lightweight deployment strategies will be critical for translating the capabilities of high-capacity ultrasound foundation models into efficient systems suitable for real-time clinical workflows. Overall, FM-ULTRASOUND provides a standardized foundation for advancing ultrasound AI from collections of task-specific algorithms toward scalable, adaptable, efficient, and clinically transferable foundation models.

## Sources of funding

This research was supported by the National Natural Science Foundation of China (Grant No. 62671274), the Natural Science Foundation of Guangdong Province (Grant No. 2025A1515220071), the Guangzhou Science and Technology Planning Project (Grant No. 2025B03J0127), and the European Research Council (ERC) under the European Union’s Horizon Europe Research and Innovation Programme (AIMIX project, Grant Agreement No. 101044779).

## Declaration of Generative AI and AI-assisted technologies in the writing process

ChatGPT was utilized to enhance language clarity and readability. The authors reviewed, edited, and assume full responsibility for all content.

## CRediT authorship contribution statement

**Jieyun Bai:** Conceptualization, Formal analysis, Investigation, Methodology, Software, Validation, Visualization, Writing – original draft, Writing – review & editing. **Yitong Tang:** Formal analysis, Investigation, Methodology, Software, Validation, Visualization, Writing – review & editing. **Ruiling Yan:** Data collection, Validation, Writing – review & editing. **Jinyi Long:** Conceptualization, Writing – review & editing. **Saiqin Long:** Conceptualization, Writing – review & editing. **Bin Zhang:** Data collection, Validation, Writing – review & editing. **Shuixing Zhang:** Conceptualization, Writing – review & editing. **Bo Deng:** Writing – review & editing, Software, Methodology. **Siqi Yang:** Data collection, Validation, Writing – review & editing. **Rongshun Yang:** Conceptualization, Validation, Writing – review & editing. **Jianning Chi:** Conceptualization, Validation, Writing – review & editing. **Zelan Li:** Conceptualization, Validation, Writing – review & editing. **Jie Gan:** Conceptualization,

Validation, Writing – review & editing. **Weidong Cai:** Conceptualization, Validation, Writing – review & editing. **Qi Dou:** Conceptualization, Validation, Writing – review & editing. **Wei Hu:** Conceptualization, Validation, Writing – review & editing. **Wengfeng Zhang:** Conceptualization, Validation, Writing – review & editing. **Tao Jia:** Conceptualization, Validation, Writing – review & editing. **Qibing Qin:** Conceptualization, Validation, Writing – review & editing. **Fangyijie Wang**: Conceptualization, Validation, Writing – review & editing. **Kathleen M. Curran:** Conceptualization, Validation, Writing – review & editing. **Guénolé Silvestre:** Conceptualization, Validation, Writing – review & editing. **Tao Tan:** Conceptualization, Validation, Writing – review & editing. **Yixuan Zhang**: Writing – review & editing, Software, Methodology. **Qing Xu**: Writing – review & editing, Software, Methodology. **Yue Li**: Writing – review & editing, Software, Methodology. **Xiangjian He**: Writing – review & editing, Software, Methodology. **Zhen Chen**: Writing – review & editing, Software, Methodology. **Chen Ma**: Writing – review & editing, Software, Methodology. **Yunshu Li**: Writing – review & editing, Software, Methodology. **Junhu Fu**: Writing – review & editing, Software, Methodology. **Shuyu Liang**: Writing – review & editing, Software, Methodology. **Yuanyuan Wang**: Writing – review & editing, Software, Methodology. **Yi Guo**: Writing – review & editing, Software, Methodology. **Hongshun Ling**: Writing – review & editing, Software, Methodology. **Jinjing Wu**: Writing – review & editing, Software, Methodology. **Shao Tong**: Writing – review & editing, Software, Methodology. **Li Zhang**: Writing – review & editing, Software, Methodology. **Zi Yang**: Writing – review & editing, Software, Methodology. **Zengxing Li**: Writing – review & editing, Software, Methodology. **Qingchen Liu**: Writing – review & editing, Software, Methodology. **Kun Wang**: Writing – review & editing, Software, Methodology. **Yu Fu**: Writing – review & editing, Software, Methodology. **Hui Wan**: Writing – review & editing, Software, Methodology. **Libin Lan**: Writing – review & editing, Software, Methodology. **Hao Yang**: Writing – review & editing, Software, Methodology. **Yue Qi**: Writing – review & editing, Software, Methodology. **Zheng Li**: Writing – review & editing, Software, Methodology. **Guoquan Ning**: Writing – review & editing, Software, Methodology. **Jiuhong Jiang**: Writing – review & editing, Software, Methodology. **Fang Bai**: Writing – review & editing, Software, Methodology. **Zhichao Miao**: Writing – review & editing, Software, Methodology. **Anshuman Swain**: Writing – review & editing, Software, Methodology. **Gautham Krishna Priya**: Writing – review & editing, Software, Methodology. **Aniketh Vijesh**: Writing – review & editing, Software, Methodology. **Junjie Hu**: Writing – review & editing, Software, Methodology. **Zhikai Yang**: Writing – review & editing, Software, Methodology. **Rodrigo Moreno**: Writing – review & editing, Software, Methodology. **Guangyuan Li**: Writing – review & editing, Software, Methodology. **Felix Nieto Del Amor**: Writing – review & editing, Software, Methodology. **Ufaq Khan**: Writing – review & editing, Software, Methodology. **Mohammad Yaqub**: Writing – review & editing, Software, Methodology. **Lekkala Sai Teja**: Writing – review & editing, Software, Methodology. **Ayuba Shakiru**: Writing – review & editing, Software, Methodology. **Yutong Xie**: Writing – review & editing, Software, Methodology. **Muhammad Haris Khan**: Writing – review & editing, Software, Methodology. **Muhammad Bilal**: Writing – review & editing, Software, Methodology. **Wenpei Liu**: Writing – review & editing, Software, Methodology. **Leshui Dong**: Writing – review & editing, Software, Methodology. **Zhihan Zhang**: Writing – review & editing, Software, Methodology. **Xiuyun Liu**: Writing – review & editing, Software, Methodology. **Runnan He**: Writing – review & editing, Software, Methodology. **Dong Ming**: Writing – review & editing, Software, Methodology. **Chen Zhenpeng**: Writing – review & editing, Software, Methodology. **Zhang Xingfang**: Writing – review & editing, Software, Methodology. **Yu Xinyu**: Writing – review & editing, Software, Methodology. **Yubo Tan**: Writing – review & editing, Software, Methodology. **Yong-**

**Jie Li**: Writing – review & editing, Software, Methodology. **Xiao Zhang**: Writing – review & editing, Software, Methodology. **Shiye Wang**: Writing – review & editing, Software, Methodology. **Xuwen Qiu**: Writing – review & editing, Software, Methodology. **Xi Chen**: Writing – review & editing, Software, Methodology. **Xin Fang**: Writing – review & editing, Software, Methodology. **Xuezhi Zhang**: Writing – review & editing, Software, Methodology. **Dong Liang**: Writing – review & editing, Software, Methodology. **Yiyao Zhu**: Writing – review & editing, Software, Methodology. **Lyuyang Tong**: Writing – review & editing, Software, Methodology. **Bo Du**: Writing – review & editing, Software, Methodology. **Gregor Koehler**: Writing – review & editing, Software, Methodology. **Rapheal Stock**: Writing – review & editing, Software, Methodology. **Klaus Maier-Hein**: Writing – review & editing, Software, Methodology. **Vien Ngoc Dang**: Data collection, Validation, Writing – review & editing. **Tanya Akumu**: Data collection, Validation, Writing – review & editing. **Ran Shi**: Data collection, Validation, Writing – review & editing. **Jianjun Yu**: Data collection, Validation, Writing – review & editing. **Haixia Huang**: Data collection, Validation, Writing – review & editing. **Stacy Atieno**: Data collection, Validation, Writing – review & editing. **Yuxin Huang**: Data collection, Validation, Writing – review & editing. **Jin Jin**: Data collection, Validation, Writing – review & editing. **Zheng Zheng**: Data collection, Validation, Writing – review & editing. **Li Wang**: Data collection, Validation, Writing – review & editing. **Yue Yu**: Data collection, Validation, Writing – review & editing. **Islem Reki**: Data collection, Validation, Writing – review & editing. **Dang Van Anh Kiet**: Data collection, Validation, Writing – review & editing. **Xin Yang**: Conceptualization, Writing – review & editing. **Hongyuan Zhang**: Conceptualization, Writing – review & editing. **Junjun He**: Conceptualization, Writing – review & editing. **Jing Ye**: Conceptualization, Writing – review & editing. **Karim Lekadir**: Conceptualization, Funding acquisition, Writing – review & editing. **Yaqi Wang**: Conceptualization, Writing – review & editing. **Lihua Li**: Conceptualization, Writing – review & editing. **Guang Yang**: Conceptualization, Writing – review & editing. **Jichao Zhao**: Conceptualization, Writing – review & editing. **Shimao Zhu**: Conceptualization, Writing – review & editing. **Shuo Li**: Conceptualization, Writing – review & editing.

## Declaration of competing interest

The authors declare that they have no known competing financial interests or personal relationships that could have appeared to influence the work reported in this paper.

## Data availability

Source Code of the baseline:

https://github.com/lijiake2408/Foundation-Model-Challenge-for-Ultrasound-Image-Analysis

Method Description and Source Code:

10.5281/zenodo.21911244

10.5281/zenodo.21911298

10.5281/zenodo.21911325

10.5281/zenodo.21911356

10.5281/zenodo.21911368

10.5281/zenodo.21911390

10.5281/zenodo.21911412

10.5281/zenodo.21911435

10.5281/zenodo.21911454

10.5281/zenodo.21911464

10.5281/zenodo.21911470

10.5281/zenodo.21912962

Dataset:

https://drive.google.com/file/d/1SivTzkK6IVLH44S_2B5xSR00j96jkJ4-/view?usp=sharing

Recorded Presentation:

https://www.youtube.com/watch?v=dkV7iygEd3U